\documentclass[aps,prx,twocolumn,superscriptaddress,amsmath,amssymb,floatfix]{revtex4-2}
\usepackage{mathtools,graphicx}
\usepackage[colorlinks=true,allcolors=blue]{hyperref}
\newcommand{\Id}{\mathbb{I}}\newcommand{\E}{\mathbb E}\newcommand{\N}{\mathcal N}\newcommand{\tr}{\operatorname{tr}}
\begin{document}
\title{How recurrent networks learn from many patterns: a forward--backward dynamical mean-field theory}
\author{Mauricio Diaz-Ortiz Jr}
\affiliation{Donders Centre for Neuroscience, Radboud University, Nijmegen, The Netherlands}
\author{Christian Keup}
\affiliation{Dipartimento di Scienze Matematiche, Fisiche e Informatiche, Universit\`a degli Studi di Parma, Parma, Italy}
\author{Pietro Rotondo}
\affiliation{Dipartimento di Scienze Matematiche, Fisiche e Informatiche, Universit\`a degli Studi di Parma, Parma, Italy}
\author{Alessandro Ingrosso}
\email[Corresponding author: ]{alessandro.ingrosso@donders.ru.nl}
\affiliation{Donders Centre for Neuroscience, Radboud University, Nijmegen, The Netherlands}
\date{\today}
\begin{abstract}
Recurrent networks learn by reshaping the weights that govern their dynamics, and how they do so, when the number of training patterns is comparable to the number of neurons, has remained beyond the reach of existing theories. In this work, we develop a dynamical mean-field theory of Bayesian learning in this regime. For linear networks trained on sequences of $T$ steps, learning is described by a single $T\times T$ matrix, the covariance of the readout weights carried backward through the dynamics, whose size does not depend on the number of patterns. This matrix is determined by a forward--backward self-consistency that balances the fit to the targets against the cost of generating these back-propagated readouts with the same recurrent weights at every step. Our theory explains how learning imprints a low-rank structure on the full-rank recurrent weights, predicts this structure together with the generalization error, and for linear units gives the exact distribution of this covariance at any finite number of neurons. Good generalization does not require outliers in the spectrum of the recurrent weights, since the learned time scales can also stay hidden in its random bulk. Further, through a Gaussian equivalence on the given training data, we extend the theory to nonlinear networks. Several earlier approaches to linear recurrent networks and to deep feedforward networks are recovered as special cases.
\end{abstract}
\maketitle

\section{Introduction}
A recurrent network can retain a brief input and use it to shape its output many steps later. Its recurrent weights determine which signals persist, decay, or oscillate. Trained recurrent networks are therefore used as models of neural circuits that store and transform signals~\cite{Sussillo2009,Mante2013,Barak2017}, and linear recurrences are at the core of modern state-space models of sequential data~\cite{Gu2022,Orvieto2023}. Unlike in reservoir computing, where the recurrent weights stay random and learning only selects a readout of the activity~\cite{Jaeger2001,Maass2002,Lukosevicius2009}, these networks learn their recurrent weights. How do the training patterns shape the recurrent dynamics, and through it the predictions of the network on new inputs?

We consider Bayesian learning in a recurrent network whose input, recurrent, and readout weights are all trained. With a Gaussian prior on the weights and a Gaussian likelihood of the targets, the posterior is a Gibbs distribution that is the equilibrium distribution of noisy gradient descent with weight decay. We seek an analytical description of this distribution in the proportional regime, in which the number $P$ of training sequences and the input dimension $N_0$ grow in proportion to the number $N$ of neurons, at fixed sequence length $T$. With $P$ fixed as $N$ grows the trained network stays close to the infinite-width limit, in which it behaves as a kernel machine with a fixed kernel~\cite{Lee2018,Yang2019}. In the proportional regime the fit to the data competes with the prior, and learning reshapes the weights. Describing this analytically is a long-standing problem, and recurrence makes it harder than in feedforward networks, because the same recurrent weights act at every step and tie together the statistics of the network at different delays.

For feedforward networks this regime has been studied in two settings. When the data are averaged over, replica methods give the typical learning curves, as in the Bayes-optimal setting in which the network shares the architecture and prior of the teacher~\cite{Cui2023}, also with a number of patterns that grows as the square of the number of neurons~\cite{Barbier2026MLP}. When the training data are given, the weights of a deep linear network can be integrated out one layer at a time, from the output backward. The posterior is then described by one order parameter per layer, which rescales the covariance of the outputs, an effect that Li and Sompolinsky named kernel renormalization~\cite{LiSompolinsky2021,Bassetti2025}. This reduction has been extended to nonlinear hidden layers with approximate Gaussian and Wishart equivalences~\cite{Pacelli2023,Baglioni2025,Aiudi2025,Baglioni2026}. Related theories let the kernels of the hidden layers adapt to the data, with kernels over all pairs of training inputs as order parameters~\cite{NavehRingel2021,Seroussi2023,Fischer2024,Rubin2025, Lauditi2025,Helias2026,vanMeegen2025}, or follow feature learning in wide networks with dynamical mean-field theory~\cite{Bordelon2022}.

For recurrent networks, the statistical mechanics of learning started from storage~\cite{Hopfield1982}. Following Gardner~\cite{Gardner1988}, it characterized the statistics of the connectivity that stores a number of patterns proportional to $N$~\cite{Brunel2016}, and the capacity of recurrent networks to stabilize low-dimensional manifolds~\cite{Battista2020}. In storage the weights onto each neuron decouple, and every neuron solves its own perceptron problem on given inputs. How the dynamics carries an input to later outputs therefore does not enter these problems.

Learning input--output maps over sequences requires instead a theory of the trained dynamics. Dynamical mean-field theory (DMFT)~\cite{Sompolinsky1988,Crisanti2018} has long described the dynamics of untrained networks, whose recurrent weights are random, as they are under the prior of Bayesian learning.
Unrolled in time to a fixed number of steps, Bayesian recurrent networks read out at the last step have the same Gaussian-process limit as feedforward networks, while a readout at several steps gives a different limit, and the shared weights produce larger corrections at finite size~\cite{Segadlo2022}.
Two recent theories describe Bayesian learning in recurrent networks, the dynamical mean-field theory of trained networks of Clark \emph{et al.}~\cite{Clark2026} and the mean-field kernel theory of Bauer \emph{et al.}~\cite{Bauer2026}. Both are limited to a number of training sequences that stays finite as the number of neurons grows. Their order parameters, the correlations of the activities or the kernels, are $PT\times PT$ matrices, defined for every pair of training sequences and times, so that their number grows with the training set. Trained recurrent networks with as many training sequences as neurons have therefore remained out of reach.

\begin{figure*}[t]\centering\includegraphics[width=\textwidth]{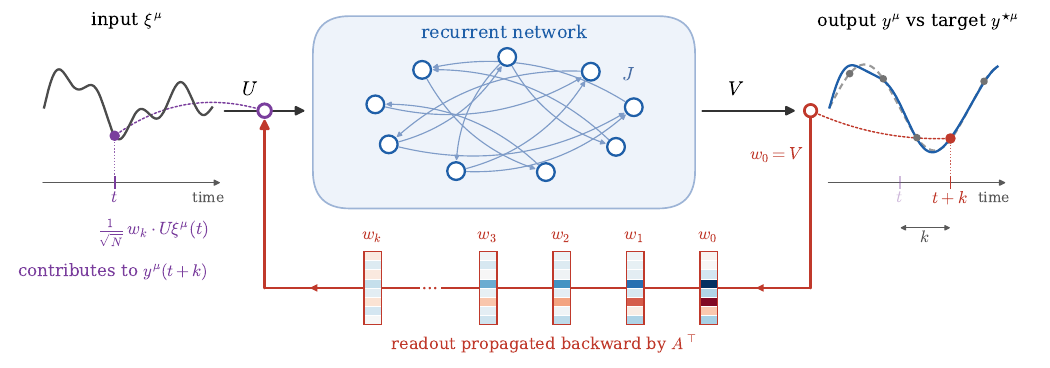}
\caption{Two ways to trace, in a linear recurrent network unrolled in time, how an input reaches a later output. The input field $U\xi(t)$, injected at time $t$, can be propagated forward by the recurrent weights, one step at a time, and read out at time $t+k$. Equivalently, the readout vector $V$ can be propagated backward by $k$ applications of $A^\top$, the transpose of the one-step propagator, to give the back-propagated readout $w_k$ (red path). The scalar product of $w_k$ with the input field, taken where the backward path reaches the input (purple open circle), divided by $\sqrt N$, gives its contribution to the output at time $t+k$. Purple marks the input at time $t$, and red the output at time $t+k$, from which the readout is propagated backward. The vectors show eight of their entries, one per neuron, in a random recurrent network, with color for sign and size. In the output panel the solid curve is the output of the network and the dashed curve the target, and dots mark the times at which the output is compared with a target.}\label{fig:schematic}\end{figure*}

We observe that trained recurrent networks with as many patterns as neurons become tractable if one follows how inputs reach the outputs backward in time, from the readout to the inputs (Fig.~\ref{fig:schematic}). For linear units, the contribution of an input to an output $k$ steps later can be traced forward through the dynamics, or obtained by propagating the readout backward by $k$ steps and taking its scalar product with the input field. This back-propagated readout is the same for all training sequences. Averaging over the Gaussian input weights leaves only the scalar products of the $T$ back-propagated readouts, a $T\times T$ matrix that we call the backward covariance, whose size does not depend on the number of patterns.

At large $N$ the backward covariance follows from a forward--backward self-consistency, since it sets the statistics of the outputs while the fit to the targets shapes the back-propagated readouts that the same recurrent weights must generate at every step (Sec.~\ref{sec:theory}), and its distribution is exact at any $N\ge T$, so that the large-$N$ limit is the only approximation of the linear theory and finite networks can be compared with the theory at their own size.

The backward covariance also explains why learning adds a low-rank structure to full-rank recurrent weights~\cite{Sussillo2009,Schuessler2020,Pellegrino2023}, a structure that low-rank network models impose by construction~\cite{Mastrogiuseppe2018}, and it predicts the rank of this structure and, at large $N$, its eigenvalues. The learned eigenvalues track the time scales of the target dynamics. Depending on the task and on the number of patterns, they leave the random bulk as outliers or stay hidden inside it, so outliers are not a necessary signature of what a network has learned (Sec.~\ref{sec:linear}).

In the proportional regime nonlinear units raise a second difficulty. With a finite number of patterns, the dynamical mean-field theory of Clark \emph{et al.} handles nonlinear units through the correlations of the activities on every pair of training sequences and times. In the proportional regime $P\sim N$, these correlations would become extensive, and a network can be treated exactly only when its activities are linear in its inputs. A way forward is to make the network linear again, by replacing each activity with a linear response to its field plus Gaussian noise of matched statistics, an idea known as Gaussian equivalence. In Bayesian learning the training data are given and the randomness is that of the weights, so the equivalence must be taken over the weights, with statistics computed on the given sequences, and it must hold at every step, where the recurrent dynamics correlates the activities across sequences and times.

Such an equivalence has been missing. The known Gaussian equivalences are averages over random inputs, for random features, kernel matrices and structured data models~\cite{ElKaroui2010,PenningtonWorah2017,MeiMontanari2022,HuLu2023,Goldt2020,Goldt2022}, and for untrained recurrent networks a related linear equivalence holds at fixed recurrent weights~\cite{ShenHu2026,ClarkLE2026,Wakhloo2026}. For random features at given data, the Gram matrix of the activities has a deterministic equivalent over the random weights~\cite{Louart2018}, which describes untrained weights and does not enter a learning problem. At given training inputs, theories of networks with one hidden layer treat the readout of the hidden activities as Gaussian over the weights, by a central limit theorem~\cite{BreuerMajor1983,BardetSurgailis2013,Pacelli2023,Baglioni2025}, but only for that layer, and not as an equivalence that could be applied at every step of a dynamics. We formulate it for recurrent networks, as a fixed-data Gaussian equivalence, and with it extend the theory to nonlinear units, which are again described by the backward covariance (Sec.~\ref{sec:nonlinear}).

Finally, the dynamical mean-field theory of recurrent networks trained with few patterns in the maximal-update parametrization~\cite{Clark2026,Bauer2026}, in the case of linear units, and the kernel renormalization of deep linear~\cite{LiSompolinsky2021} and one-hidden-layer~\cite{Pacelli2023} feedforward networks appear as special cases of the backward description (Sec.~\ref{sec:duality}).

\section{Model}\label{sec:model}
We consider a leaky recurrent network of $N$ neurons with recurrent weights $J$, input weights $U$ and readout weights $V$, trained on $P$ sequences labeled by $\mu=1,\dots,P$. When presented with an input sequence of $N_0$-dimensional inputs $\xi^\mu(t)$, at the times $t=1,\dots,T$, the network produces an output sequence $y^\mu(t)$, which we compare with a target sequence $y^{\star\mu}(t)$. Its fields $h^\mu(t)\in\mathbb R^N$ evolve in discrete time according to
\begin{equation}\label{eq:model}
\begin{aligned}
h^\mu(t)&=a\,h^\mu(t-1)+\frac{\tilde g}{\sqrt N}J\,\phi\big(h^\mu(t-1)\big)+U\xi^\mu(t),\\
y^\mu(t)&=\frac1{\sqrt N}V\cdot\phi\big(h^\mu(t)\big),
\end{aligned}
\end{equation}
with $h^\mu(0)=0$ and $\phi(0)=0$, where $\phi(h^\mu)$ are the activities and the output is read out from the activities through $V$. The leak $0\le a<1$ is the fraction of a field that survives one step, and we write the coupling strength as $\tilde g=(1-a)\,g$. Until Sec.~\ref{sec:nonlinear} the units are linear, $\phi(h)=h$, fields and activities coincide, and each step applies the one-step propagator $A$,
\begin{equation}\label{eq:euler}
h^\mu(t)=A\,h^\mu(t-1)+U\xi^\mu(t),\qquad A=a\Id+\frac{\tilde g}{\sqrt N}J.
\end{equation}
The gain $g$ alone decides the stability of the random linear network, which is stable for $g<1$ at any leak. Indeed, the eigenvalues of $J/\sqrt N$ in the random network fill the unit disc at large $N$, and those of $A$ a disc of radius $\tilde g=(1-a)\,g$ centered at $a$, which lies inside the unit circle when $g<1$.

The leak sets the time scale of the network, and the same model also describes networks in continuous time. With $a=1-\Delta t$ and $\tilde g=\Delta t\,g$, Eq.~\eqref{eq:model} is the Euler discretization with step $\Delta t$ of the continuous-time network
\begin{equation}\label{eq:ode}
\frac{dh^\mu}{d\tau}=-h^\mu+\frac g{\sqrt N}J\,\phi(h^\mu)+\frac U{\sqrt{N_0}}\,x^\mu(\tau),
\end{equation}
driven by the inputs $x^\mu(\tau)$ in continuous time. The inputs of the discrete network are their values at the start of each step, $\xi^\mu(t)=\Delta t\,x^\mu\big((t-1)\Delta t\big)/\sqrt{N_0}$. The theory therefore applies at any fixed step size and number of steps. Its continuum limit, where the number of steps grows, is discussed in Appendix~\ref{app:dt}.

We describe learning in a Bayesian framework, in which all weights $\theta=(J,U,V)$ are learned and a trained network is a sample of the posterior distribution of the weights given the training set. We choose a standard Gaussian prior $\mathcal P(\theta)$, in which all weights are independent with zero mean and unit variance, and we assume that the targets are observed with independent Gaussian noise of variance $\beta^{-1}$, so that the training set $\mathcal D=\{\xi^\mu,y^{\star\mu}\}_{\mu=1}^P$ has probability
\begin{equation}\label{eq:lik}
\mathcal P(\mathcal D|\theta)=\prod_{\mu=1}^P\prod_{t=1}^T\sqrt{\frac\beta{2\pi}}\,e^{-\frac\beta2(y^\mu(t)-y^{\star\mu}(t))^2},
\end{equation}
where the outputs $y^\mu(t)$ depend on the weights $\theta$ through Eq.~\eqref{eq:model}. The posterior distribution of the weights is
\begin{equation}\label{eq:posterior}
\mathcal P(\theta|\mathcal D)=\frac{\mathcal P(\mathcal D|\theta)\,\mathcal P(\theta)}Z,\qquad Z=\E_{\rm prior}\,\mathcal P(\mathcal D|\theta),
\end{equation}
with $\E_{\rm prior}$ the average over $\mathcal P(\theta)$. Equivalently, $\mathcal P(\theta|\mathcal D)\propto e^{-E(\theta)}$ with the cost function
\begin{equation}\label{eq:cost}
\begin{split}
&E(J,U,V)=\frac\beta2\sum_{\mu=1}^P\sum_{t=1}^T\big(y^\mu(t)-y^{\star\mu}(t)\big)^2\\
&\quad+\frac12\big(\|J\|^2+\|U\|^2+\|V\|^2\big),
\end{split}
\end{equation}
the sum of the training error and an $L_2$ regularization. The posterior is the Gibbs distribution of this cost, with the precision $\beta$ of the labels as inverse temperature, and its partition function $Z$ is the evidence of the training set. Networks trained on this cost by noisy gradient descent, a Langevin dynamics with gradients computed by back-propagation through time, are samples of the posterior once training has reached equilibrium. We consider the proportional regime $N,N_0,P\to\infty$ with fixed ratio $\alpha=P/N_0$ of training sequences to input dimensions, fixed $N_0/N$ and fixed sequence length $T$. In this regime learning changes the statistics of the recurrent and readout weights, unlike in the infinite-width limit, in which $P$ stays fixed as $N$ grows, the outputs are a Gaussian process~\cite{Lee2018,Yang2019}, and all weights keep their prior statistics. We measure performance by the generalization error, the squared error of a trained network on a new input sequence $\xi^0$ against the noise-free target, averaged over the posterior and over time steps,
\begin{equation}\label{eq:eps}
\varepsilon_{\rm test}=\frac1T\sum_{t=1}^T\E_{\xi^0}\big\langle\big(y^0(t)-y^{\star0}(t)\big)^2\big\rangle_{\rm post},
\end{equation}
where $\langle\cdot\rangle_{\rm post}$ is the average over the posterior~\eqref{eq:posterior}.

\section{Forward--backward self-consistency}\label{sec:theory}
Solving the dynamics~\eqref{eq:euler} shows that the linear network acts as a linear filter of the input fields $U\xi^\mu(t)$, whose output at time $t$ collects the inputs received at all earlier steps,
\begin{equation}\label{eq:ydirect}
y^\mu(t)=\frac1{\sqrt N}\sum_{k=0}^{t-1}w_k\cdot U\xi^\mu(t-k),\qquad w_k=(A^\top)^kV .
\end{equation}
The input field $U\xi^\mu(t-k)$ is carried to the output by $A^k$, and contracting $A^kU\xi^\mu(t-k)$ with $V$ is the same as contracting the input field with $w_k$, the readout propagated backward through $k$ steps of the dynamics (Fig.~\ref{fig:schematic}, red path). We call the $w_k$ the back-propagated readouts, or adjoints, since they obey the transposed recursion that back-propagation through time uses to carry errors to earlier times. The input at delay $k$ is thus read out by the same vector $w_k$ for every training sequence, and the recurrent and readout weights enter the outputs only through these $T$ vectors.

We take the average over the weights that defines $Z$, Eq.~\eqref{eq:posterior}, in two steps (Appendix~\ref{app:msrj}). The average over the input weights, which enter the outputs linearly, leaves a function of the recurrent and readout weights that depends on them only through the statistics of the $w_k$. The average over the recurrent and readout weights, which generate the $w_k$, then determines these statistics in trained networks.

\subsection{Path integral and back-propagated readouts}
The weights enter the outputs, and hence the cost~\eqref{eq:cost}, nonlinearly, through powers of the propagator $A$. To average over them we first write each Gaussian factor of the likelihood as a Fourier integral over a variable $\hat\epsilon_{\mu t}$ conjugate to the output error $\epsilon^\mu(t)=y^\mu(t)-y^{\star\mu}(t)$ (the hat marks conjugate variables throughout),
\begin{equation}\label{eq:fourier}
Z=\int\frac{d^{PT}\hat\epsilon}{(2\pi)^{PT}}\,e^{-\frac{\hat\epsilon^\top\hat\epsilon}{2\beta}}\,\E_{\rm prior}\,e^{-i\hat\epsilon^\top\epsilon},
\end{equation}
with $\hat\epsilon^\top\epsilon=\sum_{\mu=1}^P\sum_{t=1}^T\hat\epsilon_{\mu t}\,\epsilon^\mu(t)$, linear in the outputs. We then write $Z$ as a path integral over the dynamics, in the Martin--Siggia--Rose--De~Dominicis--Janssen formalism~\cite{HeliasDahmen2020}, in which the activities become integration variables. Each update~\eqref{eq:euler} is imposed by a $\delta$-function, written as an integral over an auxiliary variable, the response field $\hat h^\mu(t)\in\mathbb R^N$ of each pattern and time. At fixed weights the activities then appear only linearly in the exponent, and integrating them out forces the response fields to obey, with $\hat h^\mu(T+1)=0$,
\begin{equation}\label{eq:hrecmain}
\hat h^\mu(t)=A^\top\hat h^\mu(t+1)+\frac{\hat\epsilon_{\mu t}}{\sqrt N}V,
\end{equation}
a recursion that runs backward in time, driven by the conjugate variables at the output times. Its solution is a linear combination of the back-propagated readouts,
\begin{equation}\label{eq:yw}
\hat h^\mu(t)=\frac1{\sqrt N}\sum_{k=0}^{T-t}\hat\epsilon_{\mu,t+k}\,w_k .
\end{equation}
For linear units this step is exact, and it shows that the response fields of all patterns are combinations of the same $T$ vectors $w_k$, with coefficients $\hat\epsilon_{\mu t}$ that differ between patterns.

It is interesting to note that the same recursion appears in gradient training, where the gradient of the training error with respect to the activity $h^\mu(t)$, called the costate in optimal control~\cite{Pontryagin2018,BrysonHo1969}, collects the errors at all later times through the same readouts,
\begin{equation}\label{eq:costate-main}
p^\mu(t)=\frac\beta{\sqrt N}\sum_{k=0}^{T-t}w_k\,\epsilon^\mu(t+k),
\end{equation}
and obeys Eq.~\eqref{eq:hrecmain} driven by $\beta\epsilon$ instead of $\hat\epsilon$. The reason is that the variables $\hat\epsilon$, being conjugate to the output errors, have at fixed weights the mean $i\langle\hat\epsilon\rangle_{\hat\epsilon}=\beta\epsilon$, so that in every network the response fields coincide on average with the costates, $i\langle\hat h^\mu(t)\rangle_{\hat\epsilon}=p^\mu(t)$, where $\langle\cdot\rangle_{\hat\epsilon}$ is the average over $\hat\epsilon$ at fixed weights (Appendix~\ref{app:costate}). The identity holds network by network, whereas the posterior averages of both sides vanish, since reversing the signs of $U$ and $V$ leaves the outputs unchanged and reverses the back-propagated readouts. Response fields have also been identified with control variables in stochastic dynamics~\cite{DeGiuli2025}.

After the integration over the activities, the input weights appear only in the scalar products of the response fields~\eqref{eq:yw} with the input fields, which are linear in them, and their Gaussian average involves the Gram matrix $G^{\mu\nu}(s,s')=\xi^\mu(s)\cdot\xi^\nu(s')$ of the inputs and the $T\times T$ matrix of the scalar products of the back-propagated readouts,
\begin{equation}\label{eq:Qdef}
Q_{kk'}=\frac1N\,w_k\cdot w_{k'},
\end{equation}
which we call the backward covariance. The average over $U$ gives $e^{-\frac12\hat\epsilon^\top K_Q\hat\epsilon}$, with the $PT\times PT$ matrix
\begin{equation}\label{eq:SigmaQ}
(K_Q)_{(\mu t),(\nu t')}=\sum_{s=1}^t\sum_{s'=1}^{t'}Q_{t-s,t'-s'}\,G^{\mu\nu}(s,s').
\end{equation}
The remaining integral over the conjugate variables is Gaussian, and with $y^\star$ the vector of the $PT$ targets it gives, exactly at any $N$ and for any inputs and targets,
\begin{equation}\label{eq:ZQ}
\begin{gathered}
Z=(2\pi)^{-\frac{PT}2}\,\E_{J,V}\,e^{-\frac12\Psi(Q)},\\
\Psi(Q)=y^{\star\top}\big(K_Q+\beta^{-1}\Id\big)^{-1}y^\star+\log\det\big(K_Q+\beta^{-1}\Id\big).
\end{gathered}
\end{equation}
Up to a constant, $\frac12\Psi$, which we call the task energy, is minus the log-likelihood of the targets for Gaussian outputs with zero mean and covariance $K_Q$, observed with noise of variance $\beta^{-1}$, so that $K_Q+\beta^{-1}\Id$ is the covariance of the noisy outputs. At fixed recurrent and readout weights the outputs are thus Gaussian over the input weights, with covariance $K_Q$, which we call the kernel. Since this holds for any inputs, the outputs form a Gaussian process in the inputs. The backward covariance enters the kernel linearly, and learning renormalizes the kernel through it. The backward covariance $Q$ is the order parameter of the theory, since the recurrent and readout weights enter only through it (Fig.~\ref{fig:selfcons}a), and its size does not grow with the number of patterns.

\subsection{The entropy of the backward covariance}
It remains to average over $J$ and $V$, that is, to compute the probability that random weights produce back-propagated readouts with a given backward covariance, which defines its entropy. We compute it again with a path integral, as in dynamical mean-field theory, but now over the backward trajectories of single neurons rather than over their activities. Each neuron $i$ has a backward trajectory $\mathbf w_i=(w_{i0},\dots,w_{i,T-1})$, with $w_{ik}=(w_k)_i$, the values it takes as the readout is propagated backward, and the backward covariance is the empirical covariance of these trajectories, $Q=\frac1N\sum_i\mathbf w_i\mathbf w_i^\top$. We impose this definition with a $\delta$-function, represented with a conjugate matrix $\hat Q$ that reweights each trajectory by $e^{-\frac12\mathbf w_i^\top\hat Q\mathbf w_i}$.

The trajectories follow the recursion $w_0=V$, $w_{k+1}=A^\top w_k$, a linear dynamics in which the lag plays the role of time. Imposing it with response fields makes the $w_k$ integration variables, in which $J$ appears linearly, so that the average over $J$ is Gaussian. The backward inputs $\zeta_{ik}=(J^\top w_k)_i/\sqrt N$, which the transposed recurrent weights deliver to the backward trajectory of neuron $i$ at each lag, become Gaussian, independent across neurons, with covariance $w_k\cdot w_{k'}/N=Q_{kk'}$, and at a prescribed backward covariance the problem reduces to $N$ independent copies of a free backward process, one per neuron,
\begin{equation}\label{eq:oneneuron}
\begin{gathered}w_{i0}=V_i,\qquad w_{i,k+1}=a\,w_{ik}+\tilde g\,\zeta_{ik},\\ \langle\zeta_{ik}\zeta_{ik'}\rangle=Q_{kk'},\end{gathered}
\end{equation}
with $V_i$ standard Gaussian, in which the backward trajectory of each neuron is driven by a Gaussian backward input whose covariance is the backward covariance itself. It is the dynamical mean-field description of the back-propagated readouts, in which the lag plays the role of time and each neuron receives, through the transposed weights, the back-propagated readouts of the other neurons in place of their activities. We denote by $\Sigma_0(Q)$ the covariance of the trajectory of this free backward process. Averaging the reweighting over it gives
\begin{equation}\label{eq:Zaction}
Z\propto\int dQ\,d\hat Q\,e^{N\mathcal S(Q,\hat Q)},
\end{equation}
with the action
\begin{equation}\label{eq:action}
\mathcal S=\frac12\tr\hat QQ-\frac12\log\det\big(\Id+\Sigma_0(Q)\,\hat Q\big)-\frac1{2N}\Psi(Q).
\end{equation}
The action depends only on the $T(T+1)$ independent entries of $Q$ and $\hat Q$, so that at large $N$ the integral is dominated by its saddle point, where
\begin{equation}\label{eq:mf}
Q=\big(\Sigma_0(Q)^{-1}+\hat Q\big)^{-1}.
\end{equation}
The free trajectories, reweighted by $\hat Q$, thus reproduce the backward covariance. The reweighting is set by the task, through the derivative of the task energy with respect to $Q$, and by the dependence of the covariance $\Sigma_0$ of the free process on the backward covariance. The backward covariance determines the kernel, a forward quantity, and the task acting on the outputs shapes the statistics of the backward trajectories, which in turn determine the backward covariance, a loop that we call forward--backward self-consistency. For deep feedforward networks, forward--backward equations were derived by Fischer \emph{et al.}~\cite{Fischer2024} for kernels over all pairs of training inputs, whereas the backward trajectories here are shared by all patterns and their statistics do not grow with the training set. In recurrent networks these statistics also depend on the backward covariance through $\Sigma_0$, since each back-propagated readout is produced from the previous one by the same weights. In deep feedforward networks each layer has its own weights, the order parameter is one scalar per layer, and there is no such dependence~\cite{LiSompolinsky2021,Pacelli2023}.

Without a task the reweighting vanishes, $\hat Q=0$, and $Q=Q_0$, where
\begin{equation}\label{eq:K0}
Q_0=\Sigma_0(Q_0)
\end{equation}
corresponds to the dynamical mean-field equation of the random network, written for the backward trajectories. $Q_0$ is the typical backward covariance of a random network before training, and it remains the backward covariance in the infinite-width limit at fixed $P$, where the task cannot move it, and where the outputs have the fixed kernel $K_{Q_0}$, the Gaussian-process kernel of the random recurrent network~\cite{Yang2019,Alemohammad2021}. There the weights still move to fit the data, each by a small amount, but the statistics of the back-propagated readouts, and with them the kernel, remain those of the random network.

To obtain the entropy of the backward covariance, we use Eq.~\eqref{eq:mf} to eliminate the conjugate $\hat Q$ at fixed $Q$, which turns the first two terms of the action into
\begin{equation}\label{eq:costA}
\mathcal A(Q)=-\frac12\Big[\tr\Sigma_0^{-1}Q-T+\log\det\Sigma_0-\log\det Q\Big],
\end{equation}
and $N\mathcal A(Q)$ is the entropy of the backward covariance to leading order in $N$. Up to a constant independent of $Q$ the saddle point becomes a maximization over the backward covariance alone,
\begin{equation}\label{eq:summary}
\frac1N\log Z\simeq\max_Q\Big[\mathcal A(Q)-\frac1{2N}\Psi(Q)\Big],
\end{equation}
and the learned backward covariance is the one that best balances the entropy against the task energy.

For the linear network the saddle point is the only approximation, since Eq.~\eqref{eq:ZQ} is exact and reads $Z=(2\pi)^{-PT/2}\int dQ\,\mathcal P_N(Q)\,e^{-\frac12\Psi(Q)}$, with $\mathcal P_N(Q)$ the probability density of the backward covariance under the prior. We derive this density exactly at finite $N$, under conditions stated with the derivation,
\begin{equation}\label{eq:pQexact}
\mathcal P_N(Q)\propto(\det Q)^{-\frac{T+1}2}\,e^{N\mathcal A(Q)},
\end{equation}
and at large $N$ it gives back Eq.~\eqref{eq:summary}. It is a self-consistent Wishart distribution, the distribution of the empirical covariance of $N$ Gaussian vectors~\cite{Muirhead1982}, here the backward trajectories of the neurons, whose covariance $\Sigma_0(Q)$ is set by the backward covariance that they produce, because the same recurrent weights generate the readouts at every lag.

\section{Learning in linear networks}\label{sec:linear}
\begin{figure*}[t]\centering\includegraphics[width=\textwidth]{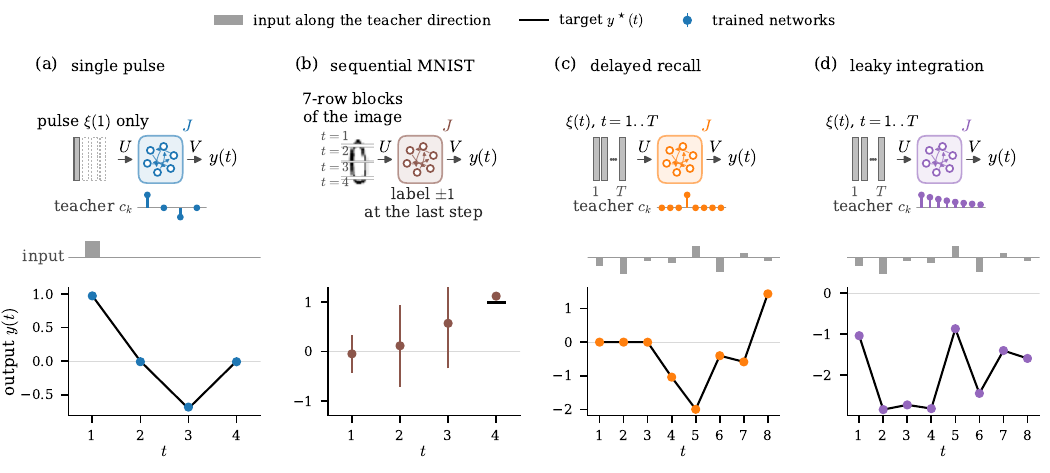}
\caption{Tasks and outputs of trained networks. Top: the network, its input sequence (in (a) only the first step carries an input) and the impulse response $c_k$ of the teacher (stems, in (b), without a teacher, the target in words). Bottom: one training sequence, with the input projected along the teacher direction (gray bars above (a), (c) and (d), on their own scale), the target (line, in (b) a horizontal mark at the last step), and the mean and standard deviation of the outputs of trained networks, sampled from the Gibbs distribution at $\beta=500$ (dots, with error bars visible only at the steps of (b) without a target, where the data do not constrain the outputs). (a)~Damped oscillation applied to a single pulse ($N=100$, $T=4$, $\alpha=1$, $g=0.9$). (b)~Sequential MNIST, our short version of it: images of zeros and ones, downsampled to $28\times14$ pixels and presented in four blocks of seven rows, with the label as target at the last step ($N=100$, $N_0=98$, $\alpha=0.5$, $g=0.9$). (c),(d)~Delayed recall and leaky integration with inputs at every step ($N=200$, $T=8$, $\alpha=4$, $g=0.5$ and $g=0.4$). Figure~\ref{fig:tasks} uses $\beta=100$ for sequential MNIST. Parameters and sampling are given in Appendices~\ref{app:tasks}, \ref{app:nlexp} and~\ref{app:num}.}\label{fig:taskschem}\end{figure*}

In a linear network the weights reach the outputs only through the back-propagated readouts, so the effect of training can be read on their backward covariance, which moves away from its random-network value $Q_0$, Eq.~\eqref{eq:K0}, as soon as the task energy is comparable to the entropy of the backward covariance. Two questions follow: how is the learned backward covariance expressed in the connectivity and what it does it do to the predictions of the network on new data? The theory answers both, after training the recurrent weights are a random matrix plus a structured part of low rank, whose eigenvalues the backward covariance predicts, and the generalization error of the theory agrees with that of trained networks across tasks and numbers of patterns.

To test these predictions we choose tasks where generalization, and not only the fit of the training set, can be measured, and the structure that learning should produce is known. A linear network can only realize a linear filter of its inputs, since by Eq.~\eqref{eq:ydirect} its output is a sum of the inputs at earlier times, each weighted through the back-propagated readout of its delay. We therefore generate the targets with a teacher, a linear filter applied to the projection of the inputs on a fixed direction $u_\star$,
\begin{equation}\label{eq:teacher}
y^{\star\mu}(t)=\sum_{s=1}^tc_{t-s}\,u_\star\cdot\xi^\mu(s),
\end{equation}
where the impulse response $c_k$ is the output produced $k$ steps after a unit input, and the norm of $u_\star$ sets the amplitude of the targets. In these tasks the inputs are isotropic, with independent Gaussian entries of variance $1/N_0$, and the generalization error, Eq.~\eqref{eq:eps}, is measured on new input sequences from the same distribution. The impulse response of the teacher is a sum of modes $z^k$, and each pole $z$ of the teacher is an eigenvalue of the propagator in a network of minimal size that reproduces it~\cite{Hespanha2018}, corresponding to the eigenvalue $\lambda_J=(z-a)/\tilde g$ of $J/\sqrt N$. To compare what the networks learn with the teacher, we mark the poles at these positions in the spectra of $J/\sqrt N$.

\begin{figure}[!tbp]\centering\includegraphics[width=\columnwidth]{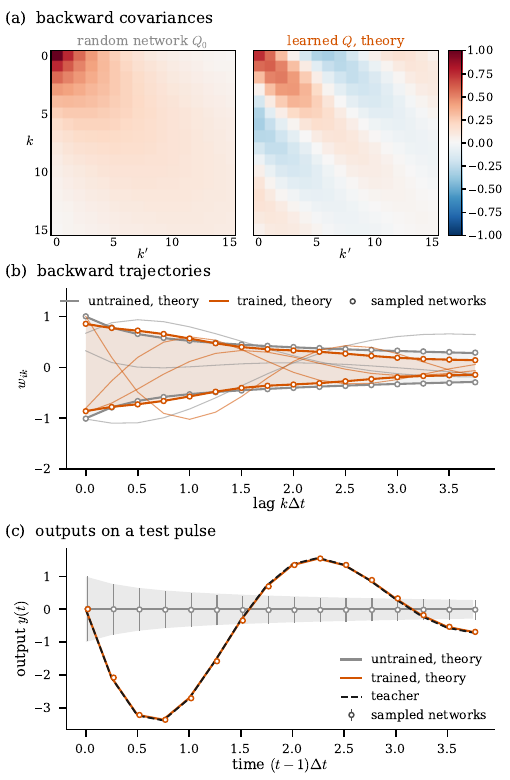}
\caption{Learning in a linear network: backward covariance, backward trajectories and predictions, for a teacher whose impulse response is a damped oscillation in physical time. (a)~The backward covariance $Q_0$ of the random network and the learned backward covariance $Q$ of the theory (red positive, blue negative). (b)~Backward trajectories $w_{ik}$ of single neurons against the lag, in untrained (prior, gray) and trained (posterior, orange) networks: one standard deviation from $Q_0$ and $Q$ (lines and bands), root mean square over the neurons of the networks (circles) and three neurons of one network (thin lines). (c)~Outputs on a test pulse $\xi^0$ at the first step, the one with the largest absolute projection on the teacher direction among $200$ random draws, in untrained (gray) and trained (orange) networks: theory mean and one standard deviation (line and band), mean and standard deviation over the networks (circles with bars), and the teacher (dashed). Parameters: $T=16$, $\Delta t=0.25$, $N=N_0=100$, $\alpha=0.6$, $\beta=100$, $g=0.9$, inputs at every step.}\label{fig:selfcons}\end{figure}

We use four tasks, shown with one training sequence each in Fig.~\ref{fig:taskschem} and with the spectra and errors of the trained networks in the columns of Fig.~\ref{fig:tasks}, chosen so that each teacher has an elementary type of pole. Each task represents a common computation studied in neuroscience. In the single pulse the input arrives only at the first step and the target is a damped oscillation, the response of an oscillator to a brief stimulus, as in the rotational dynamics of motor cortex~\cite{Churchland2012}, and its poles are a complex pair (Figs.~\ref{fig:taskschem}a and~\ref{fig:tasks}a,e). In delayed recall, the inputs arrive at every step and the target is the input received a fixed number of steps earlier, a minimal form of working memory~\cite{Ganguli2008,Goldman2009}, and the delay is a multiple pole at the origin (Figs.~\ref{fig:taskschem}c and~\ref{fig:tasks}c,g). In leaky integration the target is an exponentially weighted sum of past inputs, as in the accumulation of evidence~\cite{GoldShadlen2007,Mante2013}, and its pole is real (Figs.~\ref{fig:taskschem}d and~\ref{fig:tasks}d,h). The fourth task has no teacher. In our short version of sequential MNIST~\cite{LeCun1998,Le2015}, images of handwritten zeros and ones are downsampled and presented as a few blocks of rows, one block per step, and the target is the label of the digit at the last step. In all other tasks the input dimension equals the number of neurons, $N_0=N$, whereas here it is set by the images, and we use $\alpha=P/N$. The generalization error is measured on held-out images (Figs.~\ref{fig:taskschem}b and~\ref{fig:tasks}b,f).

For all tasks we compare the theory against networks sampled from the Gibbs distribution and against the infinite-width limit, where the backward covariance stays at $Q_0$ and the kernel is fixed. At a given backward covariance the outputs of the network on a new sequence are Gaussian over the posterior. Their mean is the prediction of kernel regression on the training data with the kernel $K_Q$, and their variance measures how much single networks drawn from the posterior differ from this mean. The generalization error of a network drawn from the posterior is the squared error of the kernel regression mean plus its variance, and the theory evaluates the backward covariance at the saddle point (Appendix~\ref{app:linear}).

We first look at the learned backward covariance itself, for a teacher whose impulse response is a damped oscillation in physical time, with inputs at every step (Fig.~\ref{fig:selfcons}). The learned backward covariance differs visibly from $Q_0$ (Fig.~\ref{fig:selfcons}a). Learning changes the statistics of the backward trajectories of single neurons, whose covariance is the backward covariance, as the variances of the trajectories in trained networks confirm (Fig.~\ref{fig:selfcons}b), and with them the outputs of the network on new inputs, which move toward those of the teacher (Fig.~\ref{fig:selfcons}c).

\subsection{Low-rank structure induced by learning}\label{sec:gen}\label{sec:tasks}\label{sec:lowrank}
The theory predicts that learning adds to the random recurrent weights a structured part of low rank, whose eigenvalues are set by the backward covariance. The task acts on the network only through its $T$ back-propagated readouts, each obtained from the previous by the transposed propagator, $w_{k+1}=A^\top w_k$. Since $A^\top=a\Id+\tilde gJ^\top/\sqrt N$, the readouts determine where the recurrent weights send each of them, $J^\top w_k/\sqrt N=(w_{k+1}-a\,w_k)/\tilde g$ for $k=0,\dots,T-2$. The recurrent weights thus map each readout onto a linear combination of itself and the next one, which for $k\le T-3$ stays within the span of $w_0,\dots,w_{T-2}$. Projecting back onto the space spanned by these readouts, the action of $J^\top/\sqrt N$ is therefore a $(T-1)\times(T-1)$ matrix $C$, which depends on the network weights only through the backward covariance (Appendix~\ref{app:spectrum}). We call its  $T-1$ eigenvalues $\lambda_{\rm c}$ the learned eigenvalues, since they describe the action of the recurrent weights that the data constrain over the $T$ steps of the sequences. In a random network the recurrent weights send each readout in a new direction, nearly orthogonal to all earlier readouts, so that at large $N$ the learned eigenvalues are close to zero. Training aligns the readouts with the temporal structure of the task and moves the learned eigenvalues outward, while in the directions that the readouts do not explore the recurrent weights keep the distribution they had before training.

\begin{figure*}[t]\centering\includegraphics[width=\textwidth]{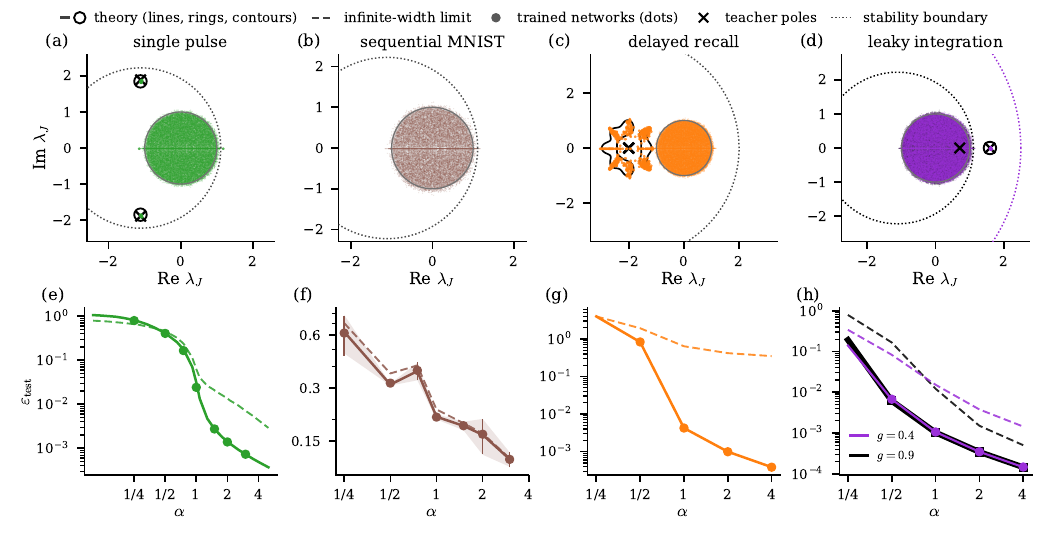}
\caption{Spectra and generalization errors of trained linear networks on the four tasks of Fig.~\ref{fig:taskschem}, at the inverse temperature $\beta=500$, and $\beta=100$ for sequential MNIST. Leaky integration is shown at two gains, $g=0.4$ (purple) and $g=0.9$ (black). (a)--(d)~Eigenvalues $\lambda_J$ of $J/\sqrt N$: trained networks (dots, larger beyond the edge of the bulk at finite $N$) and the theory at the same $N$, from networks drawn from the finite-$N$ law of the backward covariance, shown as rings for isolated outliers and as contours for spread groups of outliers. Crosses: teacher poles. Gray: the unit disc that bounds the random spectrum. Dotted: the stability boundary $|a+\tilde g\lambda_J|=1$, one per gain. Single pulse at $\alpha=2$, MNIST at $\alpha=3$, other tasks at $\alpha=4$. In (b) the learned eigenvalues stay inside the bulk, and neither the theory nor the trained networks have isolated outliers. (e)--(h)~Generalization error against $\alpha$: theory (solid), infinite-width limit (dashed) and trained networks (symbols, squares for $g=0.9$ in (h)), with standard errors over training sets (band and bars). Single pulse: $N=200$, $T=4$, $g=0.9$. MNIST: $N=100$, $T=4$, $g=0.9$. Delayed recall and leaky integration: $N=200$, $T=8$, with $g=0.5$ for delayed recall. Training sets, sampling and parameters are given in Appendices~\ref{app:tasks}, \ref{app:nlexp} and~\ref{app:num}.}\label{fig:tasks}\end{figure*}

The learned connectivity is thus a random matrix plus a structured part of rank at most $T-1$. The two parts are correlated, because the readouts that define the structured part are generated by the random recurrent weights~\cite{Schuessler2020PRR}. Low-rank structure on top of a random bulk is imposed in FORCE learning~\cite{Sussillo2009}, observed in recurrent networks trained by gradient descent~\cite{Schuessler2020}, and assumed in low-rank network models~\cite{Mastrogiuseppe2018}, some of them without a random part~\cite{Beiran2021,Dubreuil2022}. Given the readouts, any recurrent matrix can be split in this way. What the theory adds is the distribution of the two parts after Bayesian learning, namely a structured part whose rank is determined by the length of the sequences and whose eigenvalues are set by the backward covariance, and a random part that keeps its distribution from before training (Appendix~\ref{app:spectrum}).

Whether the structured part is visible in the spectrum depends on where its eigenvalues lie. At large $N$ a learned eigenvalue outside the unit disc, which the random part fills, is an outlier of $J/\sqrt N$. A learned eigenvalue inside the disc is not an eigenvalue of $J/\sqrt N$. The structure is present in the backward covariance, but it produces no outlier and is hidden in the bulk. With a finite number of neurons the outliers are displaced from the learned eigenvalues, both because the backward covariance fluctuates and because the random part pulls on them, most strongly near the edge of the disc. We therefore compare trained networks with networks drawn from the finite-$N$ distribution of the backward covariance, at the same number of neurons (Appendix~\ref{app:finitespec}).

\begin{figure*}[t]\centering\includegraphics[width=\textwidth]{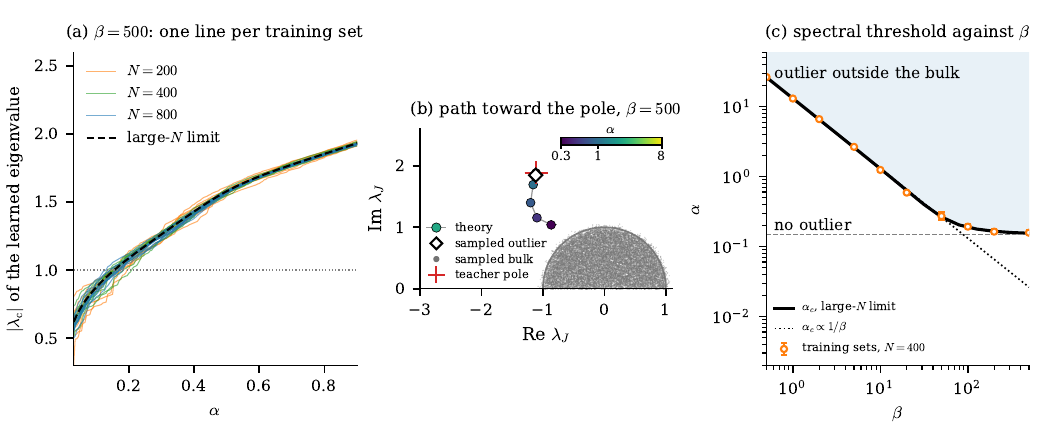}
\caption{When the learned pair of the single pulse becomes an outlier. (a)~Modulus of the leading learned eigenvalue $\lambda_{\rm c}$ against $\alpha$, one line per training set at each of $N=200$, $400$ and $800$, and the large-$N$ limit (dashed). Above $1$ it is an outlier of $J/\sqrt N$ at large $N$. (b)~Path of the learned outlier in the upper half plane as $\alpha$ grows (color) toward the teacher's pole (cross), from networks drawn from the finite-$N$ law of the backward covariance at $N=200$ (mean and standard deviation), over the eigenvalues of networks sampled at $\alpha=2$ (gray: bulk, diamond: outlier). (c)~Threshold $\alpha_c$, the value of $\alpha$ at which $|\lambda_{\rm c}|$ reaches $1$, against the inverse temperature: the large-$N$ limit (line) separates the region where the learned mode is an outlier (shaded) from the one where it is hidden in the bulk, with the high-temperature law $\alpha_c\propto1/\beta$ (dotted), the zero-temperature limit (dashed), and the theory on training sets at $N=400$ (circles, mean and standard deviation). Parameters: $T=4$, $g=0.9$, and $\beta=500$ in (a) and (b).}\label{fig:threshold}\end{figure*}

For the single pulse the trained networks follow the damped oscillation of the target on the training sequence (Fig.~\ref{fig:taskschem}a). Their spectra have a pair of outliers near the poles of the teacher, at the positions the theory predicts for the same number of neurons (Fig.~\ref{fig:tasks}a), and the pair approaches the poles as the number of patterns grows (Fig.~\ref{fig:threshold}b). Fitting the training data does not by itself single out this placement. A response over $T$ steps can be produced by many different dynamics, networks trained by gradient descent find different ones~\cite{Turner2021,Jarne2023}, and a teacher with additional poles that act only after $T$ steps would produce the same training data. Among all the networks that fit the data, the posterior favors the backward covariances that many networks realize, as measured by their entropy, and for this task this preference places the learned eigenvalues at the poles of the teacher. The theory predicts the generalization error of the trained networks at every $\alpha$ (Fig.~\ref{fig:tasks}e). With many patterns, learning the recurrent weights lowers the error well below the infinite-width limit. With few patterns and at low temperature it raises the error above that limit. The learned backward covariance is then larger than $Q_0$, so the outputs of a network drawn from the posterior vary more along the input directions that the few training sequences do not span (Appendix~\ref{app:testerror}).

On sequential MNIST the trained networks reproduce the label at the last step (Fig.~\ref{fig:taskschem}b) and show no outliers, as the theory predicts at the same number of neurons (Fig.~\ref{fig:tasks}b). Learning the recurrence nonetheless improves generalization with few patterns and matches the infinite-width limit with many, as the theory predicts (Fig.~\ref{fig:tasks}f).

In delayed recall the trained networks return the input after the delay (Fig.~\ref{fig:taskschem}c), and the multiple pole is realized by a non-normal chain of modes~\cite{Trefethen2005,MurphyMiller2009} of the kind that supports memory~\cite{Ganguli2008,Goldman2009}. The learned eigenvalues form a cluster around the pole, widely spread at a finite number of neurons~\cite{Moro1997,Ahmadian2015}, and the theory predicts this spread at the same number of neurons (Fig.~\ref{fig:tasks}c). Here learning the recurrence lowers the generalization error the most, by orders of magnitude at the largest $\alpha$ (Fig.~\ref{fig:tasks}g). In the random network the back-propagated readouts shrink at every step back, so that the infinite-width network can hardly recall an input several steps earlier, and learning restores the readouts at these lags.

In leaky integration the trained networks follow the integrated input (Fig.~\ref{fig:taskschem}d, at the smaller gain), and the learned eigenvalue at the real pole of the teacher is an outlier at the smaller gain, while at the larger gain the pole lies inside the disc and the learned eigenvalue is hidden in the bulk (Fig.~\ref{fig:tasks}d). Yet the networks at the two gains reach the same generalization error, as the theory predicts (Fig.~\ref{fig:tasks}h). At both gains they learn nearly the same backward covariance, and the same learned eigenvalue of the propagator near the pole of the teacher, which becomes an outlier only when it lies outside the random disc of the propagator, whose radius grows with the gain. With many patterns, at the larger gain the improvement over the infinite-width limit is the smallest among the teacher tasks, because the infinite-width error is already low. The spectrum alone therefore does not reveal what a network has learned, whereas the backward covariance does.

\subsection{When the learned structure becomes visible: the single pulse}\label{sec:threshold}\label{sec:fdsaddle}
Section~\ref{sec:gen} showed that a learned eigenvalue can leave the bulk as an outlier or remain hidden in it. Which of the two happens depends on the number of patterns, and the theory predicts where the change occurs. We show this on the simplest task of Sec.~\ref{sec:gen}, the single pulse, for which the energy of a training set reduces to a sum over decoupled directions of the inputs and the large-$N$ limit can be taken explicitly. At given training sets the same analysis applies to the other linear tasks, since their learned eigenvalues follow from the backward covariance in the same way. We follow the leading learned eigenvalue $\lambda_{\rm c}$ as $\alpha$ grows (Fig.~\ref{fig:threshold}a). With few patterns it lies inside the unit disc, and the spectrum of $J/\sqrt N$ looks random although the backward covariance and the generalization error have already changed (Fig.~\ref{fig:tasks}e). As $\alpha$ increases, $\lambda_{\rm c}$ leaves the disc at $\alpha_c$, becomes an outlier and continues toward the teacher's pole, as the outliers of networks drawn from the distribution of the backward covariance at the same number of neurons show (Fig.~\ref{fig:threshold}b). The free energy, the backward covariance and the generalization error are smooth through $\alpha_c$ (Fig.~\ref{fig:tasks}e), so that $\alpha_c$ marks a change in the spectrum, not a phase transition.

The threshold depends on the temperature (Fig.~\ref{fig:threshold}c), and at high temperature, where the task energy must outweigh the thermal fluctuations, $\alpha_c$ grows as $1/\beta$. At low temperature it saturates, and even at zero temperature a finite fraction of patterns per input dimension is needed before the learned structure detaches from the bulk. With a finite number of neurons the change is a crossover around the large-$N$ threshold, which varies slightly from one training set to another (Fig.~\ref{fig:threshold}a).

The single pulse also gives a test of the continuous-time network of Sec.~\ref{sec:model}, of which our network is the Euler discretization. When the teacher is defined in physical time rather than per step, the step can be refined at a fixed duration of the sequences, so that the number of steps grows toward the continuum limit. For a single pulse followed by a teacher that oscillates and decays in physical time, the outliers predicted at the step sizes at which we sample networks stay at the poles of the teacher, and the predicted response and the generalization error remain stable as the step shrinks (Fig.~\ref{fig:ct} in Appendix~\ref{app:dt}).

\section{Nonlinear networks}\label{sec:nonlinear}
\subsection{Fixed-data Gaussian equivalence}\label{sec:gep}
\begin{figure}[t]\centering\includegraphics[width=\columnwidth]{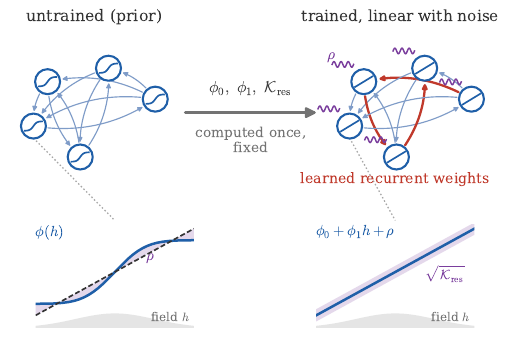}
\caption{The fixed-data Gaussian equivalence. Left, the untrained network, whose units respond nonlinearly. Each activity is split, under the prior, into the mean $\phi_0$, a linear response with the gain $\phi_1$ (dashed) and a residual $\rho$ (shaded, the difference between the activity and the linear response), here for the erf nonlinearity over the distribution of the field (gray), for which $\phi_0$ vanishes. These statistics, with the covariance $\mathcal K_{\rm res}$ of the residuals, are computed once and kept fixed. Right, the Gaussian-equivalent network that is trained: the same recurrent weights, linear units with the prior gains $\phi_1$, and a noise $\rho$ with covariance $\mathcal K_{\rm res}$ (purple) in place of the residuals. Learning changes the recurrent weights (red, a few of them drawn). Bottom, the activity against the field, with the linear response (dashed) and the residual (shaded) on the left, and on the right the linear response with a Gaussian band whose width is set by $\mathcal K_{\rm res}$.}\label{fig:gaussequiv}\end{figure}
\begin{figure*}[t]\centering\includegraphics[width=\textwidth]{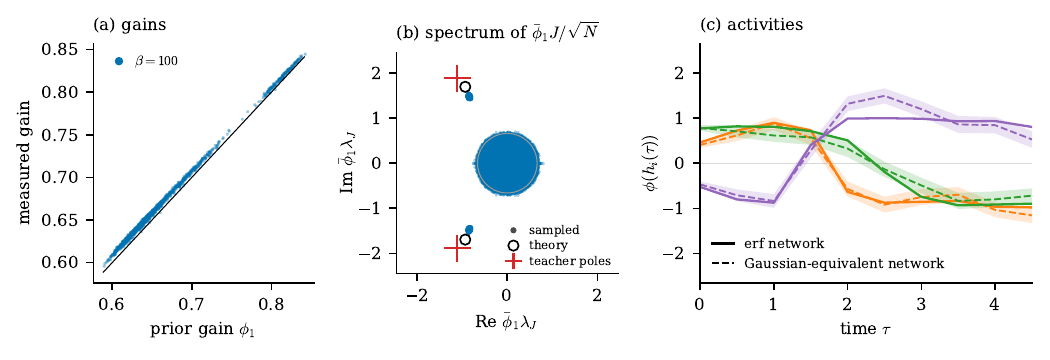}
\caption{Trained erf networks against their Gaussian-equivalent networks, at $\beta=100$. (a)~Gains $\phi_1$ measured in trained networks, the slope of $\phi(h_i)$ against $h_i$ across neurons, against the prior gains used by the theory, for each test sequence and step. (b)~Eigenvalues of the effective recurrent matrix $\bar\phi_1J/\sqrt N$ of the network linearized at the mean gain $\bar\phi_1$, the prior gain averaged over test sequences and steps, the same for all objects in the panel: trained networks (dots, larger where $|\lambda_J|>1.3$) and theory at the same $N$ (rings, Appendix~\ref{app:nlexp}), with the bulk edge of the untrained network (gray circle) and the teacher poles (crosses). (c)~Activities of the three neurons with the largest variance over time in one trained network, on the first test sequence, against time (solid), and in its Gaussian-equivalent network with the same weights (dashed: mean, band: one standard deviation over residual draws). Parameters: $N=N_0=200$, $\alpha=1$, $g=0.9$, $T=10$, teacher of the single pulse (Fig.~\ref{fig:taskschem}a), inputs varying smoothly in time.}\label{fig:secV}\end{figure*}

For nonlinear units the derivation of Sec.~\ref{sec:theory} breaks at its first step, since the exponent of the path integral is no longer linear in the fields $h$. A way forward is to replace the nonlinear network by a linear one with matched statistics. Such linear equivalences exist for kernel matrices~\cite{ElKaroui2010} and for random features, whose hidden weights are not learned~\cite{PenningtonWorah2017,MeiMontanari2022,Goldt2022,HuLu2023}, on average over random inputs, and for the activity of untrained recurrent networks, as conjectured by Shen and Hu~\cite{ShenHu2026} and derived by Clark~\cite{ClarkLE2026} and Wakhloo~\cite{Wakhloo2026}. In Bayesian learning the training data are given and the recurrent weights are learned, so that none of them applies.

We develop a new equivalence on the given training data, the fixed-data Gaussian equivalence, in which the Gaussian variables come from the weights, and use it to describe learning. We restore linearity by splitting each activity into a linear response to its field and a residual, with coefficients and statistics computed in the untrained network, and by treating the residual as noise. Under the prior and at large $N$, the fields of a neuron are jointly Gaussian across draws of the weights~\cite{Sompolinsky1988}, with zero mean. Their covariance between sequences and times, $C_h^{\mu\nu}(t,t')=\E_{\rm prior}h_i^\mu(t)h_i^\nu(t')$, obeys the dynamical mean-field recursion on the training inputs (Appendices~\ref{app:gep} and~\ref{app:equiv}),
\begin{equation}\label{eq:Chmain}
\begin{split}
C_h^{\mu\nu}(t,t')&=\sum_{s=1}^t\sum_{s'=1}^{t'}a^{t-s}a^{t'-s'}\\
&\quad\times\Big[G^{\mu\nu}(s,s')+\tilde g^{\,2}C_\phi^{\mu\nu}(s-1,s'-1)\Big],
\end{split}
\end{equation}
where $C_\phi^{\mu\nu}(s,s')=\E_{\rm prior}\phi(h_i^\mu(s))\phi(h_i^\nu(s'))$, the second moments of the activities, is a Gaussian average over pairs of fields with covariance $C_h$. From the covariance $C_h$ we compute all the statistics of a unit in the untrained network, and in particular the split of each activity (Fig.~\ref{fig:gaussequiv}, left),
\begin{equation}\label{eq:decomp}
\phi\big(h^\mu(t)\big)=\phi_0^\mu(t)+\phi_1^\mu(t)\,h^\mu(t)+\rho^\mu(t),
\end{equation}
into the mean $\phi_0^\mu(t)=\E_{\rm prior}\phi(h^\mu(t))$, the gain $\phi_1^\mu(t)=\E_{\rm prior}\phi'(h^\mu(t))$ and a residual $\rho^\mu(t)$, which under the prior is uncorrelated with every field of the same neuron and with the input fields $U\xi^\mu(t)$. The gain $\phi_1$ depends on the sequence and the time through the variance of the field, and the covariance $\mathcal K_{\rm res}$ of the residuals between sequences and times follows from $C_h$ by an expansion in Hermite polynomials. For linear units the gain $\phi_1$ is one and the mean and the residuals vanish.

To describe trained networks, we use the gains $\phi_1$, the means $\phi_0$ and the residual covariance computed in this way, and replace the residuals by Gaussian noise sources with zero mean and covariance $\mathcal K_{\rm res}$, independent of the weights and across neurons (Fig.~\ref{fig:gaussequiv}, right). The result is a Gaussian-equivalent linear network, whose weights $J$, $U$ and $V$ have the same prior and likelihood as those of the original network,
\begin{equation}\label{eq:gen-net}
\begin{aligned}
&h^\mu(t)=a\,h^\mu(t-1)+U\xi^\mu(t)\\
&\quad+\frac{\tilde g}{\sqrt N}J\big[\phi_1^\mu(t-1)h^\mu(t-1)\\
&\qquad+\rho^\mu(t-1)+\phi_0^\mu(t-1)\mathbf 1\big],\\
&y^\mu(t)=\frac1{\sqrt N}V\cdot\big[\phi_1^\mu(t)h^\mu(t)\\
&\qquad+\rho^\mu(t)+\phi_0^\mu(t)\mathbf 1\big],
\end{aligned}
\end{equation}
where $\mathbf 1$ is the vector with all $N$ entries equal to one, and $h^\mu$, $\rho^\mu$ and $\phi_0^\mu$ vanish at $t=0$. For linear units, with unit gains $\phi_1$ and no mean or residuals, it is the original network. Replacing the residuals by independent noise is an approximation, and for sequences of a single step it reduces to the kernel renormalization of one-hidden-layer networks~\cite{Pacelli2023}, which supports it.

As in Sec.~\ref{sec:theory}, the response fields of this network are readouts propagated backward, but each step back now depends on the gain $\phi_1^\mu$ of the sequence at that step. From step $s+1$ to step $s$ the readout of sequence $\mu$ is propagated by the transpose of $A^\mu_s=a\big(1-\phi_1^\mu(s)\big)\Id+\phi_1^\mu(s)A$, which weighs the leak against the full step of the network. The readout of sequence $\mu$ propagated back from $t$ to $s$ turns out to be a combination of the back-propagated readouts $w_k$ of Sec.~\ref{sec:theory},
\begin{equation}\label{eq:wtilde}
\tilde w^\mu_{ts}=A^{\mu\top}_s\cdots A^{\mu\top}_{t-1}V=\sum_{k=0}^{t-s}b^\mu_{ts,k}\,w_k,
\end{equation}
with coefficients $b^\mu_{ts,k}$ that depend only on the leak and the prior gains $\phi_1$. Since the noise sources and the mean, which enter the activities at every step, reach the outputs along the same vectors, the weights enter the outputs only through the backward covariance $Q$ of the $w_k$, and the theory of Sec.~\ref{sec:theory} carries over with a different kernel. The kernel $K_Q$ is replaced by $K^\phi_Q$, a linear function of $Q$ whose coefficients are computed from the prior gains $\phi_1$, means and residual covariance, which includes the contribution of the noise sources and of the mean to the outputs. The entropy of the backward covariance, Eq.~\eqref{eq:costA}, is unchanged, and nonlinear units change only the task energy $\frac12\Psi(Q)$ of Eq.~\eqref{eq:ZQ}, through $K^\phi_Q$ in place of $K_Q$. Learning renormalizes the kernel of the outputs through the backward covariance, a $T\times T$ matrix over pairs of lags, which in the untrained network is $Q_0$, so that $K^\phi_{Q_0}$ is the Gaussian-process kernel of the untrained nonlinear network~\cite{Yang2019,Alemohammad2021}. The noise sources keep the correlations of the residuals between training sequences and times, and they reach the outputs through the learned recurrent weights, so that their contribution to the outputs also changes with learning.

\subsection{Learning in nonlinear networks}\label{sec:nlacc}\label{sec:nlfail}
With the fixed-data Gaussian equivalence the theory describes, for the first time, Bayesian learning in nonlinear recurrent networks with a number of patterns proportional to the number of neurons. We test it on the structure that trained networks learn and on their generalization error (Appendix~\ref{app:nlexp}).

To compare the structure of the recurrent weights learned by trained networks with the theory, we train erf networks on the teacher of the single pulse (Fig.~\ref{fig:taskschem}a), with inputs that vary smoothly in time over a few periods of the oscillation of the teacher, and compare each trained network with its Gaussian-equivalent network, Eq.~\eqref{eq:gen-net}, with the same weights (Fig.~\ref{fig:secV}). As in linear networks, learning places a pair of outliers in the spectrum of the effective recurrent matrix $\bar\phi_1J/\sqrt N$ of the network linearized at the mean gain $\bar\phi_1$, and the theory at the same number of neurons predicts this pair near the frequency of the teacher, with the trained pair somewhat closer to the bulk (Fig.~\ref{fig:secV}b). The gains $\phi_1$ of the trained units are only slightly larger than their prior values (Fig.~\ref{fig:secV}a), and the activities of the trained network follow those of its Gaussian-equivalent network, which overshoots only on saturated units (Fig.~\ref{fig:secV}c).

\begin{figure*}[t]\centering\includegraphics[width=\textwidth]{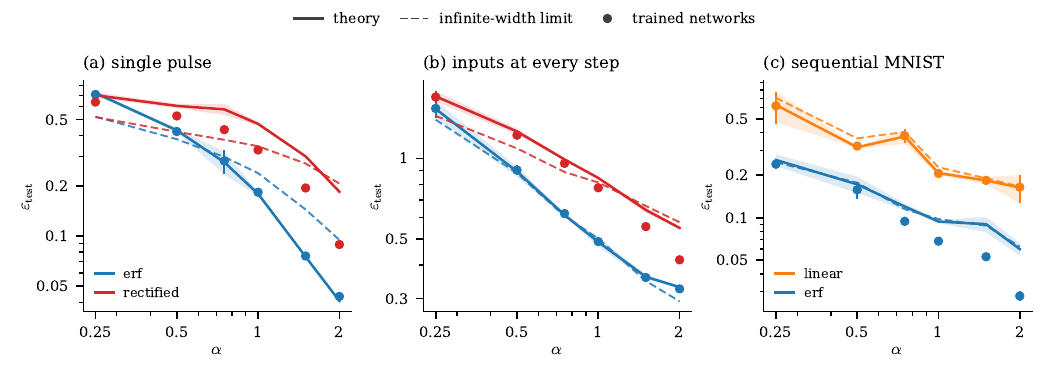}
\caption{Generalization error of trained nonlinear networks against $\alpha$ at the inverse temperature $\beta=100$, Eq.~\eqref{eq:eps}: theory (solid lines) and trained networks (filled circles), both averaged over the same two training sets, with the standard error over the two sets (band and bars), and the infinite-width limit (dashed). (a),(b)~Erf (blue) and rectified (red) units, $N=100$, $T=4$, $g=0.9$, with the teacher of the single pulse (Fig.~\ref{fig:taskschem}a) and a single pulse (a) or inputs at every step (b). (c)~Sequential MNIST (Fig.~\ref{fig:taskschem}b) at $N=100$, $N_0=98$, $T=4$, $g=0.9$, with linear (orange) and erf (blue) units.}\label{fig:gep}\end{figure*}
For erf networks the theory follows the generalization error of trained networks closely, with a single pulse, where learning lowers the error well below the infinite-width limit, and with inputs at every step, where the error stays at that limit (Fig.~\ref{fig:gep}a,b). Trained networks with rectified units generalize better than predicted (Fig.~\ref{fig:gep}a,b). On sequential MNIST the theory agrees with trained linear networks, while trained erf networks generalize better than the infinite-width limit, at which the theory stays (Fig.~\ref{fig:gep}c).
On the teacher tasks the theory also captures separately, for erf networks, the two parts of the generalization error, the error of the posterior-mean prediction and the variance of the outputs over the posterior (Appendix~\ref{app:nlexp}).

\section{Existing theories in terms of back-propagated readouts}\label{sec:duality}
The identification of the response fields with the back-propagated readouts does not depend on the number of patterns or on the architecture. Two existing theories of trained networks, derived in other regimes and with other order parameters, therefore follow from the backward description as special cases, the mean-field theory of recurrent networks trained on $\mathcal O(1)$ patterns~\cite{Clark2026,Bauer2026}, in its linear case, and the kernel renormalization of deep linear~\cite{LiSompolinsky2021} and one-hidden-layer~\cite{Pacelli2023} feedforward networks. In both, the order parameters become statistics of the back-propagated readouts (Appendix~\ref{app:framework}).

\paragraph{$\mathcal O(1)$ patterns and the mean-field scaling.} With a number of patterns that does not grow with $N$, the task energy of Eq.~\eqref{eq:summary} is negligible against the entropy, the backward covariance stays at $Q_0$, and the trained network predicts as a Gaussian process with the kernel $K_{Q_0}$ of the untrained network, the lazy regime. In the mean-field scaling of two-layer networks~\cite{MeiMontanari2018,ChizatBach2018}, extended to deep networks by the maximal-update ($\mu$P) parametrization~\cite{YangHu2021}, the output is divided by $N$ rather than $\sqrt N$, and a parameter $\gamma$ interpolates between the lazy and the rich regimes~\cite{Geiger2020,Bordelon2022}. Clark \emph{et al.}~\cite{Clark2026} and Bauer \emph{et al.}~\cite{Bauer2026} adopted this scaling for recurrent networks trained on a fixed number of sequences.

The dynamical mean-field theory of Clark \emph{et al.} and Bauer \emph{et al.}~\cite{Clark2026,Bauer2026} uses as order parameters the correlations of the activities on all training sequences and times, a $PT\times PT$ matrix, and its conjugate. For linear units our theory contains theirs. Both descriptions compute the same partition function, integrating the weights in two different orders, and at large $N$ the conjugate of the forward description is a function of the backward covariance. It has two terms, the direct effect of the output errors on the activities, and the effect of the same errors propagated backward through the recurrent weights, whose statistics are those of the back-propagated readouts (Appendix~\ref{app:clark}). The forward description, whose size grows with the number of patterns, is thus determined by a $T\times T$ matrix. Their scaling enters our theory only through the scale of the readout, which multiplies the kernel $K_Q$. It leaves the entropy of the backward covariance unchanged and multiplies the quadratic part of the task energy of Eq.~\eqref{eq:summary} by $N\gamma^2$, while its log-determinant becomes negligible, so that with a finite number of patterns the two are of the same order, and $\gamma$ controls how far the backward covariance moves from $Q_0$, as the kernels of the hidden layers adapt to the data in feedforward networks in this scaling~\cite{Lauditi2025,Rubin2025}.

\paragraph{Deep feedforward networks.} Li and Sompolinsky~\cite{LiSompolinsky2021} developed a theory of deep linear networks with as many patterns as neurons, the back-propagating kernel renormalization, in which the kernel is the Gram matrix of the inputs multiplied by one scalar per layer, determined self-consistently by the data. As shown in Appendix~\ref{app:deep}, in a network with $L$ layers of widths $N_l$ and independent weights $W_l$ the readout $v$ is propagated backward as $w_L=v$ and $w_{l-1}=W_l^\top w_l/\sqrt{N_{l-1}}$, with a different matrix at each step, and the kernel is the Gram matrix $G$ of the inputs multiplied by $|w_1|^2/N_L$, a product of independent ratios $q_L=|v|^2/N_L$ and $q_l=|w_l|^2/|w_{l+1}|^2$. Each ratio is the mean of $N_l$ squared Gaussian variables, whose large deviations give
\begin{equation}\label{eq:ffmain}
-\log Z\simeq\min_{\{q_l\}}\Big[\sum_{l=1}^L\frac{N_l}2\big(q_l-1-\log q_l\big)+\frac12\Psi\Big(\prod_lq_l\,G\Big)\Big],
\end{equation}
from which we recover the free energy of Ref.~\cite{LiSompolinsky2021}, whose renormalization scalars are thus the ratios of the variances of the back-propagated readouts. The variance of the back-propagated readout also determines the kernel of each layer in the backward derivation for deep linear networks of Helias \emph{et al.}~\cite{Helias2026}.

For a single pulse our model can be understood as a two-layer network with $T$ outputs whose readout weights are generated by the recurrence, so that their covariance is fixed self-consistently (Appendix~\ref{app:deep}), and the theory also extends to recurrent dynamics the kernel shape renormalization of networks with multiple outputs~\cite{LiSompolinsky2021,Bassetti2025,Baglioni2025}. In the recurrent network the same weights act at every step, so the variances per layer become the $T\times T$ backward covariance, and the entropies of independent layers become the entropy $\mathcal A(Q)$ of Eq.~\eqref{eq:costA}.

Forward--backward equations for the kernels of deep nonlinear networks were derived by Fischer \emph{et al.}~\cite{Fischer2024}, with conjugate kernels over pairs of training inputs that carry the error backward through the layers. In our description the backward objects are the back-propagated readouts, shared by all patterns, so that the order parameters do not grow with the training set.

\section{Discussion}\label{sec:discussion}
Statistical mechanics has long described random recurrent networks with dynamical mean-field theory, and Bayesian learning in deep feedforward networks with as many patterns as neurons with kernel renormalization. We have shown that a backward description extends this program to trained recurrent networks. Every training pattern is processed by the same $T$ back-propagated readouts, and learning is described by their $T\times T$ backward covariance. A forward--backward self-consistency determines the backward covariance, as the fit to the data shapes readouts that the same recurrent weights must generate at every lag. The resulting theory predicts the generalization error and the learned recurrent weights of networks in which all weights are learned. It agrees with sampled linear networks, captures the main effects of learning in the tested nonlinear networks, and connects smoothly to the known feedforward theories.

\paragraph{The distribution of the backward covariance.} For linear units the prior distribution of the backward covariance can be computed exactly for any finite $N\ge T$. This result extends to recurrent networks the exact finite-width descriptions of deep linear feed-forward networks~\cite{HaninZlokapa2023,Bassetti2025} and the layer-by-layer Wishart description of the kernels of deep networks~\cite{Baglioni2026}, in which every layer has its own weights. For random linear recurrences with complex Gaussian weights, exact finite-$N$ expressions are also known for the expected energy of the propagated signals~\cite{Seleznova2026}. The exact distribution yields an exact sampler of the posterior and a theory of trained recurrent networks with a finite number of neurons, which will be presented in a forthcoming work. This analysis is based on the Arnoldi iteration~\cite{Arnoldi1951}, which builds an orthonormal basis from the successive images of the readout under the recurrent weights, as in the stochastic tridiagonal and bidiagonal reductions of Gaussian random matrices~\cite{DumitriuEdelman2002,EdelmanRao2005}.

\paragraph{Low-rank structure in trained networks.} Recurrent networks trained on tasks acquire low-rank connectivity on top of their random initial weights. The learned part is low rank by construction in FORCE learning~\cite{Sussillo2009} and in its spiking version~\cite{Nicola2017}, and the connectivity of efficient balanced spiking networks is low rank by design~\cite{Boerlin2013}. Networks trained by gradient descent without any constraint on the rank also learn low-rank changes of their recurrent weights~\cite{Schuessler2020,Pellegrino2023}. This observation connects gradient-based learning to low-rank network models~\cite{Mastrogiuseppe2018,Schuessler2020PRR,Beiran2021,Dubreuil2022}, originally motivated by the low-rank feedback of Hopfield, FORCE and echo-state networks, and to their fits to neural data~\cite{Valente2022}. Our theory predicts the law of this structure, and its eigenvalues, for Bayesian learning with all weights trained and a number of patterns proportional to the number of neurons. With few patterns in the mean-field scaling, learned outliers emerging from the bulk were found in the trained networks of Clark \emph{et al.}~\cite{Clark2026}, the transition was also studied analytically in a linear model with $P,T\sim\mathcal O(1)$ by Bauer \emph{et al.}~\cite{Bauer2026}, and Schutzeichel \emph{et al.}~\cite{Schutzeichel2026} derived the distribution of the learned weights in networks constrained to low rank. The collective modes found in echo-state networks with trained feedback~\cite{HakimKarma2026} appear here as learned eigenvalues at the poles of the task. Our results connect to analyses of how gradient descent learns an outlier in linear recurrent networks~\cite{Bordelon2025} and of how outliers escape the bulk in deep linear networks~\cite{Lauditi2026}. Since the learned structure can stay hidden in the bulk, the spectrum of a trained circuit does not by itself reveal what the circuit has learned, and the backward covariance is the more complete description. Its entropy measures how easily a recurrent dynamics generates a given temporal structure, and it plays the role of the priors over impulse responses used in system identification~\cite{Pillonetto2014}.

\paragraph{Nonlinear networks on fixed data.} Our approximate Gaussian equivalence is here taken over the weights, on the given training set. The interesting linear equivalence of random recurrent networks~\cite{ShenHu2026,ClarkLE2026,Wakhloo2026} is instead taken at fixed recurrent weights and describes the untrained dynamics. Only the former enters the Bayesian posterior, in which the recurrent weights acquire low-rank structure. Theories in which the kernels of hidden layers adapt to the data, effectively through low-dimensional renormalization~\cite{LiSompolinsky2021,Pacelli2023,Baglioni2026} or via the posterior kernels as high-dimensional order parameters~\cite{Seroussi2023,Fischer2024,Lauditi2025}, are its feedforward counterparts. Our approximation keeps the gains and residual statistics of the untrained network. The larger deviations for rectified units and on sequential MNIST point to learned changes of these statistics. Letting the gains and residual statistics follow the learned structure is a hard problem, since they would then depend on the posterior itself, differ from neuron to neuron, as in the linear equivalence with nonzero mean activities~\cite{ClarkLE2026}, and be correlated with the learned low-rank part of the recurrent weights, so that they would have to be determined jointly with the backward covariance. We leave this extension to future work.

\paragraph{Outlook.} The reduction to the backward covariance integrates out the input weights, and any Gaussian prior on these weights shared by the neurons only changes the Gram matrix of the inputs. When the input weights are frozen at a random embedding, as in many neuroscience models, our partition function becomes the annealed average over the embedding, and a quenched description follows by coupling the backward covariances of copies of the network that share the embedding. At fixed sequence length the learned structure has finite rank, and the bulk of the spectrum keeps its random form. With a number of patterns growing as the square of the number of neurons, the data constrain an extensive fraction of the recurrent weights and can reshape the bulk itself. This regime was recently analyzed for Bayes-optimal learning in multilayer perceptrons~\cite{Barbier2026MLP}, and the backward description is a natural starting point for its recurrent counterpart. In deep nonlinear networks, layer-by-layer approximations on the given data yield a kernel renormalization with one order parameter per layer~\cite{Pacelli2023,Baglioni2026}, which in the backward description would be the variances of the back-propagated readouts at each layer. The same construction applies to transfer learning~\cite{Ingrosso2025transfer}, where networks whose weights are coupled would be described by the scalar products of their back-propagated readouts. Finally, the theory describes the equilibrium that noisy gradient descent with weight decay reaches. Dynamical mean-field theories of gradient-based training exist for simpler feedforward models~\cite{Mignacco2020,Gerbelot2024,MontanariUrbani2025}, and the gradient-descent dynamics of linear recurrent networks has been analyzed in the infinite-width limit~\cite{Emami2021} and beyond it~\cite{Proca2025,CohenKarlik2023,Bordelon2025}. Following the back-propagated readouts during training would extend the backward description to the learning dynamics in the proportional regime, and connect these results to the equilibrium studied here.

\begin{acknowledgments}
We thank Emanuele J.\ Panizon for discussions and for reading a preliminary version of the manuscript.
\end{acknowledgments}

\section*{AI Use Disclosure}
All ideas in this work are the authors' own. The authors used large language models (Claude, Anthropic) as research assistants, above all to check the calculations independently, and also for writing and running the code of the numerical experiments and the figures, for drafting and editing the text. The authors take full responsibility for the content of this article.

\appendix
\renewcommand{\thesubsection}{\thesection.\arabic{subsection}}\makeatletter\renewcommand{\p@subsection}{}\makeatother
\section{Derivation}\label{app:msrj}
Here we derive the theory in the order of Sec.~\ref{sec:theory}.

\subsection{Setting}\label{app:setting}
We consider a network of $N$ neurons with recurrent weights $J\in\mathbb R^{N\times N}$, input weights $U\in\mathbb R^{N\times N_0}$ and readout weights $V\in\mathbb R^N$. For the training sequences $\mu=1,\dots,P$ and the times $t=1,\dots,T$, the network of Eq.~\eqref{eq:model} with linear units reads
\begin{equation}\label{eq:app-net}
\begin{gathered}
h^\mu(t)=A\,h^\mu(t-1)+U\xi^\mu(t),\qquad h^\mu(0)=0,\\
y^\mu(t)=\frac1{\sqrt N}V\cdot h^\mu(t),
\end{gathered}
\end{equation}
where we have defined the one-step propagator
\begin{equation}
A=a\Id+\frac{\tilde g}{\sqrt N}J,\qquad\tilde g=(1-a)\,g,
\end{equation}
with inputs $\xi^\mu(t)\in\mathbb R^{N_0}$. In the tasks of Secs.~\ref{sec:linear} and~\ref{sec:nonlinear} we specify $\xi^\mu(t)$ directly, and Appendix~\ref{app:dt} relates the network to its continuous-time counterpart. Iterating Eq.~\eqref{eq:app-net} from $h^\mu(0)=0$ gives $h^\mu(t)=\sum_{s=1}^tA^{t-s}U\xi^\mu(s)$ for $t=1,\dots,T$. The prior of the weights $\theta=(J,U,V)$ has independent standard Gaussian entries, and the partition function is computed by averaging the likelihood~\eqref{eq:lik},
\begin{equation}\label{eq:app-Z}
Z=\E_{\rm prior}\prod_{\mu=1}^P\prod_{t=1}^T\sqrt{\frac\beta{2\pi}}\,e^{-\frac\beta2(y^\mu(t)-y^{\star\mu}(t))^2},
\end{equation}
where $\E_{\rm prior}=\E_{J,U,V}$ denotes the average over this prior. As in Sec.~\ref{sec:theory}, we define the back-propagated readouts $w_k=(A^\top)^kV$, $k=0,\dots,T-1$, that represent the directions in neuron space through which the activity of a step reaches the output $k$ steps later: $h^\mu(t)$ contributes $w_k\cdot h^\mu(t)/\sqrt N$ to $y^\mu(t+k)$. The readouts obey the recursion $w_{k+1}=A^\top w_k=a\,w_k+\frac{\tilde g}{\sqrt N}J^\top w_k$ for $k=0,\dots,T-2$, with $w_0=V$. We define their backward covariance as
\begin{equation}
    Q_{kk'}=\frac{w_k\cdot w_{k'}}{N},
\end{equation}
with $k,k'=0,\dots,T-1$, as well as the input Gram matrix
\begin{equation}
G^{\mu\nu}(s,s')=\xi^\mu(s)\cdot\xi^\nu(s').
\end{equation}

\subsection{Path integral over the dynamics}\label{app:fourier}
We write the Gaussian likelihood of each output as a Fourier transform, which linearizes it in the output errors $\epsilon^\mu(t)=y^\mu(t)-y^{\star\mu}(t)$, and introduce one conjugate variable $\hat\epsilon_{\mu t}$ per error.
We collect the errors and the conjugate variables in vectors with $PT$ entries, one per sample and time, so that $\hat\epsilon^\top\epsilon=\sum_{\mu=1}^P\sum_{t=1}^T\hat\epsilon_{\mu t}\,\epsilon^\mu(t)$, and we write $\sum_{\mu,t}$ for the same double sum. Throughout, $^\top$ is the transpose of vectors and matrices, whether they are indexed by samples and times, by lags or by neurons, and the dot denotes scalar products of vectors over neurons or inputs. Then
\begin{equation}\label{eq:app-Zomega}
Z=\int\frac{d^{PT}\hat\epsilon}{(2\pi)^{PT}}\,e^{-\frac{\hat\epsilon^\top\hat\epsilon}{2\beta}}\,\E_{\rm prior}e^{-i\hat\epsilon^\top\epsilon}.
\end{equation}
The outputs depend on the weights through the trajectories. Following the Martin--Siggia--Rose--De~Dominicis--Janssen formalism, we impose the dynamics with a $\delta$-function for each sample and time step, represented as $\delta(x)=\int\frac{d^N\hat x}{(2\pi)^N}e^{i\hat x\cdot x}$. The variables $\hat h^\mu(t)\in\mathbb R^N$ introduced in this way are the response fields, and
\begin{equation}\label{eq:app-msrj}
\begin{split}
&\E_{\rm prior}e^{-i\hat\epsilon^\top\epsilon}=\E_{J,U,V}\int\mathrm Dh\,\mathrm D\hat h\\
&\quad\times\exp\Big\{i\sum_{\mu=1}^P\sum_{t=1}^T\hat h^\mu(t)\cdot\big[h^\mu(t)-Ah^\mu(t-1)\\
&\qquad-U\xi^\mu(t)\big]\\
&\qquad-i\sum_{\mu=1}^P\sum_{t=1}^T\hat\epsilon_{\mu t}\Big[\frac1{\sqrt N}V\cdot h^\mu(t)-y^{\star\mu}(t)\Big]\Big\},
\end{split}
\end{equation}
where $\mathrm Dh=\prod_{\mu,t,i}dh_i^\mu(t)$ and $\mathrm D\hat h=\prod_{\mu,t,i}d\hat h_i^\mu(t)/2\pi$. The targets do not depend on the weights, and their term $e^{i\hat\epsilon^\top y^\star}$ is carried along unchanged.

\phantomsection\label{app:adjoint}The exponent of Eq.~\eqref{eq:app-msrj} is linear in the activities, and the integral over each $h^\mu(t)$ gives a $\delta$-function, which imposes, with $\hat h^\mu(T+1)\equiv0$,
\begin{equation}\label{eq:app-hrec}
\hat h^\mu(t)=A^\top\hat h^\mu(t+1)+\frac{\hat\epsilon_{\mu t}}{\sqrt N}V .
\end{equation}
Integrating over the $\hat{h}$, the response fields are thus replaced by the solution of this recursion, i.e. by a function of the conjugate variables $\hat{\epsilon}$ and of $J$ and $V$, which we keep denoting by $\hat h^\mu(t)$. Each constraint fixes $\hat h^\mu(t)$ with coefficient one given $\hat h^\mu(t+1)$, so that the Jacobian is one. Solving \eqref{eq:app-hrec} backward from $t=T$,
\begin{equation}\label{eq:adjoint}
\hat h^\mu(t)=\frac1{\sqrt N}\sum_{k=0}^{T-t}\hat\epsilon_{\mu,t+k}\,w_k .
\end{equation}
The response fields thus obey the adjoint recursion of back-propagation through time, driven by the conjugate variables. Every response field, for every sample and every time, is a linear combination of the same $T$ vectors $w_0,\dots,w_{T-1}$, and the task enters only indirectly through the conjugate variables $\hat\epsilon$.

After the integration over activities and response fields, only the input term of Eq.~\eqref{eq:app-msrj} remains, with the response fields of Eq.~\eqref{eq:adjoint}:
\begin{equation}\label{eq:app-afterh}
\E_{\rm prior}e^{-i\hat\epsilon^\top\epsilon}=e^{i\hat\epsilon^\top y^\star}\,\E_{J,U,V}\exp\Big\{-i\sum_{\mu,t}\hat h^\mu(t)\cdot U\xi^\mu(t)\Big\}.
\end{equation}

\phantomsection\label{app:psi}To average over $U$ we insert Eq.~\eqref{eq:adjoint} in Eq.~\eqref{eq:app-afterh}, collect the inputs that reach the outputs with the same delay $k$, and define, for $k=0,\dots,T-1$, the $N_0$-dimensional vectors
\begin{equation}\label{eq:mk}
m_k=\sum_{\mu=1}^P\sum_{t=1}^{T-k}\hat\epsilon_{\mu,t+k}\,\xi^\mu(t),
\end{equation}
so that the exponent becomes $-\frac i{\sqrt N}\sum_{k=0}^{T-1}w_k\cdot Um_k$. Averaging over the independent standard Gaussian entries of $U$, we get
\begin{equation}\label{eq:Uavg}
\begin{split}
&\E_{\rm prior}e^{-i\hat\epsilon^\top\epsilon}=e^{i\hat\epsilon^\top y^\star}\\
&\quad\times\E_{J,V}\exp\Big\{-\frac12\sum_{k,k'=0}^{T-1}Q_{kk'}\,m_k\cdot m_{k'}\Big\}.
\end{split}
\end{equation}
The exponent is a quadratic form in the conjugate variables,
\begin{equation}
\sum_{k,k'=0}^{T-1}Q_{kk'}\,m_k\cdot m_{k'}=\hat\epsilon^\top K_Q\,\hat\epsilon
\end{equation}
where the kernel $K_Q$ is a $PT\times PT$ matrix, having one row and one column for each sample and time of the training set. Inserting Eq.~\eqref{eq:mk} in $m_k\cdot m_{k'}$, which gives a sum of entries $G^{\mu\nu}(s,s')$ of the input Gram matrix, and relabeling the times of the outputs as $t=s+k$ and $t'=s'+k'$ gives
\begin{equation}\label{eq:app-SigmaQ}
(K_Q)_{(\mu t),(\nu t')}=\sum_{s=1}^t\sum_{s'=1}^{t'}Q_{t-s,t'-s'}\,G^{\mu\nu}(s,s').
\end{equation}
Hence $\E_{\rm prior}e^{-i\hat\epsilon^\top\epsilon}=e^{i\hat\epsilon^\top y^\star}\,\E_{J,V}\,e^{-\frac12\hat\epsilon^\top K_{Q(J,V)}\hat\epsilon}$, exactly and at any $N$. At fixed $(J,V)$ the outputs are therefore a Gaussian process in the inputs, with zero mean and covariance $K_Q$. Inserted in Eq.~\eqref{eq:app-Zomega}, this makes the $\hat\epsilon$-integral Gaussian, thus
\begin{equation}
\begin{split}
&\int\frac{d^{PT}\hat\epsilon}{(2\pi)^{PT}}\,e^{i\hat\epsilon^\top y^\star-\frac12\hat\epsilon^\top(K_Q+\beta^{-1}\Id)\hat\epsilon}\\
&\qquad=\det\big(2\pi(K_Q+\beta^{-1}\Id)\big)^{-1/2}\\
&\qquad\quad\times e^{-\frac12y^{\star\top}(K_Q+\beta^{-1}\Id)^{-1}y^\star}.
\end{split}
\end{equation}
Therefore, exactly,
\begin{equation}\label{eq:app-ZQ}
\begin{gathered}
Z=(2\pi)^{-PT/2}\,\E_{J,V}\,e^{-\frac12\Psi(Q(J,V))},\\
\Psi(Q)=y^{\star\top}(K_Q+\beta^{-1}\Id)^{-1}y^\star+\log\det(K_Q+\beta^{-1}\Id) .
\end{gathered}
\end{equation}
Constant factors such as $(2\pi)^{-PT/2}$ do not affect the theory and are dropped from now on.

\subsection{The entropy of the backward covariance}\label{app:law}
The recurrent and readout weights $J$ and $V$ enter Eq.~\eqref{eq:app-ZQ} only through the $T(T+1)/2$ independent entries of $Q$. We thus express $Z$ as an average over the prior distribution $\mathcal P_N(Q)$ of the backward covariance,
\begin{equation}
    Z=\int dQ\,\mathcal P_N(Q)\,e^{-\Psi(Q)/2}.
\end{equation}
To compute $\mathcal P_N(Q)$, we arrange the back-propagated readouts as the columns of the $N\times T$ matrix $W=[w_0,\dots,w_{T-1}]$, whose $i$th row, written as the column vector $\mathbf w_i=(w_{i0},\dots,w_{i,T-1})^\top$, $w_{ik}=(w_k)_i$, is the backward trajectory of neuron $i$. The backward covariance $Q_{kk'}=w_k\cdot w_{k'}/N$ is then written as
\begin{equation}\label{eq:app-Qdef}
Q=\frac1N\sum_{i=1}^N\mathbf w_i\mathbf w_i^\top ,
\end{equation}
which we impose with a $\delta$-function,
\[
\delta\Big(Q-\frac1N\sum_{i=1}^N\mathbf w_i\mathbf w_i^\top\Big)\propto\int d\hat Q\,e^{\frac N2\tr\hat QQ-\frac12\sum_{i=1}^N\mathbf w_i^\top\hat Q\mathbf w_i},
\]
with a conjugate matrix $\hat Q$. The readouts are polynomials in $J^\top$ applied to $V$, so the weights enter them nonlinearly. To make the average over the weights Gaussian, we treat the readouts as integration variables and impose the initial condition and the recursion
\begin{equation}\label{eq:app-wdef}
w_0=V,\qquad w_{k+1}=a\,w_k+\frac{\tilde g}{\sqrt N}J^\top w_k ,
\end{equation}
with response fields $\hat w_k\in\mathbb R^N$. Then
\begin{equation}\label{eq:pQ}
\begin{split}
&\mathcal P_N(Q)\propto\int d\hat Q\,e^{\frac N2\tr\hat QQ}\,\E_{J,V}\int\prod_{k=0}^{T-1}\frac{dw_k\,d\hat w_k}{(2\pi)^N}\\
&\quad\times\exp\Big\{i\hat w_0\cdot(w_0-V)+i\sum_{k=0}^{T-2}\hat w_{k+1}\cdot\Big(w_{k+1}-aw_k\\
&\qquad-\frac{\tilde g}{\sqrt N}J^\top w_k\Big)-\frac12\sum_{i=1}^N\mathbf w_i^\top\hat Q\mathbf w_i\Big\}.
\end{split}
\end{equation}
The weights now appear only in the two terms $-i\hat w_0\cdot V$ and $-i\tilde g\sum_k\hat w_{k+1}\cdot\zeta_k$, through the backward inputs $\zeta_k=J^\top w_k/\sqrt N$. At fixed readouts the $\zeta_k$ are linear in $J$, hence Gaussian, with $\E_J\big[(\zeta_k)_i(\zeta_{k'})_j\big]=\delta_{ij}\,w_k\cdot w_{k'}/N=\delta_{ij}\,Q_{kk'}$, since the $\delta$-function sets the scalar products of the readouts equal to the backward covariance. Averaging over $J$ and $V$ gives
\begin{equation}\label{eq:app-Javg}
\begin{aligned}
&\E_{J,V}e^{-i\hat w_0\cdot V-i\tilde g\sum_{k=0}^{T-2}\hat w_{k+1}\cdot\zeta_k}\\
&\quad=e^{-\frac12\hat w_0\cdot\hat w_0-\frac{\tilde g^{\,2}}2\sum_{k,k'=0}^{T-2}Q_{kk'}\hat w_{k+1}\cdot\hat w_{k'+1}}.
\end{aligned}
\end{equation}
The average over the weights therefore replaces the recurrent input of each neuron by a Gaussian noise, independent across neurons, whose covariance is the backward covariance itself, and the readout $V_i$ by a unit-variance noise at lag $0$.

After the average, every term in the exponent of Eq.~\eqref{eq:pQ} is a sum over neurons, and the integral factorizes. We collect the response fields of neuron $i$ in $\hat{\mathbf w}_i=(\hat w_{i0},\dots,\hat w_{i,T-1})^\top$ and define the $T\times T$ shift matrix $S$, with entries $S_{kk'}=\delta_{k,k'+1}$ for $k,k'=0,\dots,T-1$, so that $(S\mathbf w)_k=w_{k-1}$ for $k\ge1$ and $(S\mathbf w)_0=0$, the matrix $D=\Id-aS$, and the unit vector $e_0=(1,0,\dots,0)^\top$. In this notation the constraints of neuron $i$ in Eq.~\eqref{eq:pQ} are $i\hat{\mathbf w}_i^\top D\mathbf w_i$, and its term in Eq.~\eqref{eq:app-Javg} is $-\frac12\hat{\mathbf w}_i^\top\Sigma_\zeta(Q)\hat{\mathbf w}_i$, with
\begin{equation}\label{eq:app-Sigzeta}
\Sigma_\zeta(Q)=e_0e_0^\top+\tilde g^{\,2}SQS^\top.
\end{equation}
Only the backward covariance at lags $0,\dots,T-2$ enters, and we write $Q_{0:T-2}$ for this block of $Q$. We define the integral of one neuron,
\begin{equation}\label{eq:app-Xi}
\Xi(Q,\hat Q)=\int\frac{d^T\mathbf w\,d^T\hat{\mathbf w}}{(2\pi)^T}\,e^{i\hat{\mathbf w}^\top D\mathbf w-\frac12\hat{\mathbf w}^\top\Sigma_\zeta(Q)\hat{\mathbf w}-\frac12\mathbf w^\top\hat Q\mathbf w},
\end{equation}
so that
\begin{equation}\label{eq:app-PXi}
\mathcal P_N(Q)\propto\int d\hat Q\,e^{\frac N2\tr\hat QQ}\,\Xi(Q,\hat Q)^N .
\end{equation}

Without the last term in its exponent, the integral over $\hat{\mathbf w}$ in Eq.~\eqref{eq:app-Xi} is the Gaussian density, with covariance $\Sigma_\zeta(Q)$, of $D\mathbf w$. It describes the free backward process of a single neuron, Eq.~\eqref{eq:oneneuron}, which in vector form reads
\begin{equation}\label{eq:app-SD}
D\mathbf w=V_i\,e_0+\tilde gS\boldsymbol\zeta,
\end{equation}
with $V_i$ a standard Gaussian variable and $\boldsymbol\zeta=(\zeta_0,\dots,\zeta_{T-1})^\top$ a Gaussian noise of covariance $Q$, so that the right-hand side has covariance $\Sigma_\zeta(Q)$. The inverse of the lower triangular matrix $D$, with entries $(D^{-1})_{kk'}=a^{k-k'}$ for $k\ge k'$ and zero otherwise, is the Green function of the single-neuron recursion. The trajectory $\mathbf w=D^{-1}(V_ie_0+\tilde gS\boldsymbol\zeta)$ is therefore Gaussian with covariance
\begin{equation}\label{eq:SigmaP}
\Sigma_0(Q)=D^{-1}\Sigma_\zeta(Q)D^{-\top}.
\end{equation}
The quantity $\Xi$ is thus the average over the trajectories of the free process of the reweighting $e^{-\frac12\mathbf w^\top\hat Q\mathbf w}$ imposed by the $\delta$-function on the backward covariance, a Gaussian integral,
\begin{equation}\label{eq:app-z}
\begin{split}
\Xi(Q,\hat Q)&=\E_{\mathbf w\sim\mathcal N(0,\Sigma_0(Q))}\,e^{-\frac12\mathbf w^\top\hat Q\mathbf w}\\
&=\det\big(\Id+\Sigma_0(Q)\hat Q\big)^{-1/2}.
\end{split}
\end{equation}
Divided by $\Xi$, the reweighted trajectory is a Gaussian vector with zero mean and covariance
\begin{equation}\label{eq:app-Sigtilde}
\tilde\Sigma(Q,\hat Q)=\big(\Sigma_0(Q)^{-1}+\hat Q\big)^{-1}.
\end{equation}
Inserting $\mathcal P_N(Q)$ into Eq.~\eqref{eq:app-ZQ} gives
\begin{equation}
    Z\propto\int dQ\,d\hat Q\,e^{N\mathcal S(Q,\hat Q)}
\end{equation}
with the action
\begin{equation}\label{eq:app-action}
\begin{split}
&\mathcal S(Q,\hat Q)=\frac12\tr\hat QQ\\
&\quad-\frac12\log\det\big(\Id+\Sigma_0(Q)\,\hat Q\big)\\
&\quad-\frac1{2N}\,y^{\star\top}\big(K_Q+\beta^{-1}\Id\big)^{-1}y^\star\\
&\quad-\frac1{2N}\log\det\big(K_Q+\beta^{-1}\Id\big),
\end{split}
\end{equation}
as in Eq.~\eqref{eq:action}.
The action is of order one and depends on $T(T+1)$ numbers only, so the integral is dominated by the saddle point, $\frac1N\log Z\simeq\mathrm{extr}_{Q,\hat Q}\,\mathcal S$. All steps before it are exact at any $N$, and the saddle point is the only approximation.

\subsection{Saddle-point equations}\label{app:var}
We write $\partial f/\partial Q$ for the matrix with entries $\partial f/\partial Q_{kk'}$, with $Q_{kk'}$ and $Q_{k'k}$ treated as independent, and the same for $\hat Q$. By Eqs.~\eqref{eq:app-Sigzeta} and~\eqref{eq:SigmaP}, with $(D^{-1})_{lk}=a^{l-k}$ for $l\ge k$, the entries of $\Sigma_0$ are
\begin{equation}\label{eq:app-L}
(\Sigma_0)_{ll'}=a^{l+l'}+\tilde g^{\,2}\sum_{k<l}\sum_{k'<l'}a^{l-k-1}a^{l'-k'-1}Q_{kk'}.
\end{equation}
The first term comes from the readout at lag $0$. In the second, the noise $\tilde g\zeta_k$ received at lag $k$ enters the trajectory at lag $k+1$ and reaches lag $l$ with the factor $a^{l-k-1}$. The logarithm in the action depends on $Q$ only through $\Sigma_0$, which is linear in $Q$. With $Y=\hat Q(\Id+\Sigma_0\hat Q)^{-1}$, its derivative with respect to $\Sigma_0$, the derivatives of the logarithm are
\begin{equation}\label{eq:app-dlogdet}
\begin{aligned}
&\frac{\partial}{\partial\hat Q_{kk'}}\log\det\big(\Id+\Sigma_0\hat Q\big)=\tilde\Sigma_{kk'},\\
&\Phi_{kk'}\equiv\frac{\partial}{\partial Q_{kk'}}\log\det\big(\Id+\Sigma_0\hat Q\big)=\sum_{l,l'=0}^{T-1}Y_{ll'}\,\frac{\partial(\Sigma_0)_{ll'}}{\partial Q_{kk'}}.
\end{aligned}
\end{equation}
We call $\Phi$ the feedback, since the backward covariance sets the covariance of the noise that drives the backward trajectories and thus feeds back on their covariance $\Sigma_0$. By Eq.~\eqref{eq:app-L},
\begin{equation}\label{eq:app-fb}
\Phi_{kk'}=\tilde g^{\,2}\sum_{l>k}\sum_{l'>k'}a^{l-k-1}a^{l'-k'-1}\,Y_{ll'},
\end{equation}
or in matrix form $\Phi=\tilde g^{\,2}S^\top D^{-\top}YD^{-1}S$, since $(D^{-1}S)_{lk}=a^{l-k-1}$ for $l>k$, and it vanishes when $\tilde g=0$. The derivatives of the action are
\begin{equation}\label{eq:app-dS}
\begin{split}
&\frac{\partial\mathcal S}{\partial\hat Q}=\frac12\big(Q-\tilde\Sigma\big),\\
&\frac{\partial\mathcal S}{\partial Q}=\frac12\hat Q-\frac12\Phi-\frac1{2N}\frac{\partial\Psi}{\partial Q},
\end{split}
\end{equation}
and setting both derivatives to zero gives the saddle-point equations
\begin{equation}\label{eq:app-mf}
Q=\big(\Sigma_0(Q)^{-1}+\hat Q\big)^{-1},\qquad\hat Q=\Gamma+\Phi(Q,\hat Q),
\end{equation}
with the task term $\Gamma=\frac1N\partial\Psi/\partial Q$. The first is Eq.~\eqref{eq:mf}. The feedback $\Phi$ is nonzero because $\Sigma_0$ depends on $Q$, and it vanishes with $\tilde g$.

The derivative of $\Psi$ is
\begin{equation}\label{eq:app-dPsi}
\frac{\partial\Psi}{\partial Q_{kk'}}=\tr\Big[\big(\Id-\mathcal R\,y^\star y^{\star\top}\big)\mathcal R\,\frac{\partial K_Q}{\partial Q_{kk'}}\Big],
\end{equation}
with $\mathcal R=(K_Q+\beta^{-1}\Id)^{-1}$ and $\partial K_Q/\partial Q_{kk'}$ read off from Eq.~\eqref{eq:app-SigmaQ}.

The conjugate can be eliminated to recover the entropy of the backward covariance. At fixed $Q$ the first of Eqs.~\eqref{eq:app-mf} gives $\hat Q=Q^{-1}-\Sigma_0(Q)^{-1}$. Inserted in the first two terms of the action, it gives
\begin{equation}\label{eq:app-elim}
\begin{split}
&\frac12\tr\hat QQ-\frac12\log\det\big(\Id+\Sigma_0\hat Q\big)\\
&\quad=-\frac12\Big[\tr\Sigma_0^{-1}Q-T+\log\det\Sigma_0\\
&\qquad-\log\det Q\Big]=\mathcal A(Q),
\end{split}
\end{equation}
with $\mathcal A$ of Eq.~\eqref{eq:costA}, and the saddle point becomes the maximization~\eqref{eq:summary} over the backward covariance alone. Up to subleading factors, $e^{N\mathcal A(Q)}$ is the density of the backward covariance in a random network, and $N\mathcal A(Q)$ is the entropy of the backward covariance.

Without a task, $\Gamma=0$, $\hat Q=0$ solves the second of Eqs.~\eqref{eq:app-mf}, and the first reduces to
\begin{equation}\label{eq:freeSC}
Q=\Sigma_0(Q)=D^{-1}\Sigma_\zeta(Q)D^{-\top},
\end{equation}
which corresponds to the dynamical mean-field equation of the random linear network, written for the free backward process of a single neuron driven by a Gaussian backward input whose covariance is the backward covariance itself. The entry $(k,k')$ of $\Sigma_0(Q)$ contains only entries of $Q$ at smaller lags, $Q_{jj'}$ with $j<k$ and $j'<k'$, and the entries at lag $0$ contain none. The equation can therefore be solved forward in the lag, starting from lag $0$, as the single-neuron process itself is. Its solution $Q_0$ is the backward covariance of the random network, Eq.~\eqref{eq:K0}. With a task at fixed $P$, $\Psi$ is of order $P$ and moves the backward covariance away from $Q_0$ by a relative amount of order $P/N$. In the infinite-width limit at fixed $P$ the backward covariance therefore stays at $Q_0$, and the outputs are the Gaussian process of the random network, with the kernel $K_{Q_0}$, conditioned on the training data. In the proportional regime $\Psi$ is of order $N$, competes with the entropy of the backward covariance, and the backward covariance moves away from $Q_0$ by a relative amount of order one.

\subsection{The backward covariance at finite $N$}\label{app:exactlaw}
The saddle point of Appendix~\ref{app:var} gives the distribution of the backward covariance at large $N$. For linear units we can compute the exact distribution at any finite $N\ge T$. We assume $\tilde g\neq0$. The readouts $w_0,\dots,w_{T-1}$ are then linearly independent with probability one, so that the backward covariance is invertible. For $N<T$ the backward covariance is singular and has no density. We do not treat this case here, but we expect it to add no fundamental difficulty.

\emph{Density of the readouts.} We first compute the density $\mathcal P(W)$ of the matrix $W=[w_0,\dots,w_{T-1}]$ of the readouts. With $M=J^\top/\sqrt N$ they follow the recursion
\begin{equation}\label{eq:app-wrec}
w_0=V,\qquad w_{k+1}=a\,w_k+\tilde g\,Mw_k ,
\end{equation}
for $k=0,\dots,T-2$. The readouts are polynomials in $M$, which a priori makes their distribution hard to compute directly. We write it instead as the average over the weights of $\delta$-functions that impose the recursion,
\begin{equation}\label{eq:app-pWdelta}
\begin{split}
\mathcal P(W)=\E_{J,V}\Big[&\delta(w_0-V)\\
&\times\prod_{k=0}^{T-2}\delta\big(w_{k+1}-aw_k-\tilde gMw_k\big)\Big].
\end{split}
\end{equation}
In Eq.~\eqref{eq:app-pWdelta} the matrix $W$ is the point at which the density is evaluated, and not a function of the weights. The backward inputs $\zeta_k=Mw_k$ are therefore linear in $J$, and Gaussian, with covariance
\[
\E_J\big[(\zeta_k)_i(\zeta_{k'})_j\big]=\delta_{ij}\,\frac{w_k\cdot w_{k'}}N=\delta_{ij}\,Q_{kk'},
\]
where $Q=W^\top W/N$ is the backward covariance of $W$. Different neurons are independent. For neuron $i$ the $\delta$-functions give the Gaussian density of $V_i$ and $\tilde g\zeta_{i0},\dots,\tilde g\zeta_{i,T-2}$, with covariance $\Sigma_\zeta(Q)$ of Eq.~\eqref{eq:app-Sigzeta}, evaluated at $w_{i0}$ and at the increments $w_{i,k+1}-aw_{ik}$, which together form $D\mathbf w_i$ of Eq.~\eqref{eq:app-SD}. Since $\det D=1$, this is the Gaussian density of $\mathbf w_i$ with covariance $\Sigma_0(Q)$ of Eq.~\eqref{eq:SigmaP}, and
\begin{equation}\label{eq:app-pW}
\begin{split}
\mathcal P(W)&=\prod_{i=1}^N\N\big(\mathbf w_i;0,\Sigma_0(Q)\big)\\
&=\frac{e^{-\frac N2\tr\Sigma_0(Q)^{-1}Q}}{(2\pi)^{NT/2}\det\Sigma_0(Q)^{N/2}}\equiv p(Q).
\end{split}
\end{equation}
The density of the readouts is thus a function $p(Q)$ of their backward covariance alone. The trajectories $\mathbf w_i$ of the neurons look like independent Gaussian vectors, but they are coupled, because their covariance $\Sigma_0(Q)$ depends on the backward covariance $Q=W^\top W/N$, to which all trajectories contribute. In the limit $N\to\infty$ the backward covariance becomes self-averaging, $\Sigma_0(Q)$ becomes a deterministic matrix, and the trajectories decouple into the independent copies of the free backward process.

\emph{Density of the backward covariance.} Since all matrices $W$ with the same backward covariance $Q$ have the same density $p(Q)$, the density of the backward covariance is $p(Q)$ times the volume of these matrices,
\begin{equation}\label{eq:app-vol}
\begin{split}
\mathcal P_N(Q)&=\int dW\,\mathcal P(W)\,\delta\Big(Q-\frac{W^\top W}N\Big)\\
&=p(Q)\,\mathrm{Vol}(Q),\\
\mathrm{Vol}(Q)&=\int dW\,\delta\Big(Q-\frac{W^\top W}N\Big)\\
&=\frac{(\pi N)^{NT/2}}{\Gamma_T(N/2)}\,(\det Q)^{\frac{N-T-1}2},
\end{split}
\end{equation}
with $\Gamma_T(x)=\pi^{T(T-1)/4}\prod_{j=1}^T\Gamma\big(x-\frac{j-1}2\big)$ and $\Gamma$ Euler's gamma function~\cite{Muirhead1982}. The volume is a geometric factor, the same for any distribution of the readouts. For readouts whose trajectories are independent Gaussian vectors with a covariance $\Sigma_0$ that does not depend on $Q$, the product $p(Q)\,\mathrm{Vol}(Q)$ would be the Wishart distribution with scale matrix $\Sigma_0/N$~\cite{Muirhead1982}. Here we get
\begin{equation}\label{eq:app-ratio}
\begin{split}
\mathcal P_N(Q)={}&\frac{(N/2)^{NT/2}}{\Gamma_T(N/2)}\,\frac{(\det Q)^{\frac{N-T-1}2}}{\det\Sigma_0(Q)^{N/2}}\\
&\times e^{-\frac N2\tr\Sigma_0(Q)^{-1}Q}.
\end{split}
\end{equation}
Writing $(\det Q)^{\frac{N-T-1}2}=(\det Q)^{-\frac{T+1}2}(\det Q)^{\frac N2}$ and collecting the terms proportional to $N$ in the exponent gives the entropy $\mathcal A$,
\begin{equation}\label{eq:app-pNfinal}
\mathcal P_N(Q)=C_{N,T}\,(\det Q)^{-\frac{T+1}2}\,e^{N\mathcal A(Q)},
\end{equation}
with $\mathcal A$ of Eq.~\eqref{eq:costA} and $C_{N,T}=(N/(2e))^{NT/2}/\Gamma_T(N/2)$. Like the density of the readouts, this density of the backward covariance has a Wishart form, but its scale matrix $\Sigma_0(Q)/N$ depends on the backward covariance itself, at earlier lags, because the readouts that define the backward covariance are generated by the same recurrent weights at every lag. For $T=1$ the covariance is $1$ and $Q$ is a $\chi^2_N/N$ variable. At large $N$, by Stirling's formula, $\log C_{N,T}$ grows only logarithmically with $N$, and $N\mathcal A(Q)$ is the entropy of the backward covariance found with the saddle point.

\begin{figure}[tb]\centering\includegraphics[width=\columnwidth]{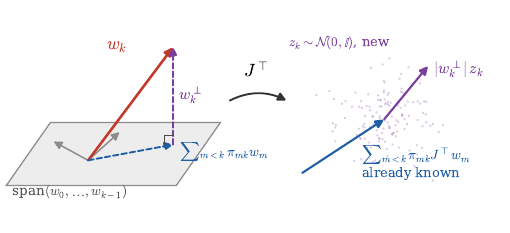}
\caption{One step of the backward recursion. The readout $w_k$ (red) is split into its projection on the earlier readouts (gray plane) and the part $w_k^\perp$ perpendicular to them. The image of the projection under $J^\top$ is fixed by the earlier steps (blue). The image of $w_k^\perp$ is $|w_k^\perp|z_k$, the last term of Eq.~\eqref{eq:app-cond} multiplied by $\sqrt N$, where $z_k$ is the image of a direction to which the earlier steps have not applied $J^\top$. Given the earlier steps, the components of this image are independent Gaussian variables with variance $|w_k^\perp|^2$, as follows from the density of the backward covariance. Dashed blue, the projection $\sum_{m<k}\pi_{mk}w_m$ and its known image. Purple, $w_k^\perp$ and the image $|w_k^\perp|z_k$. The cloud, centered on the known image, sketches the distribution of the image of $w_k$, and the purple arrow one draw.}\label{fig:gs}\end{figure}

\emph{Coordinates of the backward covariance.} The backward covariance is badly suited to numerical work at long sequences. Its entries scale as powers of the learned eigenvalues and span many orders of magnitude, and readouts that become nearly parallel make it nearly singular, mirroring the vanishing gradients of recurrent networks. We use instead coordinates that follow the recursion one lag at a time (Fig.~\ref{fig:gs}). At lag $k$ we split $w_k$ into a combination $\sum_{m<k}\pi_{mk}w_m$ of the earlier readouts and a part $w_k^\perp$ perpendicular to them. The coefficients $\pi_{mk}$ and the length $|w_k^\perp|$ depend only on the backward covariance. The earlier steps have already fixed the image of the combination under $M$, so that
\begin{equation}\label{eq:app-cond}
\zeta_k=\sum_{m<k}\pi_{mk}\,\zeta_m+\frac{|w_k^\perp|}{\sqrt N}\,z_k ,
\end{equation}
where $z_k=J^\top n_k$ is the image of the new direction $n_k=w_k^\perp/|w_k^\perp|$.

The directions $n_0,\dots,n_{T-1}$ form an orthonormal basis of the readouts. In this basis $Mn_j$ has components $\eta_{ij}=n_i\cdot Mn_j$ along the directions $n_i$ with $i\le j$, a part of length $s_j$ along the next direction $n_{j+1}$, and nothing else, for $j\le T-2$. The length $v$ of the readout, $v^2=|V|^2/N$, the lengths $s_0,\dots,s_{T-2}$ and the components $\eta_{ij}$, $0\le i\le j\le T-2$, are $T(T+1)/2$ numbers, as many as the entries of $Q$. They are the numbers that the Arnoldi iteration~\cite{Arnoldi1951} started from $V$ computes for $M$. Through the recursion~\eqref{eq:app-wrec} they fix the readouts in this basis, and hence the backward covariance, and the backward covariance fixes them in turn.

Their density follows from Eq.~\eqref{eq:app-pNfinal} by a change of variables. In the basis the readouts divided by $\sqrt N$ form an upper triangular matrix $R$, with $Q=R^\top R$ and diagonal $R_{kk}=|w_k^\perp|/\sqrt N=v\,\tilde g^ks_0\cdots s_{k-1}$. Each step of the recursion adds a column of $R$, which contains the new numbers $s_k$ and $\eta_{0k},\dots,\eta_{kk}$ only through the terms $\tilde gR_{kk}s_k$ and $\tilde gR_{kk}\eta_{ik}$. Collecting the Jacobians of these steps and of $Q=R^\top R$, the prefactor $(\det Q)^{-(T+1)/2}$ becomes, in the variables $\log v^2$, $\log s_j$ and $\eta_{ij}$, the product of the factors $s_j^{-(j+1)}$, and a direct computation in the same basis turns the entropy into a sum of one term per number,
\begin{equation}\label{eq:app-Aseq}
\mathcal A=-\tfrac12\big(v^2-1-\log v^2\big)-\tfrac12\sum_{j}\big(s_j^2-1-\log s_j^2\big)-\tfrac12\sum_{i\le j}\eta_{ij}^2 .
\end{equation}
The density is then a product of one factor per number, so that under the prior these numbers are independent. The components $\eta_{ij}$ are Gaussian with variance $1/N$, $Ns_j^2$ is a $\chi^2$ variable with $N-j-1$ degrees of freedom and $Nv^2$ one with $N$ degrees of freedom. This is what Fig.~\ref{fig:gs} depicts. Each new direction is hit by an image independent of the earlier ones, as in the analysis of message-passing algorithms~\cite{Bolthausen2014,BayatiMontanari2011} and in the stochastic reductions of Gaussian random matrices~\cite{DumitriuEdelman2002}. Unlike the backward covariance, these numbers stay well conditioned at long sequences, which is why we use them for the saddle point and for sampling the backward covariance. We will analyze this formulation, its continuum limit and its mathematical connections in a future publication.

\subsection{Networks with nonlinear units: Gaussian equivalence}\label{app:gep}
For nonlinear units the recurrent weights and the readout act on the activities $\phi(h^\mu(t))$, with $\phi$ applied to each component. In the exponent of Eq.~\eqref{eq:app-msrj} the recurrent term and the readout term become
\begin{equation}\label{eq:app-nlterms}
\begin{split}
&-\frac{i\tilde g}{\sqrt N}\sum_{\mu=1}^P\sum_{t=1}^T\hat h^\mu(t)\cdot J\phi\big(h^\mu(t-1)\big)\\
&-\frac i{\sqrt N}\sum_{\mu=1}^P\sum_{t=1}^T\hat\epsilon_{\mu t}\,V\cdot\phi\big(h^\mu(t)\big).
\end{split}
\end{equation}
These two terms are nonlinear in the fields $h$, which prevents the integration that gave the backward recursion~\eqref{eq:app-hrec}. We restore linearity by writing each activity as its mean, plus a part linear in its field, plus a residual, with coefficients depending on the statistics of the untrained network. In the rest of the calculation these coefficients are fixed numbers, like the input Gram matrix $G$.

\emph{Prior statistics.} The coefficients require the statistics of the fields of the untrained network on the fixed training inputs. Setting $\hat\epsilon=0$ in the characteristic function $\E_{\rm prior}e^{-i\hat\epsilon^\top\epsilon}$ of Eq.~\eqref{eq:app-Zomega} removes the likelihood, together with the readout term of Eq.~\eqref{eq:app-nlterms}, and the path integral describes the untrained network on the training sequences, whose statistics are those of the dynamical mean-field theory of random networks~\cite{Sompolinsky1988,Crisanti2018,MoynotSamuelides2002,Yang2019,Clark2026}. We write $\E$ for $\E_{\rm prior}$, and define the covariance of the fields and the second moment of the activities of a neuron $i$,
\begin{equation}\label{eq:app-ChCphi}
\begin{gathered}
C_h^{\mu\nu}(t,t')=\E\,h_i^\mu(t)\,h_i^\nu(t'),\\
C_\phi^{\mu\nu}(t,t')=\E\,\phi\big(h_i^\mu(t)\big)\,\phi\big(h_i^\nu(t')\big),
\end{gathered}
\end{equation}
the same for every neuron. The average over $U$ is as for linear units, and the average over $J$ gives
\begin{equation}\label{eq:app-Jnl}
\begin{split}
&\exp\Big\{-\frac{\tilde g^{\,2}}{2N}\sum_{\mu,\nu=1}^P\sum_{t,t'=1}^T\hat h^\mu(t)\cdot\hat h^\nu(t')\\
&\qquad\times\sum_{j=1}^N\phi\big(h_j^\mu(t-1)\big)\,\phi\big(h_j^\nu(t'-1)\big)\Big\}.
\end{split}
\end{equation}
At large $N$ the sum over neurons, divided by $N$, takes its average $C_\phi^{\mu\nu}(t-1,t'-1)$. Each neuron is then driven by two independent Gaussian inputs, the external one with covariance $G$ and the recurrent one with covariance $\tilde g^{\,2}C_\phi$, and its fields $h_i^\mu(t)$ are jointly Gaussian, with zero mean and the covariance
\begin{equation}\label{eq:app-Ch}
\begin{split}
&C_h^{\mu\nu}(t,t')=\sum_{s=1}^t\sum_{s'=1}^{t'}a^{t-s}a^{t'-s'}\\
&\quad\times\Big[G^{\mu\nu}(s,s')+\tilde g^{\,2}C_\phi^{\mu\nu}(s-1,s'-1)\Big],
\end{split}
\end{equation}
with $C_\phi(0,\cdot)=0$, since $h(0)=0$ and $\phi(0)=0$ for the units considered. The average in $C_\phi$ is over the Gaussian pair $(h_i^\mu(s),h_i^\nu(s'))$ with covariance entries $C_h$, so that Eq.~\eqref{eq:app-Ch} is solved forward in time on the training inputs. These are statistics of the random network, without the targets. Note that the covariance of the fields on two sequences involves only the inputs of those two sequences, so it does not depend on the other sequences of the training set and holds for any $P$.

\emph{Decomposition.} Under the prior, the field $h_i^\mu(t)$ of a neuron is Gaussian with zero mean and variance $\sigma^2_{\mu t}=C_h^{\mu\mu}(t,t)$. To separate the part of the activity that a linear network can carry from the rest, we expand the activity in polynomials of its field that are uncorrelated under this Gaussian distribution, the Hermite polynomials adapted to the variance $\sigma^2$. The first three are
\begin{equation}\label{eq:app-He}
\mathrm{He}_0(x;\sigma^2)=1,\quad\mathrm{He}_1(x;\sigma^2)=x,\quad\mathrm{He}_2(x;\sigma^2)=x^2-\sigma^2 .
\end{equation}
For jointly Gaussian variables $x$ and $x'$ with zero mean, variances $\sigma^2$ and $\sigma'^2$ and covariance $c$,
\begin{equation}\label{eq:app-Heorth}
\E_{x,x'}\big[\mathrm{He}_n(x;\sigma^2)\,\mathrm{He}_m(x';\sigma'^2)\big]=\delta_{nm}\,n!\,c^n .
\end{equation}
For $x'=x$ the polynomial of degree $n$ has the squared norm $n!\,\sigma^{2n}$, so that the coefficient of each polynomial in the expansion of the activity is the projection of the activity on it, divided by this norm,
\begin{equation}\label{eq:app-hermite}
\begin{gathered}
\phi\big(h_i^\mu(t)\big)=\sum_{n\ge0}\frac{\phi_n^\mu(t)}{n!}\,\mathrm{He}_n\big(h_i^\mu(t);\sigma^2_{\mu t}\big),\\
\phi_n^\mu(t)=\frac{\E\big[\phi\big(h_i^\mu(t)\big)\,\mathrm{He}_n\big(h_i^\mu(t);\sigma^2_{\mu t}\big)\big]}{\sigma^{2n}_{\mu t}}.
\end{gathered}
\end{equation}
We keep the first two terms in the expansion and collect all the others, $n\ge2$, in a residual,
\begin{equation}\label{eq:app-stein}
\phi\big(h_i^\mu(t)\big)=\phi_0^\mu(t)+\phi_1^\mu(t)\,h_i^\mu(t)+\rho_i^\mu(t).
\end{equation}
The constant $\phi_0^\mu(t)=\E\,\phi(h_i^\mu(t))$ is the mean activity. The coefficient of the field,
\begin{equation}\label{eq:app-gain}
\phi_1^\mu(t)=\frac{\E\big[\phi\big(h_i^\mu(t)\big)\,h_i^\mu(t)\big]}{\sigma^2_{\mu t}}=\E\,\phi'\big(h_i^\mu(t)\big),
\end{equation}
is the gain, the average slope of $\phi$, used in Sec.~\ref{sec:gep}.

The second moment of the activities follows from the same expansion through Mehler's formula~\cite{MeiMontanari2022},
\begin{equation}\label{eq:app-Kres}
\begin{split}
&C_\phi^{\mu\nu}(t,t')=\phi_0^\mu(t)\phi_0^\nu(t')\\
&\qquad+\phi_1^\mu(t)\phi_1^\nu(t')\,C_h^{\mu\nu}(t,t')+\mathcal K_{\rm res}^{\mu\nu}(t,t'),\\
&\mathcal K_{\rm res}^{\mu\nu}(t,t')=\sum_{n\ge2}\frac{\phi_n^\mu(t)\,\phi_n^\nu(t')}{n!}\big(C_h^{\mu\nu}(t,t')\big)^n.
\end{split}
\end{equation}
The three terms are the contributions of the mean, of the linear part and of the residual. The last one is the covariance of the residuals, $\E\,\rho_i^\mu(t)\rho_i^\nu(t')=\mathcal K^{\mu\nu}_{\rm res}(t,t')$, and by the same orthogonality the residual is uncorrelated with all fields of the same neuron, not only with its own. For erf and rectified units the sum over degrees is not needed: their second moment $C_\phi$ for Gaussian fields is known in closed form~\cite{Williams1997,ChoSaul2009}, and $\mathcal K_{\rm res}$ follows by subtracting the mean and linear terms.

\emph{The Gaussian-equivalent network.} We collect the residuals of all neurons in the vector $\rho^\mu(t)$, and write $\mathbf 1$ for the vector with all $N$ entries equal to one, so that the mean activities are $\phi_0^\mu(t)\mathbf 1$. With the decomposition~\eqref{eq:app-stein} the update of the fields becomes
\begin{equation}\label{eq:app-netnl}
\begin{split}
h^\mu(t)&=A^\mu_{t-1}h^\mu(t-1)+U\xi^\mu(t)\\
&\quad+\frac{\tilde g}{\sqrt N}J\big(\rho^\mu(t-1)+\phi_0^\mu(t-1)\mathbf 1\big),
\end{split}
\end{equation}
where $\rho^\mu(0)$ and $\phi_0^\mu(0)$ vanish, and the linear part of the recurrent input enters the one-step propagator with the gain of each sample and step,
\begin{equation}\label{eq:app-Amu}
A^\mu_r=a\Id+\tilde g\,\phi_1^\mu(r)\frac J{\sqrt N}=a\big(1-\phi_1^\mu(r)\big)\Id+\phi_1^\mu(r)A .
\end{equation}
The output becomes $y^\mu(t)=V\cdot[\phi_1^\mu(t)h^\mu(t)+\rho^\mu(t)+\phi_0^\mu(t)\mathbf 1]/\sqrt N$. The Gaussian equivalence replaces the residuals, which are functions of the fields, by noise sources that do not depend on the fields, averaged together with the weights. From here on $\rho$ denotes these sources. The replacement rests on three assumptions:
\begin{enumerate}
\item[(i)] \emph{Gaussianity.} The noise sources are Gaussian with zero mean and the covariance of the residuals under the prior, $\E_\rho\big[\rho_i^\mu(t)\rho_j^\nu(t')\big]=\delta_{ij}\,\mathcal K_{\rm res}^{\mu\nu}(t,t')$, independent across neurons.
\item[(ii)] \emph{Independence.} They are independent of the weights. In the network the residuals are functions of the fields, and through them of the weights, and our approximation replaces their joint distribution with the weights by the product of the prior and of the distribution (i).
\item[(iii)] \emph{Prior statistics.} The means, gains and residual covariance keep their prior values during learning.
\end{enumerate}
With these, Eq.~\eqref{eq:app-netnl} is the Gaussian-equivalent network of Eq.~\eqref{eq:gen-net}, a linear network with the same weights, driven by the inputs, by the colored noise $\rho$ and by the mean.

\subsection{Networks with nonlinear units: reduction to the backward covariance}\label{app:equiv}

The Gaussian-equivalent network~\eqref{eq:app-netnl} is linear, and it is driven by two kinds of sources. The inputs $U\xi$ enter the fields, whereas the residuals $\rho$ and the mean $\phi_0\mathbf 1$ enter the activities, on the other side of the nonlinearity. As for the linear network, Eq.~\eqref{eq:ydirect}, its outputs are sums of scalar products of these sources with readouts propagated backward through the dynamics. These readouts now depend on the sequence through the gains, but they are combinations of the back-propagated readouts $w_k=(A^\top)^kV$ of the linear network with coefficients fixed by the prior, so that the outputs are again Gaussian at fixed $J$ and $V$, with a kernel $K^\phi_Q$ that is linear in the backward covariance.

\emph{Readouts propagated with the gains.} By Eq.~\eqref{eq:app-netnl}, the field of sequence $\mu$ is advanced from step $r$ to step $r+1$ by the propagator $A^\mu_r$ of Eq.~\eqref{eq:app-Amu}. A field injected at step $s$ therefore reaches step $t$ multiplied by $A^\mu_{t-1}\cdots A^\mu_s$, and the output of step $t$ reads it through $\phi_1^\mu(t)V/\sqrt N$. Its contribution to $y^\mu(t)$ is the scalar product of the injected field with $\phi_1^\mu(t)\,\tilde w^\mu_{ts}/\sqrt N$, where
\begin{equation}\label{eq:app-hsol}
\tilde w^\mu_{tt}=V,\qquad\tilde w^\mu_{ts}=A^{\mu\top}_s\,\tilde w^\mu_{t,s+1}\quad(s<t)
\end{equation}
is the readout propagated back from $t$ to $s$ with the gains of sequence $\mu$, the counterpart of $w_{t-s}$ (Eq.~\eqref{eq:wtilde}). The transposed propagator of each step, $A^{\mu\top}_r=a(1-\phi_1^\mu(r))\Id+\phi_1^\mu(r)A^\top$, is a weighted sum of the leak, with the weight $a(1-\phi_1^\mu(r))$, and of one step back in the linear network, $w_k\to A^\top w_k=w_{k+1}$, with the weight $\phi_1^\mu(r)$. At each step back the propagated readout is therefore either kept, by the leak, or advanced by one lag. Starting from $w_0=V$, it is a combination of the back-propagated readouts of the linear network,
\begin{equation}\label{eq:app-bts}
\begin{gathered}
\tilde w^\mu_{ts}=\sum_{k=0}^{t-s}b^\mu_{ts,k}\,w_k,\qquad b^\mu_{tt}=e_0,\\
b^\mu_{ts}=\big[a\big(1-\phi_1^\mu(s)\big)\Id+\phi_1^\mu(s)S\big]\,b^\mu_{t,s+1},
\end{gathered}
\end{equation}
with the lag shift $S$ of Appendix~\ref{app:law} and $b^\mu_{ts}$ the vector with entries $b^\mu_{ts,k}$. The entry $k$ sums, over the paths that go back from $t$ to $s$ and advance $k$ times, the product of the weights of their steps, and it vanishes for $k>t-s$. The coefficients $b^\mu_{ts,k}$ depend only on the leak and on the prior gains, which learning does not change, and the weights enter only through the vectors $w_k$, the same as for linear units. For unit gains only the diagonal path contributes, and $\tilde w^\mu_{ts}=w_{t-s}$.

\emph{Sources entering the activities.} A residual or a mean entering the activity at step $s$ is read out directly by $V$ at $t=s$. At later times it first passes through the recurrent weights into the field of step $s+1$, and from there it is propagated as a field. Its contribution to $y^\mu(t)$ is therefore its scalar product with $\tilde v^\mu_{ts}/\sqrt N$, where
\begin{equation}\label{eq:app-vts}
\tilde v^\mu_{ss}=V,\qquad\tilde v^\mu_{ts}=\phi_1^\mu(t)\,\frac{\tilde g}{\sqrt N}J^\top\tilde w^\mu_{t,s+1}\quad(s<t),
\end{equation}
the readout propagated back to the activity of step $s$, one step through the recurrent weights beyond $\tilde w^\mu_{t,s+1}$. Since $\tilde gJ^\top/\sqrt N=A^\top-a\Id$ and $A^\top w_k=w_{k+1}$, it is again a combination of the same vectors,
\begin{equation}\label{eq:app-rhohat}
\begin{gathered}
\tilde v^\mu_{ts}=\sum_{k=0}^{t-s}d^\mu_{ts,k}\,w_k,\qquad d^\mu_{ss,k}=\delta_{k0},\\
d^\mu_{ts,k}=\phi_1^\mu(t)\big(b^\mu_{t,s+1,k-1}-a\,b^\mu_{t,s+1,k}\big)\quad(s<t),
\end{gathered}
\end{equation}
with $b^\mu_{t,s+1,-1}=0$, and like $b^\mu_{ts,k}$ the coefficients $d^\mu_{ts,k}$ depend only on the leak and on the prior gains. The outputs of the Gaussian-equivalent network are thus
\begin{equation}\label{eq:app-ynl}
\begin{split}
y^\mu(t)=\frac1{\sqrt N}\sum_{s=1}^t\Big[&\phi_1^\mu(t)\,\tilde w^\mu_{ts}\cdot U\xi^\mu(s)\\
&+\tilde v^\mu_{ts}\cdot\big(\rho^\mu(s)+\phi_0^\mu(s)\mathbf 1\big)\Big].
\end{split}
\end{equation}
These readouts are also the response fields of the network. Imposing its dynamics with response fields as in Appendix~\ref{app:fourier} and integrating out the fields gives $\hat h^\mu(s)=\frac1{\sqrt N}\sum_{t\ge s}\hat\epsilon_{\mu t}\,\phi_1^\mu(t)\,\tilde w^\mu_{ts}$, the counterpart of Eq.~\eqref{eq:adjoint}, so that back-propagation through time carries the output errors of each sequence to the field of step $s$ along the $\tilde w^\mu_{ts}$, and to its activity along the $\tilde v^\mu_{ts}$.

\emph{Averages over the input weights and the noise.} By Eq.~\eqref{eq:app-ynl} the outputs are linear in $U$ and in $\rho$, and by assumption (ii) the noise can be averaged at fixed weights. Inserting Eq.~\eqref{eq:app-ynl} in $\E_{\rm prior}e^{-i\hat\epsilon^\top\epsilon}$ and averaging over the independent standard Gaussian entries of $U$ and over the noise, Gaussian with covariance $\mathcal K_{\rm res}$ by assumption (i),
\begin{equation}\label{eq:app-Urho}
\begin{split}
&\E_{\rm prior}e^{-i\hat\epsilon^\top\epsilon}=e^{i\hat\epsilon^\top y^\star}\,\E_{J,V}\exp\Big\{\\
&\quad-\frac i{\sqrt N}\sum_{\mu,t}\sum_{s\le t}\hat\epsilon_{\mu t}\,\phi_0^\mu(s)\,\tilde v^\mu_{ts}\cdot\mathbf 1\\
&\quad-\frac1{2N}\sum_{\mu,\nu}\sum_{t,t'}\hat\epsilon_{\mu t}\hat\epsilon_{\nu t'}\sum_{s\le t}\sum_{s'\le t'}\\
&\qquad\times\Big[\phi_1^\mu(t)\phi_1^\nu(t')\,G^{\mu\nu}(s,s')\,\tilde w^\mu_{ts}\cdot\tilde w^\nu_{t's'}\\
&\qquad\quad+\mathcal K_{\rm res}^{\mu\nu}(s,s')\,\tilde v^\mu_{ts}\cdot\tilde v^\nu_{t's'}\Big]\Big\}.
\end{split}
\end{equation}
By Eqs.~\eqref{eq:app-bts} and~\eqref{eq:app-rhohat}, the scalar products in the second term are contractions of the coefficients with the backward covariance, $\tilde w^\mu_{ts}\cdot\tilde w^\nu_{t's'}=N\,b^{\mu\top}_{ts}Q\,b^\nu_{t's'}$ and $\tilde v^\mu_{ts}\cdot\tilde v^\nu_{t's'}=N\,d^{\mu\top}_{ts}Q\,d^\nu_{t's'}$.

\emph{The mean.}\phantomsection\label{app:mean} The mean must be treated separately from the inputs and the residuals. These two sources are drawn independently for each neuron, with zero mean, so that after their average the readouts appear in Eq.~\eqref{eq:app-Urho} only through scalar products, sums over neurons of products of readouts, $w_k\cdot w_{k'}=NQ_{kk'}$, which depend on the weights only through the backward covariance. The mean, instead, is the same for all neurons. It enters the activities along the uniform vector $\mathbf 1$, and its term in Eq.~\eqref{eq:app-Urho} contains $\tilde v^\mu_{ts}\cdot\mathbf 1$, that is, the sum of the entries of each readout. We therefore define the projections of the readouts on the uniform direction,
\begin{equation}\label{eq:app-uk}
u_k=\frac{\mathbf 1\cdot w_k}{\sqrt N}=\frac1{\sqrt N}\sum_{i=1}^Nw_{ik},
\end{equation}
which are not functions of the backward covariance. By Eq.~\eqref{eq:app-rhohat}, $\tilde v^\mu_{ts}\cdot\mathbf 1/\sqrt N=\sum_kd^\mu_{ts,k}u_k$, and the first term of Eq.~\eqref{eq:app-Urho} contains
\begin{equation}\label{eq:app-omega}
\begin{gathered}
\frac1{\sqrt N}\sum_{\mu,t}\sum_{s\le t}\hat\epsilon_{\mu t}\,\phi_0^\mu(s)\,\tilde v^\mu_{ts}\cdot\mathbf 1=\omega^\top u=\frac1{\sqrt N}\sum_{i=1}^N\omega^\top\mathbf w_i,\\
\omega_k=\sum_{\mu,t}\sum_{s\le t}\phi_0^\mu(s)\,\hat\epsilon_{\mu t}\,d^\mu_{ts,k},
\end{gathered}
\end{equation}
with coefficients $\omega_k$ that depend on the conjugate variables and on the prior means, but not on $J$ and $V$. The term of the mean is therefore a sum over neurons of terms linear in the backward trajectory $\mathbf w_i$ of each neuron, and we include it in the average over $J$ and $V$ of Appendix~\ref{app:law}. There, imposing the backward covariance with $\hat Q$ and averaging over $J$ and $V$ turns the trajectories of the $N$ neurons into independent copies of the single-neuron process~\eqref{eq:oneneuron}, Gaussian with zero mean and covariance $\Sigma_0(Q)$, each reweighted by $e^{-\frac12\mathbf w_i^\top\hat Q\mathbf w_i}$. The reweighted trajectory has the covariance $\tilde\Sigma$ of Eq.~\eqref{eq:app-Sigtilde}. The term of the mean adds the factor $e^{-i\omega^\top\mathbf w_i/\sqrt N}$ to the reweighting of neuron $i$, and the average~\eqref{eq:app-z} over the trajectory $\mathbf w$ of the single-neuron process, which we denote by $\E_{\mathbf w}$, becomes
\begin{equation}\label{eq:app-meanavg}
\E_{\mathbf w}\,e^{-\frac12\mathbf w^\top\hat Q\mathbf w-\frac i{\sqrt N}\omega^\top\mathbf w}=\Xi(Q,\hat Q)\,e^{-\frac1{2N}\omega^\top\tilde\Sigma\,\omega}.
\end{equation}
The product over the $N$ neurons gives the factor $e^{-\frac12\omega^\top\tilde\Sigma\omega}$, since the $N$ exponents, each of order $1/N$, add up. It is the average over the noise in Eq.~\eqref{eq:app-Urho} with $\mathcal K_{\rm res}^{\mu\nu}(s,s')$ replaced by $\phi_0^\mu(s)\phi_0^\nu(s')$ and $Q$ by $\tilde\Sigma$. The mean can change the task energy by an amount of order $N$, through a random offset shared by many outputs, and this effect is kept. Its effect on the backward covariance goes through the saddle-point equation for $\hat Q$. Without the mean, stationarity in $\hat Q$ gives $\tilde\Sigma=Q$, Eq.~\eqref{eq:mf}. With the mean, it becomes
\begin{equation}\label{eq:app-meanshift}
\begin{split}
&\tilde\Sigma^{-1/2}Q\,\tilde\Sigma^{-1/2}-\Id\\
&\qquad=\frac1N\bigl(\langle\tilde\Sigma^{-1/2}uu^\top\tilde\Sigma^{-1/2}\rangle-\Id\bigr),
\end{split}
\end{equation}
where $\langle\cdot\rangle$ is the average over the posterior at fixed backward covariance. The right-hand side is of order $1/N$ as long as the projections $u_k$ stay of order one, as in the random network, where each is a sum of $N$ independent terms divided by $\sqrt N$. We assume that they stay of order one in trained networks, whose outputs and targets are of order one, and otherwise the right-hand side would have to be kept. At large $N$ the backward covariance then equals $\tilde\Sigma$, as without the mean, and the factor of the mean becomes $e^{-\frac12\omega^\top Q\omega}$. The mean activity reaches each output through the sum of the entries of a readout, which has zero mean, so that the outputs do not acquire a mean. For odd units, such as erf, $\phi_0=0$ and the mean is absent.

\emph{The kernel.} Collecting Eqs.~\eqref{eq:app-Urho}--\eqref{eq:app-meanavg}, with the term of the mean included in the average over $J$ and $V$ as above,
\begin{equation}\label{eq:app-chfnl}
\E_{\rm prior}e^{-i\hat\epsilon^\top\epsilon}\simeq e^{i\hat\epsilon^\top y^\star}\,\E_{J,V}\,e^{-\frac12\hat\epsilon^\top K^\phi_Q\,\hat\epsilon},
\end{equation}
with equality within our approximation for odd units, the counterpart of the result of Appendix~\ref{app:fourier}, with the kernel
\begin{equation}\label{eq:app-sigphi}
\begin{split}
(K^\phi_Q)_{(\mu t),(\nu t')}&=\sum_{s=1}^t\sum_{s'=1}^{t'}\Big[\phi_1^\mu(t)\phi_1^\nu(t')\,G^{\mu\nu}(s,s')\,b^{\mu\top}_{ts}Q\,b^\nu_{t's'}\\
&\quad+\big(\mathcal K_{\rm res}^{\mu\nu}(s,s')+\phi_0^\mu(s)\phi_0^\nu(s')\big)\\
&\qquad\times d^{\mu\top}_{ts}Q\,d^\nu_{t's'}\Big],
\end{split}
\end{equation}
where $d^\mu_{ts}$ is the vector with entries $d^\mu_{ts,k}$. The first term comes from the inputs. For linear units the input of step $s$ reaches the output of step $t$ along $w_{t-s}$, and here along $\tilde w^\mu_{ts}$ of Eq.~\eqref{eq:app-hsol}, so that this term replaces $Q_{t-s,t'-s'}$ of Eq.~\eqref{eq:app-SigmaQ} by $\phi_1^\mu(t)\phi_1^\nu(t')\,\tilde w^\mu_{ts}\cdot\tilde w^\nu_{t's'}/N$. The second comes from the residuals and the mean, which reach the outputs along the $\tilde v^\mu_{ts}$ of Eq.~\eqref{eq:app-rhohat}. For $t=s$ they are read out directly, $d^\mu_{ss}=e_0$, and for $t=s$ and $t'=s'$ they contribute $\bigl(\mathcal K_{\rm res}^{\mu\nu}(s,s')+\phi_0^\mu(s)\phi_0^\nu(s')\bigr)\,Q_{00}$ with $Q_{00}=V\cdot V/N$. All the coefficients depend only on the prior statistics, and $K^\phi_Q$ is a linear function of the backward covariance $Q$, as $K_Q$.

\phantomsection\label{app:nngp}At the backward covariance $Q_0$ of the random network the kernel is the prior covariance of the outputs of the nonlinear network, its Gaussian-process kernel,
\begin{equation}\label{eq:app-nngp}
(K^\phi_{Q_0})_{(\mu t),(\nu t')}=C_\phi^{\mu\nu}(t,t').
\end{equation}
Since $K^\phi_Q$ is linear in $Q$, and $Q_0$ is the average of $Q$ over the random weights at large $N$, $K^\phi_{Q_0}$ is the prior covariance of the outputs of the Gaussian-equivalent network. In this network the recurrent input of a neuron propagates through $J$ the linear response, the noise sources and the mean, which are uncorrelated, and by Eq.~\eqref{eq:app-Kres} its covariance is $\tilde g^{\,2}\big(\phi_1\phi_1C_h+\mathcal K_{\rm res}+\phi_0\phi_0\big)=\tilde g^{\,2}C_\phi$, as in the original network. The fields of the Gaussian-equivalent network therefore have the covariance $C_h$ of Eq.~\eqref{eq:app-Ch}, and by Eq.~\eqref{eq:app-Kres} again its outputs have the covariance $\phi_1^\mu(t)\phi_1^\nu(t')C_h^{\mu\nu}(t,t')+\mathcal K_{\rm res}^{\mu\nu}(t,t')+\phi_0^\mu(t)\phi_0^\nu(t')=C_\phi^{\mu\nu}(t,t')$. Learning moves the backward covariance away from $Q_0$, and with it the weight of each pair of lags in this kernel.

\emph{The partition function.} Equation~\eqref{eq:app-chfnl} has the form found for linear units after the average over the input weights, with $K_Q$ replaced by $K^\phi_Q$, and $J$ and $V$ enter only through $Q$. The rest of the calculation is that of Secs.~\ref{app:fourier} and~\ref{app:law}, and the average over $J$ and $V$ gives the same entropy of the backward covariance, since the $w_k$ are the readouts of the linear network. Hence
\begin{equation}\label{eq:app-Znl}
\begin{gathered}
Z\propto\int dQ\,d\hat Q\;\exp\Big\{\frac N2\tr\hat QQ-\frac N2\log\det\big(\Id+\Sigma_0(Q)\hat Q\big)\\
-\frac12\,y^{\star\top}\big(K^\phi_Q+\beta^{-1}\Id\big)^{-1}y^\star-\frac12\log\det\big(K^\phi_Q+\beta^{-1}\Id\big)\Big\}.
\end{gathered}
\end{equation}
The first two terms in the exponent are the entropy of the backward covariance, the same as for the linear network, and the last two are the task energy. Nonlinear units change only the task energy, through the gains, the residual covariance and the mean, which enter the kernel with fixed coefficients.

\phantomsection\label{app:linlim}In the linear limit, $\phi(h)=h$, the decomposition has $\phi_0=0$, $\phi_1=1$ and no residual, and the Gaussian-equivalent network is the network itself. The second term of Eq.~\eqref{eq:app-sigphi} vanishes, $b^\mu_{ts,k}=\delta_{k,t-s}$ gives $b^{\mu\top}_{ts}Q\,b^\nu_{t's'}=Q_{t-s,t'-s'}$, and $K^\phi_Q$ is $K_Q$ of Eq.~\eqref{eq:app-SigmaQ}, so that Eq.~\eqref{eq:app-Znl} reduces to the action~\eqref{eq:action}.

\section{Spectra and prediction in linear networks}\label{app:linear}

    \subsection{Learned eigenvalues and outliers}\label{app:spectrum}
    The backward covariance determines the spectrum of the trained recurrent weights in the same way for every linear task. The argument has three steps. First, $Q$ fixes the action of the recurrent weights on the span of the back-propagated readouts, a $(T-1)\times(T-1)$ matrix whose eigenvalues are the learned eigenvalues. Second, given the readouts, the recurrent weights on the complement of this span keep their prior distribution. Third, combining the two, the learned eigenvalues outside the unit disc appear as outliers of $J/\sqrt N$, whereas those inside it are hidden in the bulk.
    
    We begin with the action of the recurrent weights on the readouts, writing $M=J^\top/\sqrt N$ as in Appendix~\ref{app:exactlaw}. Since $A^\top=a\Id+\tilde gM$, the recursion $w_{k+1}=A^\top w_k$ fixes how $M$ acts on the readouts $w_0,\dots,w_{T-2}$,
    	\begin{equation}\label{eq:app-MW}
    		Mw_k=\frac{w_{k+1}-a\,w_k}{\tilde g},\qquad k=0,\dots,T-2,
    	\end{equation}
    and says nothing about its action on $w_{T-1}$, to which the recursion never applies $M$. Let $E$ be the span of $w_0,\dots,w_{T-2}$. For $k<T-2$ the image $Mw_k$ lies in $E$. The last image, $Mw_{T-2}$, contains $w_{T-1}$, which has a component outside $E$. We describe the action of $M$ within $E$ by projecting its images onto $E$, writing the part of $Mw_{k'}$ in $E$ as $\sum_mC_{mk'}w_m$. Taking the scalar product with $w_k$, which does not see the part outside $E$,
    	\begin{equation}\label{eq:app-Cdef}
    		w_k\cdot Mw_{k'}=\sum_{m=0}^{T-2}(w_k\cdot w_m)\,C_{mk'} .
    	\end{equation}
    By Eq.~\eqref{eq:app-MW} the left side is $N(Q_{k,k'+1}-aQ_{kk'})/\tilde g$. On the right, the scalar products $w_k\cdot w_m$ form $NQ_{0:T-2}$, where $Q_{0:T-2}$ is the backward covariance without its last lag. With $Q^{(1)}_{kk'}=Q_{k,k'+1}$, the scalar products of the readouts with their successors, solving for $C$ gives
    	\begin{equation}\label{eq:lin-restr}
    		C=\frac{Q_{0:T-2}^{-1}Q^{(1)}-a\Id}{\tilde g},
    	\end{equation}
    with $k,k'=0,\dots,T-2$. This is the matrix of Sec.~\ref{sec:gen}. It depends on the network only through the backward covariance, and its eigenvalues are the learned eigenvalues $\lambda_{\rm c}$.
    
    The learned eigenvalues have a simple meaning. They are the modes of the best linear prediction of the last readout from the earlier ones. Only the last column of $C$ depends on the data. Its first $T-2$ columns follow from the recursion alone, $C_{mk'}=(\delta_{m,k'+1}-a\,\delta_{mk'})/\tilde g$, and the last one is $(b_m-a\,\delta_{m,T-2})/\tilde g$, where
    	\begin{equation}
    		b=Q_{0:T-2}^{-1}\,(Q_{0,T-1},\dots,Q_{T-2,T-1})^\top
    	\end{equation}
    are the coefficients of the projection of $w_{T-1}$ on $E$, the $\pi_{m,T-1}$ of Eq.~\eqref{eq:app-cond}. The matrix $\tilde gC+a\Id$ is therefore a companion matrix, and the eigenvalues $\lambda_A=a+\tilde g\lambda_{\rm c}$ of the propagator are the roots of
    	\begin{equation}\label{eq:app-charpoly}
    		z^{T-1}=\sum_{m=0}^{T-2}b_m\,z^m ,
    	\end{equation}
    the characteristic equation of the linear recursion that predicts $w_{T-1}$ from $w_0,\dots,w_{T-2}$. Readouts that decay or oscillate as $z^k$ give a root at $z$. In the random network, with backward covariance $Q_0$, the readouts are built from $V,MV,\dots$, and the new direction $M^{T-1}V$ that enters $w_{T-1}$ is orthogonal to $E$ at large $N$. Equation~\eqref{eq:app-charpoly} then reduces to $(z-a)^{T-1}=0$, and all $\lambda_{\rm c}$ vanish: the untrained network has no learned eigenvalue.
    
    To relate $\lambda_{\rm c}$ to the spectrum of $J$, we write $M$ in an orthonormal basis whose first $T-1$ vectors span $E$, obtained by orthonormalizing the readouts, whose next vector $q$ points along the part of $w_{T-1}$ orthogonal to $E$, and whose remaining vectors complete the basis,
    	\begin{equation}
    		M=\begin{pmatrix}M_{11}&M_{12}\\M_{21}&M_{22}\end{pmatrix},
    	\end{equation}
    where the index $1$ refers to $E$ and $2$ to its complement. The block $M_{11}$ is $C$ written in an orthonormal basis of $E$ and has the eigenvalues $\lambda_{\rm c}$. It is the compression of $M$ onto $E$, not its restriction to an invariant subspace, since $Mw_{T-2}$ leaves $E$. The block $M_{21}$ is the part of the image of $E$ that leaves $E$. It comes only from $w_{T-2}$ and points along $q$, so its single nonzero entry is
    	\begin{equation}\label{eq:app-eta}
    		s_{T-2}=\frac{|w_{T-1}^\perp|}{\tilde g\,|w_{T-2}^\perp|},
    	\end{equation}
    where $w_k^\perp$ is the part of $w_k$ orthogonal to the readouts that precede it. This entry is the length $s_{T-2}$ of the last new part in the coordinates of Appendix~\ref{app:exactlaw}. The blocks $M_{12}$ and $M_{22}$, the action of $M$ on the complement of $E$, are fixed by no condition, since the recursion never applies $M$ to $w_{T-1}$.
    
    The two blocks that no condition fixes are random: given the readouts, $M_{12}$ and $M_{22}$ have the same distribution as in an untrained network. Since $M_{11}$ and $s_{T-2}$ are built from $J$ itself, results on low-rank perturbations of random matrices, which assume a perturbation independent of the random part~\cite{Ahmadian2015,Mastrogiuseppe2018}, do not apply as they stand. Independence is recovered by fixing the readouts. Once the input weights are integrated out, the likelihood depends on $J$ and $V$ only through the backward covariance, so at fixed readouts the posterior of $J$ is its prior restricted by the conditions~\eqref{eq:app-MW}. These fix the columns of $M$ on $E$, the blocks $M_{11}$ and $M_{21}$, and nothing else. In an orthonormal basis the entries of $M$ are again independent Gaussian variables of variance $1/N$, and fixing some columns leaves the others unchanged. The blocks $M_{12}$ and $M_{22}$ thus keep their prior law, independent of $M_{11}$ and $s_{T-2}$, and $M_{22}$ is a random matrix of the untrained kind (a Ginibre matrix), whose eigenvalues fill the unit disc.
    
    This independence determines the outliers. At large $N$ the eigenvalues of $J/\sqrt N$ outside the unit disc converge to the learned eigenvalues outside it, whereas a learned eigenvalue inside the disc produces no eigenvalue of its own. To see this, we eliminate the components of an eigenvector outside $E$ (the Schur complement). For any $z$ that is not an eigenvalue of $M_{22}$, the characteristic polynomial factorizes as
    	\begin{equation}\label{eq:app-schur}
    		\begin{split}
    			\det(z\Id-M)={}&\det(z\Id-M_{22})\,\det\bigl[z\Id-M_{11}\\
    			&-M_{12}(z\Id-M_{22})^{-1}M_{21}\bigr].
    		\end{split}
    	\end{equation}
    The first factor vanishes only at the eigenvalues of $M_{22}$, which at large $N$ lie within the unit disc~\cite{Sommers1988} and form the bulk. Outside the disc the outliers of $M$ are therefore the zeros of the second factor: the eigenvalue condition of $M_{11}$, corrected by a term from the components of the eigenvector outside $E$. Since $M_{21}$ has the single entry $s_{T-2}$, this correction is $s_{T-2}\,M_{12}(z\Id-M_{22})^{-1}e_1$, placed in the last column, with $e_1$ the direction $q$, and it is small. For $|z|>1$, expanding $(z\Id-M_{22})^{-1}e_1$ in powers of $M_{22}/z$, each power adds a new direction, nearly orthogonal to the others and of unit norm, so that
    	\begin{equation}
    		\|(z\Id-M_{22})^{-1}e_1\|^2\to\frac1{|z|^2-1}.
    	\end{equation}
    The scalar products of this vector with the rows of $M_{12}$, independent Gaussian vectors of entries of variance $1/N$, are of order $N^{-1/2}$, and so is the correction. Inside the disc no such reduction holds: the eigenvalues of $M_{22}$ fill it densely, a learned eigenvalue $|\lambda_{\rm c}|<1$ produces no isolated eigenvalue of $J/\sqrt N$ but mixes with the bulk, and the learned mode is hidden, as for leaky integration at $g=0.9$. The estimate degrades near the edge of the disc, where $1/(|z|^2-1)$ diverges, and when $s_{T-2}$ is large; Appendix~\ref{app:finitespec} gives the spectra at finite $N$.

    \subsection{Spectra at finite $N$}\label{app:finitespec}
    The outliers of a finite network are not exactly at the learned eigenvalues, and this section shows how to predict them at the size of the simulated networks. The determinant condition~\eqref{eq:app-schur} holds at any $N$, but at finite $N$ neither of its two ingredients is sharp. First, the backward covariance fluctuates around the saddle point, and so do the blocks $M_{11}$ and $M_{21}$ that it fixes. Second, the correction from the random blocks $M_{12}$ and $M_{22}$ in the second factor of Eq.~\eqref{eq:app-schur} is of order $s_{T-2}\,N^{-1/2}/(|z|^2-1)^{1/2}$, with $s_{T-2}$ of Eq.~\eqref{eq:app-eta} the length of the new part of the last readout relative to $\tilde g$ times that of the one before. This correction is not small near the edge of the disc, nor when the readouts grow fast along the sequence. For linear networks both ingredients are known exactly at finite $N$, so the spectrum of the trained network can be predicted at the size of the simulated networks.
    
    The first ingredient is the distribution of the backward covariance. Given the training set,
        \begin{equation}\label{eq:app-Qpost}
            \mathcal P_N(Q\,|\,\mathcal D)\propto(\det Q)^{-\frac{T+1}2}\,e^{N\mathcal A(Q)-\frac12\Psi(Q)},
        \end{equation}
    which follows from Eqs.~\eqref{eq:app-ZQ} and~\eqref{eq:app-pNfinal}. Its maximum at large $N$ is the saddle point~\eqref{eq:summary}, and the prefactor and the spread of the distribution are the finite-$N$ corrections. The second ingredient is the law of the recurrent weights given the backward covariance, which Appendix~\ref{app:spectrum} gives: the readouts are fixed up to a rotation of the neuron space, the recurrent weights are fixed on $E$ and keep their prior law on its complement. A network of the posterior is therefore obtained in two steps. First, a backward covariance is drawn from Eq.~\eqref{eq:app-Qpost}. Second, the readouts are placed along a random orthonormal frame, $M$ is set on their span $E$ by Eq.~\eqref{eq:app-MW}, and its other entries are drawn from the prior. Given exact draws of the backward covariance, this samples the posterior of the recurrent weights exactly. We draw the backward covariance with a Metropolis-adjusted Langevin sampler in the coordinates $v$, $s_j$, $\eta_{ij}$ of Appendix~\ref{app:exactlaw}, in which the distribution~\eqref{eq:app-Qpost} is the product of independent prior factors for these numbers times $e^{-\Psi/2}$ (Appendix~\ref{app:num}).
    
    How much these corrections matter depends on the outlier. For an isolated outlier both are small, and the outliers of the networks drawn in this way fall on the learned eigenvalues $\lambda_{\rm c}$ within the size of the markers, for the single pulse at $N=200$ as for leaky integration. For a multiple pole they are not small. The four learned eigenvalues of delayed recall at its fourfold pole form a nearly defective block, and the eigenvalues of an $n\times n$ Jordan block perturbed by $\epsilon$ move by $\epsilon^{1/n}$~\cite{Moro1997}, here by its fourth root. The finite training set already splits the four learned eigenvalues at the saddle point, and the fluctuations of the backward covariance widen the split into a cluster of the size seen in the sampled networks. For the comparison with the sampled networks of Fig.~\ref{fig:tasks} we draw $80$ such networks and group their outliers, the eigenvalues beyond $1+2.1/\sqrt N$, by proximity (single linkage at distance $0.3$). A group whose points all lie within $0.1$ of their mean, or that has fewer than $8$ points, is an isolated outlier. It is drawn as a ring at its mean when it contains outliers of at least $20\%$ of the networks, and is not drawn otherwise. Every other group is drawn as the contour that encloses $80\%$ of its outliers.

    \subsection{Generalization error}\label{app:testerror}
    \label{app:splitting}At a given backward covariance the outputs of a network drawn from the posterior on a new sequence are Gaussian, so their error is the squared error of the mean prediction plus the posterior variance. For the single pulse the average over test pulses can be done exactly. It separates the error into the input directions that the training set spans and those it does not, and shows why, with few patterns, learning can raise the error of a posterior draw above the infinite-width limit (Fig.~\ref{fig:tasks}e).
    
    For a test sequence $\xi^0$, the covariance of the outputs at fixed $Q$, Eq.~\eqref{eq:app-SigmaQ}, extended to $\xi^0$ gives the covariance $K_{\star\star}$ of the test outputs and their covariance $K_\star$ with the training outputs. Conditioning the joint Gaussian distribution of the test outputs and the training targets on the targets gives the mean and covariance
        \begin{equation}\label{eq:lin-pred}
            \begin{gathered}
                \bar y^0=K_\star(K_Q+\beta^{-1}\Id)^{-1}y^\star,\\
                \mathcal C^0=K_{\star\star}-K_\star(K_Q+\beta^{-1}\Id)^{-1}K_\star^\top .
            \end{gathered}
        \end{equation}
    At fixed $Q$, the test error of a posterior draw, averaged over test sequences and time, is
        \begin{equation}\label{eq:lin-eps-def}
            \varepsilon_{\rm test}=\frac1T\,\E_{\xi^0}
            \big[\|\bar y^0-y^{\star0}\|^2+\tr\mathcal C^0\big],
        \end{equation}
    and that of the posterior mean is the first term alone. In the large-$N$ theory $Q$ is the saddle point. In the infinite-width limit $Q$ is the backward covariance of the random network, which by Eq.~\eqref{eq:K0} is
        \begin{equation}\label{eq:app-K0binom}
            (Q_0)_{kk'}=\sum_{m=0}^{\min(k,k')}\binom km\binom{k'}m a^{k+k'-2m}\tilde g^{\,2m}.
        \end{equation}
    For a single pulse the kernel factorizes into a sample part and a temporal part, and a rotation of the samples decouples them. Only the first input is nonzero, $\xi^\mu\equiv\xi^\mu(1)$. Writing $\mathbf X=[\xi^1,\dots,\xi^P]$ for the $N_0\times P$ matrix of the pulses, the kernel is
        \begin{equation}\label{eq:lin-pulse}
            (K_Q)_{(\mu t),(\nu t')}=G^{\mu\nu}Q_{t-1,t'-1}, \qquad G=\mathbf X^\top\mathbf X .
        \end{equation}
    Let $\upsilon_i^2$ and $o_i$ be the eigenvalues and orthonormal eigenvectors of the $P\times P$ Gram matrix $G$, with one entry of $o_i$ per sample, and let $r=\min(P,N_0)$ be the number of nonzero $\upsilon_i$. In this basis $K_Q+\beta^{-1}\Id$ is block diagonal, with $T\times T$ blocks $\mathcal K_i=\upsilon_i^2Q+\beta^{-1}\Id$, and with the rotated targets $\tilde y_i=\sum_\mu o_i^\mu y^{\star\mu}$ the energy is a sum over independent directions,
        \begin{equation}\label{eq:fdpsi}
            \Psi(Q)=\sum_i\big[\tilde y_i^\top \mathcal K_i^{-1}\tilde y_i+\log\det \mathcal K_i\big].
        \end{equation}
    The rotated targets all lie along the impulse response of the teacher. The $\upsilon_i$ are the singular values of the pulses,
        \begin{equation}\label{eq:app-svd}
            \mathbf X=\sum_{i:\,\upsilon_i>0}\upsilon_i\,\ell_i\,o_i^\top ,
        \end{equation}
    with $\ell_i$ the left singular vectors, unit vectors in the input space, which we complete to an orthonormal basis $\ell_1,\dots,\ell_{N_0}$, with $\upsilon_i=0$ for $i>r$. The targets of the pulse are $y^{\star\mu}=(u_\star\cdot\xi^\mu)\,c$, with $c=(c_0,\dots,c_{T-1})^\top$, so that $\tilde y_i=(o_i^\top\mathbf X^\top u_\star)\,c$ and
        \begin{equation}
            \tilde y_i=\upsilon_i\vartheta_i\,c,\qquad \vartheta_i=\ell_i\cdot u_\star .
        \end{equation}
    The strength of the target in direction $i$ is set by how much the training set spans the input direction $\ell_i$, through $\upsilon_i$, and by how much the teacher points along it, through $\vartheta_i$.
    
    The test pulse decouples in the same basis. Its covariance with the training outputs has temporal blocks $(\xi^0\cdot\xi^\nu)Q$, and $K_{\star\star}=\|\xi^0\|^2Q$. After the rotation the blocks of $K_\star$ become $\upsilon_i\hat\xi^0_iQ$, where $\hat\xi^0_j=\ell_j\cdot\xi^0$ are the components of the test pulse along the singular directions, uncorrelated with variance $1/N_0$ for $\E[\xi^0\xi^{0\top}]=\Id/N_0$. Hence
        \begin{align}
            \bar y^0&=\sum_{i:\,\upsilon_i>0}\upsilon_i^2\,\vartheta_i\,\hat\xi^0_i\;Q\mathcal K_i^{-1}c,\\
            \mathcal C^0&=\|\xi^0\|^2Q-\sum_{i:\,\upsilon_i>0}\upsilon_i^2\,(\hat\xi^0_i)^2\,Q\mathcal K_i^{-1}Q,
        \end{align}
    while the target is $y^{\star0}=\sum_{j=1}^{N_0}\vartheta_j\hat\xi^0_j\,c$. Since $\upsilon_i^2Q=\mathcal K_i-\beta^{-1}\Id$, the identity $\upsilon_i^2Q\mathcal K_i^{-1}=\Id-\beta^{-1}\mathcal K_i^{-1}$ gives the error of the mean,
        \begin{equation}
            \begin{split}
                \bar y^0-y^{\star0}={}&-\frac1\beta\sum_{i:\,\upsilon_i>0}\vartheta_i\,\hat\xi^0_i\,\mathcal K_i^{-1}c\\
                &-\sum_{j:\,\upsilon_j=0}\vartheta_j\,\hat\xi^0_j\,c ,
            \end{split}
        \end{equation}
    and the same identity gives $\tr(\upsilon_i^2Q\mathcal K_i^{-1}Q)=\tr Q-\beta^{-1}\tr(Q\mathcal K_i^{-1})$ in the covariance. Averaging over the test pulse, with $\sum_j\vartheta_j^2=\|u_\star\|^2$,
        \begin{equation}\label{eq:lin-eps}
            \begin{split}
                \varepsilon_{\rm test}=\frac1{TN_0}\Big\{&\sum_{i:\,\upsilon_i>0}\Big[\frac{\vartheta_i^2}{\beta^2}\,c^\top \mathcal K_i^{-2}c+\frac1\beta\tr\big(Q\mathcal K_i^{-1}\big)\Big]\\
                &+(N_0-r)\tr Q\\
                &+|c|^2\Big(\|u_\star\|^2-\sum_{i:\,\upsilon_i>0}\vartheta_i^2\Big)\Big\}.
            \end{split}
        \end{equation}
    The posterior mean errs by the same expression without the variance terms $\beta^{-1}\tr(Q\mathcal K_i^{-1})$ and $(N_0-r)\tr Q$,
        \begin{equation}\label{eq:lin-eps-mean}
            \begin{split}
                \varepsilon_{\rm mean}=\frac1{TN_0}\Big\{&\sum_{i:\,\upsilon_i>0}\frac{\vartheta_i^2}{\beta^2}\,c^\top \mathcal K_i^{-2}c\\
                &+|c|^2\Big(\|u_\star\|^2-\sum_{i:\,\upsilon_i>0}\vartheta_i^2\Big)\Big\}.
            \end{split}
        \end{equation}
    The three lines of Eq.~\eqref{eq:lin-eps} separate the input directions that the training set spans from those it does not. The sum is the squared bias and posterior variance at fixed backward covariance in the spanned directions. The last two terms are the error in the directions the training set does not span, which vanish for $\alpha\ge1$, when $r=N_0$. Of these, the squared bias $|c|^2(\|u_\star\|^2-\sum_i\vartheta_i^2)$, with $\|u_\star\|^2=N_0$ for a normalized teacher, does not depend on $Q$, whereas the variance $(N_0-r)\tr Q$ grows with the backward covariance. When learning enlarges the trace of the backward covariance, as at small $\alpha$, this larger variance can outweigh the gain in the spanned directions, so that a posterior draw of the trained network errs more than the infinite-width limit. The posterior mean, Eq.~\eqref{eq:lin-eps-mean}, has no such variance term. It is nevertheless not guaranteed to err less than the infinite-width limit, since the saddle point maximizes the evidence and not the accuracy of the posterior mean.   
    
    \subsection{The threshold of the single pulse}\label{app:threshold}
    For the single pulse the learned eigenvalues can be followed to large $N$ explicitly, which gives the threshold $\alpha_c$ of Fig.~\ref{fig:threshold} and its limits at high and low temperature. Throughout this section $N_0=N$, as in the simulations. The threshold $\alpha_c$ is the value of $\alpha$ at which the largest $|\lambda_{\rm c}|$, evaluated at the maximum of $\mathcal A(Q)-\frac1{2N}\Psi(Q)$, first reaches one. Maximizations started from $Q_0$ and from random backward covariances reached the same maximum at every point of the large-$N$ curves of Fig.~\ref{fig:threshold}, and the maximizations on given training sets start from $Q_0$. Nothing singular happens at the threshold. The saddle point stays regular, so the backward covariance, the norm of the learned recurrent weights, the generalization error and $\lambda_{\rm c}$ itself vary smoothly with $\alpha$. The eigenvalue reaches the edge of the disc with nonzero slope, and $|\lambda_{\rm c}|-1\propto\alpha-\alpha_c$ on both sides.
    
    The large-$N$ curves of Fig.~\ref{fig:threshold}a,c replace the training set by its statistics. This is possible because, for the single pulse, the energy is a sum over independent directions of the inputs. In the eigenbasis of the Gram matrix of the pulses, whose eigenvalues $\upsilon_i^2$ are the squared singular values of the pulses, the energy~\eqref{eq:fdpsi} is a sum over $P$ decoupled directions (Appendix~\ref{app:testerror}). In direction $i$ the target is the impulse response $c$ of the teacher with strength $\upsilon_i\vartheta_i$, where $\vartheta_i$ is the projection of the teacher on the $i$-th singular direction of the pulses. For $P>N_0$ the $P-N_0$ directions with $\upsilon_i=0$ carry no target, and we set $\vartheta_i=0$ on them. The energy therefore depends on the training set only through the joint empirical distribution of the $\upsilon_i^2$ and $\vartheta_i$,
    	\begin{equation}\label{eq:app-rhoP}
    		\rho_P(\upsilon^2,\vartheta)=\frac1P\sum_{i=1}^P\delta(\upsilon^2-\upsilon_i^2)\,\delta(\vartheta-\vartheta_i), 
    	\end{equation}
    and reads, exactly for any training set,
    	\begin{equation}\label{eq:app-psi-emp}
    		\begin{split}
    			\frac{\Psi(Q)}{2N}=\frac{\alpha}2\int&\mathrm d\upsilon^2\,\mathrm d\vartheta\;\rho_P(\upsilon^2,\vartheta)\\
    			&\times\big[\upsilon^2\vartheta^2\,c^\top\mathcal K^{-1}c+\log\det\mathcal K\big],
    		\end{split}
    	\end{equation}
    with $\mathcal K=\upsilon^2Q+\beta^{-1}\Id$. The directions with $\upsilon_i=0$ contribute the constant $-T\log\beta$.
    
    Two properties of isotropic inputs make the large-$N$ limit explicit. First, the empirical distribution of the $\upsilon_i^2$ converges to the Marchenko--Pastur law of ratio $\alpha$,
    	\begin{equation}\label{eq:app-MP}
    		\begin{split}
    			\rho_\alpha(\upsilon^2)={}&\Big(1-\frac1\alpha\Big)_{\!+}\delta(\upsilon^2)\\
    			&+\frac{\sqrt{(\upsilon_+^2-\upsilon^2)(\upsilon^2-\upsilon_-^2)}}{2\pi\alpha\,\upsilon^2},
    		\end{split}
    	\end{equation}
    on $\upsilon_\pm^2=(1\pm\sqrt\alpha)^2$, whose atom at zero counts, for $\alpha>1$, the $P-N_0$ linear dependences among the pulses. Second, since the distribution of the pulses is invariant under rotations of the input space, the singular directions are uniformly distributed and independent of the $\upsilon_i$. For $\|u_\star\|^2=N_0$ the $\vartheta_i$ then become independent standard Gaussian variables, independent of the $\upsilon_i$, and with $\langle\vartheta^2\rangle=1$,
    	\begin{equation}\label{eq:app-psi-MP}
    		\begin{split}
    			\frac{\Psi(Q)}{2N}\to\frac{\alpha}2\int&\mathrm d\upsilon^2\,\rho_\alpha(\upsilon^2)\\
    			&\times\big[\upsilon^2c^\top\mathcal K^{-1}c+\log\det\mathcal K\big].
    		\end{split}
    	\end{equation}
    On a given training set, $\Psi/N$ deviates from this limit mainly through the fluctuations of the $\vartheta_i^2$, of relative order $P^{-1/2}$. They set the spread of $\alpha_c$ between training sets, which decreases as $N^{-1/2}$ (Fig.~\ref{fig:threshold}a).
    
    At high temperature the threshold depends on the data only through the product $\kappa=\alpha\beta$, so that $\alpha_c\propto1/\beta$. The reason is that beyond $P=N_0$ more patterns add no new informative direction, since the atom absorbs every extra sequence, but strengthen each of the $N_0$ existing ones, $\upsilon^2\simeq\alpha$, so that $\alpha$ multiplies $\beta$. To see this, take $\beta\to0$ at fixed $\kappa$, so that $\alpha$ is large. The continuous part of $\rho_\alpha$ then has weight $1/\alpha$ and lies within $\upsilon^2/\alpha\in[(1-\alpha^{-1/2})^2,(1+\alpha^{-1/2})^2]$: the $N_0$ nonzero eigenvalues cluster at $\upsilon^2=\alpha$, where $\mathcal K=\beta^{-1}(\Id+\kappa Q)$. The atom gives a constant, the prefactor $\alpha$ cancels the weight $1/\alpha$, and
    	\begin{equation}\label{eq:app-psi-highT}
    		\frac{\Psi(Q)}{2N}\to\frac12\Big[\kappa\,c^\top(\Id+\kappa Q)^{-1}c+\log\det(\Id+\kappa Q)\Big].
    	\end{equation}
    Since $\mathcal A(Q)$ does not involve the data, the maximum, the matrix $C$ and the threshold depend on $\alpha$ and $\beta$ only through $\kappa$. The threshold is reached at a fixed $\kappa_c$, and $\alpha_c=\kappa_c/\beta$. The limit is exact when $\alpha_c\gg1$, that is, at high temperature, and it already describes the threshold at moderate $\alpha_c$ (Fig.~\ref{fig:threshold}c).
    
    At low temperature the threshold saturates, because the temperature drops out of the energy and $\alpha$ only counts exact constraints. For $\beta\to\infty$ at $\alpha<1$ there is no atom, and on the branch where $Q$ stays nonsingular, $\upsilon^2c^\top\mathcal K^{-1}c\to c^\top Q^{-1}c$ and $\log\det\mathcal K\to\log\det Q$ up to a constant, so that
    	\begin{equation}\label{eq:app-psi-lowT}
    		\frac{\Psi(Q)}{2N}\to\frac{\alpha}2\Big[c^\top Q^{-1}c+\log\det Q\Big].
    	\end{equation}
    The threshold then saturates at a finite value as the temperature goes to zero. The limit is not uniform as $\alpha\to1$, where the lower edge $\upsilon_-^2$ of the spectrum reaches zero.

    \subsection{Tasks}\label{app:tasks}
    The teachers of Sec.~\ref{sec:tasks} are linear time-invariant filters, $y^{\star\mu}(t)=\sum_{s\le t}c_{t-s}\,u_\star\cdot\xi^\mu(s)$, Eq.~\eqref{eq:teacher}, applied to the projection of the inputs on the direction $u_\star$ (Table~\ref{tab:tasks}). We mark their poles in the spectra because a network that reproduces a teacher must have an eigenvalue at each of its poles. Each pole $z_j$ of the transfer function $\sum_kc_kz^{-k-1}$ of the teacher contributes a mode $z_j^k$ to the impulse response, and a pole of multiplicity $m_j$ also the modes $\binom kn z_j^{k-n}$, $n<m_j$. The impulse response of the network, $V^\top A^kUu_\star/\sqrt N$, has the transfer function
        \begin{equation}
            \frac{1}{\sqrt N}\,V^\top(z\Id-A)^{-1}Uu_\star ,
        \end{equation}
    whose poles are eigenvalues of $A$ with weight on both the input and the readout. A network whose transfer function equals that of the teacher therefore has, at each teacher pole, an eigenvalue $\lambda_A=z_j$ of $A$, that is, an eigenvalue $\lambda_J=(z_j-a)/\tilde g$ of $J/\sqrt N$. A multiple pole, as for delayed recall, appears in a network as a cluster of nearly coincident eigenvalues.
    
    The inputs are isotropic, and $\sqrt{N_0}\,\xi^\mu(t)$ are standard Gaussian vectors, independent across samples and times. The teacher of Fig.~\ref{fig:selfcons} is defined in physical time, $c_k=1.5\,e^{-k\Delta t/2}\sin(2k\Delta t)$, with inputs at every step. The tasks with nonlinear units and sequential MNIST are described in Appendix~\ref{app:nlexp}.
    
    The theory is the maximum of $\mathcal A(Q)-\frac1{2N}\Psi(Q)$ on each training set, Eq.~\eqref{eq:summary}. The energy $\Psi$ is evaluated exactly, in the eigenbasis of the Gram matrix for the single pulse, Eq.~\eqref{eq:fdpsi}, and in the space of the input weights for inputs at every step (Appendix~\ref{app:num}). The infinite-width limit uses the backward covariance $Q_0$ of the random network, with outputs given by the Gaussian process with the kernel $K_{Q_0}$ conditioned on the training data (Appendix~\ref{app:testerror}). The eigenvalues of the theory are those of networks drawn from the finite-$N$ law of the backward covariance (Appendix~\ref{app:finitespec}), and for isolated outliers they agree with the eigenvalues of the matrix~\eqref{eq:lin-restr}.
    
    In Fig.~\ref{fig:tasks} the theory of the single pulse uses $24$ training sets and the simulations $3$ of them, with independent training sets and chains at every $\alpha$, and the other tasks use two training sets, each with four chains. The spectrum of the single pulse uses a separate training set at $\alpha=2$, the same as in Fig.~\ref{fig:threshold}b, and $80$ networks drawn from the finite-$N$ law of the backward covariance. Eigenvalues beyond $1+2.1/\sqrt N$, a display cut for the edge of the bulk at finite $N$, are drawn larger. The sampler, its chains and their starting points are described in Appendix~\ref{app:num}.
    
    \begin{table*}[t]
    \caption{Tasks of Sec.~\ref{sec:tasks} and Fig.~\ref{fig:tasks}. The teacher pole is given as $z$ and as the corresponding eigenvalue $\lambda_J=(z-a)/\tilde g$ of $J/\sqrt N$, with $a=1-\Delta t$ and $\tilde g=\Delta t\,g$. In Fig.~\ref{fig:tasks} all tasks of the table have $N=N_0=200$, leak $a=0.5$, i.e.\ $\Delta t=0.5$, and $\beta=500$. The teacher of delayed recall is defined per step and that of leaky integration in physical time.}\label{tab:tasks}
    \begin{ruledtabular}
    \begin{tabular}{llccccc}
    Task & Filter $c_k$ & Inputs & $T$ & $g$ & Pole $z$ & $\lambda_J$\\
    \hline
    Single pulse & $0.85^k\cos(\pi k/2)$ & $t=1$ only & $4$ & $0.9$ & $\pm0.85i$ & $-1.11\pm1.89i$\\
    Delayed recall & $\delta_{k3}$ & every step & $8$ & $0.5$ & $0$ (fourfold) & $-2$\\
    Leaky integration & $e^{-0.4k\Delta t}$ & every step & $8$ & $0.4$, $0.9$ & $e^{-0.2}$ & $1.59$, $0.71$\\
    \end{tabular}
    \end{ruledtabular}
    \end{table*}
    
    The threshold of Fig.~\ref{fig:threshold} is computed on nested training sets. In Fig.~\ref{fig:threshold}a each $N$ has ten nested sequences of sets, drawn independently at each $N$, along which $\alpha$ increases in steps of $1/200$. The path of Fig.~\ref{fig:threshold}b is the mean and standard deviation of the outliers beyond $1+2.1/\sqrt N$ of $80$ networks drawn from the finite-$N$ law of the backward covariance, shown at the values of $\alpha$ where at least half of the networks have an outlier. It uses one teacher, with a training set and a sampler seed drawn anew at each $\alpha$. The sampled networks shown with it are the $200$ networks of the single-pulse spectrum of Fig.~\ref{fig:tasks}a. Figure~\ref{fig:threshold}c uses six nested sequences of sets at $N=400$, on a logarithmic grid of $30$ values of $\alpha$ between $0.4$ and $2.5$ times the large-$N$ threshold, and the value of $\alpha$ at which $|\lambda_{\rm c}|$ reaches $1$ is interpolated linearly between them.
    
\section{Connection to control theory and previous theories of learning in Bayesian RNNs and feedforward networks}\label{app:framework}
Here we derive the statements of Sec.~\ref{sec:duality} and the identity of the mean response fields and costates of Sec.~\ref{sec:theory}. We use the notation of Appendix~\ref{app:msrj}. Vectors indexed by a sample and a time $(\mu,t)$ have $PT$ components. On such vectors the shift $\mathsf S$, $(\mathsf Sx)_{(\mu,t)}=x_{(\mu,t-1)}$ with $x_{(\mu,0)}\equiv0$, and the difference operator $\mathsf D$, $(\mathsf Dx)_{(\mu,t)}=x_{(\mu,t)}-a\,x_{(\mu,t-1)}$, are block diagonal. They act in forward time on each sequence separately, and $\det \mathsf D=1$. They are the forward counterparts of the $T\times T$ operators $S$ and $D$ of Appendix~\ref{app:law}, which act on backward lags.

\subsection{Mean-field theory of the activities}\label{app:clark}
\label{app:mup}Here we connect the linear case of the approaches of Clark \emph{et al.}~\cite{Clark2026} and Bauer \emph{et al.}~\cite{Bauer2026} to the back-propagated readouts. We first compare with the notation of Ref.~\cite{Clark2026} and then give the relation to Ref.~\cite{Bauer2026}. Both use the mean-field scaling of the readout, or maximal-update ($\mu$P) parametrization~\cite{YangHu2021}, with a fixed number $P$ of training sequences. The readout is reduced by a factor $1/\sqrt N$ compared to the standard scaling, and the precision of the loss grows with $N$ to compensate, so that the data still compete with the prior. With the readout $y^\mu(t)=\varsigma\,V\cdot h^\mu(t)$ and inverse temperature $\beta'$, only the energy changes: the response fields carry $\varsigma$ in place of $1/\sqrt N$, and the $\hat\epsilon$-integral of Appendix~\ref{app:psi} has the matrix $N\varsigma^2K_Q+\beta'^{-1}\Id$ in place of $K_Q+\beta^{-1}\Id$, while the distribution of the backward covariance does not involve $\varsigma$. Their choice is $\varsigma=1/(N\gamma)$ and the Gibbs weight $e^{-\beta_\gamma E}$, with an inverse temperature $\beta_\gamma$ distinct from the precision $\beta$ of the standard scaling, and
\begin{equation}
E=\frac{N\gamma^2}{2TP}\sum_{\mu=1}^P\sum_{t=1}^T\big(y^\mu(t)-y^{\star\mu}(t)\big)^2+\frac1{2\beta_\gamma}\|J,U,V\|^2, \label{eq:C1_E}
\end{equation}
that is, $\beta'=\beta_\gamma N\gamma^2/(TP)$. Their normalization also counts the initial time step, with $T+1$ in place of $T$, which only rescales $\ell$. With $\ell=TP/\beta_\gamma$ the matrix of the $\hat\epsilon$-integral becomes $(K_Q+\ell\Id)/(N\gamma^2)$.

We take the network of Eq.~\eqref{eq:euler} with linear units and this readout, at fixed $P$, $T$ and $\gamma$, and $N\to\infty$. The partition function is the prior average of the likelihood, and it can be written exactly by integrating out the weights in two different orders. Integrating out $U$ first leaves a function of the kernel $K_Q$ averaged over the distribution of $Q$, the backward theory. Integrating out $V$ first leaves the same function of the correlations $C$ of the activities averaged over the distribution of $C$, the dynamical mean-field theory, which follows the correlations of the activities forward in time.

In the backward order, $Z\propto\int dQ\,d\hat Q\,e^{N\mathcal S_\gamma}$, up to constants and terms of order $PT$ in the exponent, with
\begin{equation}\label{eq:fw-Smup}
\begin{split}
&\mathcal S_\gamma(Q,\hat Q)=\frac12\tr\hat QQ-\frac12\log\det\big(\Id+\Sigma_0(Q)\hat Q\big)\\
&\quad-\frac{\gamma^2}2\,y^{\star\top}\big(K_Q+\ell\Id\big)^{-1}y^\star .
\end{split}
\end{equation}
At finite $P$ this action does not depend on $N$, and its order parameters and the entropy of the backward covariance are those of the standard scaling.

In the forward order, the order parameters are the $PT\times PT$ correlations $C$ of the activities and their conjugate $\hat C$. For linear units these are the correlations of the activations in Ref.~\cite{Clark2026}. With the input Gram matrix $\mathcal G$, a free neuron, driven by its inputs and by the recurrent input of the other neurons, has the covariance $\Sigma_{\rm f}(C)$,
\begin{equation}\label{eq:fw-M}
\begin{gathered}
C_{(\mu t),(\nu t')}=\frac1Nh^\mu(t)\cdot h^\nu(t'),\qquad \mathcal G_{(\mu t),(\nu t')}=G^{\mu\nu}(t,t'),\\
\Sigma_{\rm f}(C)=\mathsf D^{-1}\big(\mathcal G+\tilde g^{\,2}\mathsf SC\mathsf S^\top\big)\mathsf D^{-\top}.
\end{gathered}
\end{equation}
Their factors $\Delta t$ (their Eqs.~SI.7--SI.14) are absorbed into $\tilde g$, $\xi^\mu(t)$ and $\hat C$, their initial activity is set to zero, and our $h(t)$ corresponds to their activity one step later. Their theory retains the activities on all training sequences, averages over the weights and introduces their empirical correlations $C$ as order parameters (their Eqs.~SI.7--SI.14, for several sequences Sec.~SI.2.1). For linear units this gives $Z\propto\int dC\,d\hat C\,e^{N\mathcal S_{\rm f}(C,\hat C)}$, up to constants and terms of order $PT$ in the exponent, with
\begin{equation}\label{eq:fw-clark}
\begin{split}
&\mathcal S_{\rm f}(C,\hat C)=-\frac12\tr\hat CC-\frac12\log\det\big(\Id-\Sigma_{\rm f}(C)\hat C\big)\\
&\quad-\frac{\gamma^2}2\,y^{\star\top}(C+\ell\Id)^{-1}y^\star
\end{split}
\end{equation}
(their action is $-\mathcal S_{\rm f}$). The first two terms are the exponent of the prior distribution of $C$, and the third is the energy obtained by integrating out $V$. With $r_C=(C+\ell\Id)^{-1}y^\star$, stationarity gives
\begin{equation}\label{eq:fw-C}
C=\big(\Sigma_{\rm f}(C)^{-1}-\hat C\big)^{-1},
\end{equation}
\begin{equation}\label{eq:fw-Chat}
\begin{split}
\hat C={}&\gamma^2r_Cr_C^\top+\tilde g^{\,2}\mathsf S^\top \mathsf D^{-\top}\hat C(\Id-\Sigma_{\rm f}\hat C)^{-1}\mathsf D^{-1}\mathsf S.
\end{split}
\end{equation}
The second term arises because $\Sigma_{\rm f}$ depends on $C$.

Both orders are evaluated by the saddle-point method at large $N$ and fixed $P$ and $T$, so that, where both extrema are unique and regular and $\Sigma_{\rm f}$ is invertible, which requires linearly independent inputs at the first step,
\begin{equation}\label{eq:fw-Lambda}
\frac1N\log Z\simeq\mathrm{extr}_{Q,\hat Q}\mathcal S_\gamma=\mathrm{extr}_{C,\hat C}\mathcal S_{\rm f}
\end{equation}
to leading order, for all targets and all such inputs. The backward order needs no condition on the inputs. For linear units, the forward saddle point therefore follows from the backward one. Let $(Q,\hat Q)$ be the backward saddle point, $r=(K_Q+\ell\Id)^{-1}y^\star$, proportional to the mean output errors, and $\mathcal E$ the $PT\times T$ matrix of shifted errors, $\mathcal E_{(\mu t),k}=r_{(\mu,t+k)}$ (zero for $t+k>T$).

Being equal as functions of the targets and of the input Gram matrix, the two free energies have equal derivatives. At a stationary point only the explicit dependence contributes, so these derivatives are evaluated at the saddle points. The derivative in $y^\star$ gives $r_C=r$. The input Gram matrix enters the backward action through $K_Q$ and the forward one through $\Sigma_{\rm f}$, and the derivative in $\mathcal G$, substituted in Eq.~\eqref{eq:fw-Chat}, gives
\begin{equation}\label{eq:fw-Chatq}
\hat C=\gamma^2\big[rr^\top+\tilde g^{\,2}\mathsf S^\top\mathcal EQ\mathcal E^\top \mathsf S\big].
\end{equation}
Equation~\eqref{eq:fw-C}, together with $r_C=r$, then determines $C$. The forward conjugate is thus an explicit function of the $T\times T$ backward saddle point. The same shifted errors, contracted with the inputs instead of the backward covariance, give the task term of the backward theory, $-\gamma^2\mathcal E^\top\mathcal G\mathcal E$. The entries of $\mathcal EQ\mathcal E^\top$ are scalar products of the mean output errors propagated back through the readouts,
\begin{equation}
\begin{gathered}
(\mathcal EQ\mathcal E^\top)_{(\mu t),(\nu t')}=e^\mu(t)\cdot e^\nu(t'),\\
e^\mu(t)=\frac1{\sqrt N}\sum_{k=0}^{T-t}r_{\mu,t+k}\,w_k,
\end{gathered}
\end{equation}
and since $\bar y-y^\star=-\ell r$, with $\bar y$ the posterior mean of the outputs, $-\gamma\sqrt N\,e^\mu(t)$ is the costate~\eqref{eq:costate-main} associated with $\beta_\gamma E$ in Eq.~\eqref{eq:C1_E}, evaluated on the errors of the posterior mean. The forward conjugate in this sense carries the back-propagated errors.

The same relation holds for the adaptive kernel theory for discrete-time RNNs in $\mu$P of Bauer \emph{et al.}~\cite{Bauer2026}, which for linear units is the forward description above without leak term, $a=0$. The conjugate kernel of their Eq.~(29) is, up to their normalization of the weight scales, $\tilde C=\hat C/2$, and its two parts $\tilde C_y$ and $\tilde C_h$ are the two terms of Eq.~\eqref{eq:fw-Chatq}.

\subsection{Response fields and costates}\label{app:costate}
Integrating out the activities in Appendix~\ref{app:fourier} imposed on the response fields the backward recursion~\eqref{eq:app-hrec}, driven by the conjugate variables. The same backward recursion governs the errors propagated back in gradient-based training, with the conjugate variables replaced by the output errors. To minimize the cost~\eqref{eq:cost} under the constraint of the dynamics, one introduces Lagrange multipliers $p^\mu(t)\in\mathbb R^N$, the costates, and the Lagrangian
\begin{equation}
\mathcal L=\sum_{\mu,t}\Big\{\frac\beta2\epsilon^\mu(t)^2-p^\mu(t)\cdot\big[h^\mu(t)-Ah^\mu(t-1)-U\xi^\mu(t)\big]\Big\},
\end{equation}
with the output errors $\epsilon^\mu(t)=y^\mu(t)-y^{\star\mu}(t)$. Its stationarity in $h^\mu(t)$ gives $p^\mu(t)=A^\top p^\mu(t+1)+\beta \epsilon^\mu(t)V/\sqrt N$, with $p^\mu(T+1)\equiv0$, which is Eq.~\eqref{eq:app-hrec} with $\hat\epsilon_{\mu t}$ replaced by $\beta \epsilon^\mu(t)$. Its solution,
\begin{equation}\label{eq:costate}
p^\mu(t)=\frac\beta{\sqrt N}\sum_{k=0}^{T-t}w_k\,\epsilon^\mu(t+k),
\end{equation}
is the gradient of the training error with respect to $h^\mu(t)$, through all the later outputs that this activity affects.

At fixed weights $\theta$, Eq.~\eqref{eq:app-Zomega} writes the likelihood~\eqref{eq:lik} as
\begin{equation}\label{eq:app-likfourier}
\mathcal P(\mathcal D|\theta)=\int\frac{d^{PT}\hat\epsilon}{(2\pi)^{PT}}\,e^{-i\hat\epsilon^\top\epsilon(\theta)-\frac1{2\beta}\hat\epsilon^\top\hat\epsilon},
\end{equation}
where the errors $\epsilon(\theta)=y(\theta)-y^\star$ are fixed by the weights and the only integration variable is $\hat\epsilon$. Divided by the likelihood, the integrand is a normalized complex measure for $\hat\epsilon$, and we denote the average over this measure, at fixed $\theta$, by
\begin{equation}\label{eq:omega-avg}
\langle f\rangle_{\hat\epsilon}=\frac1{\mathcal P(\mathcal D|\theta)}\int\frac{d^{PT}\hat\epsilon}{(2\pi)^{PT}}\,f\,e^{-i\hat\epsilon^\top\epsilon(\theta)-\frac1{2\beta}\hat\epsilon^\top\hat\epsilon},
\end{equation}
where $f$ can depend on $\hat\epsilon$ and on the weights. The targets enter only through the errors, so each derivative with respect to the targets inserts a factor $i\hat\epsilon$ in the integral, and $\log\mathcal P(\mathcal D|\theta)$ generates the cumulants of $i\hat\epsilon$. Differentiating the Gaussian likelihood, $\partial\log\mathcal P(\mathcal D|\theta)/\partial y^\star=\beta\epsilon$ and $\partial^2\log\mathcal P(\mathcal D|\theta)/\partial y^\star\partial y^{\star\top}=-\beta\Id$, so that the mean and covariance of $i\hat\epsilon$ are
\begin{equation}\label{eq:app-omega-err}
\langle i\hat\epsilon\rangle_{\hat\epsilon}=\beta\epsilon,\qquad\langle(i\hat\epsilon)(i\hat\epsilon)^\top\rangle_{\hat\epsilon}-\langle i\hat\epsilon\rangle_{\hat\epsilon}\langle i\hat\epsilon\rangle_{\hat\epsilon}^\top=-\beta\Id,
\end{equation}
with $\epsilon=\epsilon(\theta)$ the errors of the network: the conjugate variables, multiplied by $i$, have the mean $\beta\epsilon$. The path integral averages over $\hat\epsilon$ with this measure and over the weights with the prior, weighted by the likelihood. With $Z=\E_{\rm prior}\,\mathcal P(\mathcal D|\theta)$, the average of $f$ is
\begin{equation}\label{eq:full-avg}
\langle f\rangle=\frac{\E_{\rm prior}\big[\mathcal P(\mathcal D|\theta)\,\langle f\rangle_{\hat\epsilon}\big]}{Z}=\big\langle\langle f\rangle_{\hat\epsilon}\big\rangle_{\rm post},
\end{equation}
where $\langle\cdot\rangle_{\rm post}$ is the average over the posterior~\eqref{eq:posterior}. For $f=i\hat\epsilon$, $\langle i\hat\epsilon\rangle=\beta\langle\epsilon\rangle_{\rm post}=\partial\log Z/\partial y^\star$.

The response fields~\eqref{eq:adjoint} are linear in $\hat\epsilon$, with coefficients $w_k$ that depend only on the weights. By Eq.~\eqref{eq:app-omega-err}, the average response field of each network, multiplied by $i$, is its costate~\eqref{eq:costate},
\begin{equation}\label{eq:meanadjoint}
i\langle\hat h^\mu(t)\rangle_{\hat\epsilon}=p^\mu(t).
\end{equation}
This identity holds at fixed weights, for every network and not only on average. Averaging it over the posterior gives $i\langle\hat h^\mu(t)\rangle=\langle p^\mu(t)\rangle_{\rm post}$, but for linear units, and for odd units, both sides of this average vanish, since the prior and the likelihood are invariant under $(U,V)\to(-U,-V)$, which leaves the outputs and the errors unchanged and reverses the readouts $w_k$ and the costates. The posterior averages of the correspondence are therefore carried by the second moments, which do not vanish.
Since $\hat h^\mu(t)\cdot\hat h^\nu(t')=\sum_{k,k'}\hat\epsilon_{\mu,t+k}\,\hat\epsilon_{\nu,t'+k'}Q_{kk'}$, the mean and covariance in Eq.~\eqref{eq:app-omega-err}, through $\langle(i\hat\epsilon)(i\hat\epsilon)^\top\rangle_{\hat\epsilon}=\beta^2\epsilon\epsilon^\top-\beta\Id$, give the second moments of the response fields. Besides the product of the costates, they contain a term from the covariance $-\beta\Id$, which pairs the same pattern and the same output time. It is the observation noise, propagated back through the same readouts as the errors. At fixed weights
\begin{equation}
\begin{aligned}
&\langle i\hat h^\mu(t)\cdot i\hat h^\nu(t')\rangle_{\hat\epsilon}=p^\mu(t)\cdot p^\nu(t')\\
&\qquad-\beta\,\delta_{\mu\nu}\!\!\sum_{k=\max(0,t'-t)}^{T-t}\!\!Q_{k,k+t-t'},
\end{aligned}
\end{equation}
and averaging over the posterior,
\begin{equation}\label{eq:app-hh}
\begin{aligned}
&\langle i\hat h^\mu(t)\cdot i\hat h^\nu(t')\rangle=\langle p^\mu(t)\cdot p^\nu(t')\rangle_{\rm post}\\
&\qquad-\beta\,\delta_{\mu\nu}\!\!\sum_{k=\max(0,t'-t)}^{T-t}\!\!\langle Q_{k,k+t-t'}\rangle_{\rm post},
\end{aligned}
\end{equation}
where the noise pairs $k$ with $k'=k+t-t'$, over the lags for which both outputs exist. The response fields are integrated along real axes with a complex weight, but their average, multiplied by $i$, is the posterior average of a real back-propagated error, and their second moments are those of the back-propagated errors minus this noise term, whose relative size depends on the task.

\subsection{The feedforward case: deep networks}\label{app:deep}
In a deep feedforward network each layer has its own weights, used once. The readouts back-propagated to different layers are then generated by independent matrices, and the order parameters reduce to the ratios $q_l$ of the squared norms of the readouts back-propagated to successive layers. 
\paragraph*{Deep linear networks.} Consider $h_1^\mu=W_1x^\mu/\sqrt{N_0}$, $h_l^\mu=W_l h_{l-1}^\mu/\sqrt{N_{l-1}}$ ($l=2,\dots,L$) and $f^\mu=v\cdot h_L^\mu/\sqrt{N_L}$, with layer widths $N_l$, all weights standard Gaussian, the normalized likelihood $\prod_\mu\sqrt{\beta/2\pi}\,e^{-\frac\beta2(f^\mu-y^{\star\mu})^2}$ as in Eq.~\eqref{eq:lik}, and input Gram matrix $G^{\mu\nu}=x^\mu\cdot x^\nu/N_0$. We repeat the steps of Appendix~\ref{app:msrj}, with layers in place of times.
\begin{enumerate}
\item \emph{Response fields along the back-propagated readouts.} With conjugate variables $\hat\epsilon_\mu$ and response fields $\hat h_l^\mu$, the exponent is linear in the activities. Integrating them out gives, writing the back-propagated readouts $w_l$ with forward-layer indices $l=1,\dots,L$ for convenience,
\begin{equation}
\hat h^\mu_l=\frac{\hat\epsilon_\mu}{\sqrt{N_L}}\,w_l,
\end{equation}
with the back-propagated readouts $w_L=v$ and $w_{l-1}=W_l^\top w_l/\sqrt{N_{l-1}}$: for every sample, the response field of each layer points along the back-propagated readout of that layer, with the Fourier variable $\hat\epsilon_\mu$ of the output as coefficient.
\item \emph{Average over the input weights.}
Since the input enters only at the first layer, the output can be written at the first hidden layer as
\begin{equation}
  f^\mu=\frac{(w_{1})^\top W_1x^\mu}{\sqrt{N_LN_0}} .
\end{equation}
At fixed $w_{1}$, the outputs are jointly Gaussian over $W_1$ and the average over $W_1$ gives the output kernel $K=|w_1|^2 G/N_L$. Integrating the Gaussian likelihood then yields $(2\pi)^{-P/2}\exp[-\Psi(K)/2]$ as in Eq.~\eqref{eq:app-ZQ}.
\item \emph{Distribution of the variances.} Define $q_L=|v|^2/N_L$ and $q_l=|w_l|^2/|w_{l+1}|^2$ for $l<L$, so that $|w_1|^2/N_L=\prod_lq_l$. Given $w_{l+1}$, the vector $w_l$ has $N_l$ independent Gaussian entries of variance $|w_{l+1}|^2/N_l$, because $W_{l+1}$ is independent of the layers above. The $q_l$ are therefore independent $\chi^2_{N_l}/N_l$ variables, with density $e^{-\frac{N_l}2(q-1-\log q)}$ up to factors that are not exponential in $N_l$.
\end{enumerate}
Therefore
\begin{equation}\label{eq:fw-dln}
\begin{split}
&-\log Z\simeq\min_{\{q_l\}}\Big[\sum_{l=1}^L\frac{N_l}2\big(q_l-1-\log q_l\big)\\
&\quad+\frac12\Psi\Big(\prod_{l=1}^L q_l\,G\Big)\Big].
\end{split}
\end{equation}

Li and Sompolinsky~\cite{LiSompolinsky2021} consider the same architecture, with every weight of prior variance $\sigma_{\rm LS}^2$, Gibbs weight $\exp\{-\beta_{\rm LS}[\frac12\sum_\mu(f^\mu-Y^\mu)^2+\frac1{2\beta_{\rm LS}\sigma_{\rm LS}^2}|\Theta|^2]\}$ at temperature $1/\beta_{\rm LS}$ for all weights $\Theta$, and input kernel $K_{\rm in}=\sigma_{\rm LS}^2X^\top X/N_0$, $X=[x^1,\dots,x^P]$. They integrate out the readout and then $W_L,\dots,W_1$. The integration of $W_l$ introduces a scalar $u_{l-1}$, and the effective Hamiltonian is (their Eqs.~(45), (A11) and (A17), written for unequal widths, with their scalars $u_{l-1}$, unrelated to the projections $u_k$ of Appendix~\ref{app:mean})
\begin{equation}\label{eq:fw-ls}
\begin{split}
&H_{\rm LS}=\tfrac12Y^\top(\bar uK_{\rm in}+\beta_{\rm LS}^{-1}\Id)^{-1}Y\\
&\quad+\tfrac12\log\det(\bar uK_{\rm in}+\beta_{\rm LS}^{-1}\Id)\\
&\quad+\sum_{l=1}^L\frac{N_l}2\Big(\frac{u_{l-1}}{\sigma_{\rm LS}^2}-\log u_{l-1}\Big),
\end{split}
\end{equation}
with $\bar u=\prod_lu_{l-1}$, where each $u_{l-1}$ is an integration variable whose weight is, up to subexponential factors, the density of $\sigma_{\rm LS}^2$ times a $\chi^2_{N_l}/N_l$ variable. At the saddle point $N_l(1-u_{l-1}/\sigma_{\rm LS}^2)$ is the same for every layer, so that the $u_{l-1}$ coincide for equal widths, which gives the power $u^l$ of their Eqs.~(45) and~(46), and differ for unequal widths. Writing every weight of their network as $\sigma_{\rm LS}$ times a standard Gaussian weight, the mapping is
\begin{equation}\label{eq:fw-lsmap}
\begin{gathered}
\beta=\sigma_{\rm LS}^{2(L+1)}\beta_{\rm LS},\qquad y^\star=\frac{Y}{\sigma_{\rm LS}^{L+1}},\\
K_{\rm in}=\sigma_{\rm LS}^2G .
\end{gathered}
\end{equation}
With $u_{l-1}=\sigma_{\rm LS}^2q_l$ and $q=\prod_lq_l$, $\bar uK_{\rm in}+\beta_{\rm LS}^{-1}\Id=\sigma_{\rm LS}^{2(L+1)}(qG+\beta^{-1}\Id)$, and for all values of the order parameters $H_{\rm LS}(\{\sigma_{\rm LS}^2q_l\})$ equals the function minimized in Eq.~\eqref{eq:fw-dln} plus a constant independent of the variance ratios,
\begin{equation}
\sum_{l=1}^L\frac{N_l}2\big(1-\log\sigma_{\rm LS}^2\big)+\frac P2(L+1)\log\sigma_{\rm LS}^2 .
\end{equation}
The saddle points and the predictors therefore coincide, and the renormalization variables of Ref.~\cite{LiSompolinsky2021} are, up to the prior variance, the ratios of the variances of the back-propagated readouts of successive layers, $u_{L-1}=\sigma_{\rm LS}^2|v|^2/N_L$ and $u_{l-1}=\sigma_{\rm LS}^2|w_l|^2/|w_{l+1}|^2$: the back-propagating kernel renormalization is the renormalization of the variances of the back-propagated readouts.

\paragraph*{Shallow nonlinear networks.} For one nonlinear hidden layer, consider $f^\mu=v\cdot\phi(h^\mu)/\sqrt N$ with $h^\mu=Wx^\mu/\sqrt{N_0}$. On the given inputs each activity decomposes exactly as $\phi(h_i^\mu)=\phi_0^\mu+\phi_1^\mu h_i^\mu+\rho_i^\mu$, Eq.~\eqref{eq:app-stein}, and the prior kernel of the activities decomposes accordingly,
\begin{equation}
K_{\rm hid}^{\mu\nu}\equiv\E_{\rm prior}\big[\phi(h_i^\mu)\phi(h_i^\nu)\big]=\phi_0^\mu\phi_0^\nu+\phi_1^\mu\phi_1^\nu G^{\mu\nu}+\mathcal K^{\mu\nu}_{\rm res}.
\end{equation}
The Gaussian equivalence assumption of Appendix~\ref{app:gep} then replaces the residuals by Gaussian noise independent of the weights.
For brevity of the discussion we consider centered activations, $\phi_0^\mu=0$. The back-propagated readout at the hidden layer is $v$, multiplied by the per-sample gain. In the Gaussian-equivalent network, averaging the input weights and residuals at fixed $v$ results in a Gaussian output with covariance $qK_{\rm hid}$, where $q=|v|^2/N$. Averaging over the prior distribution $Nq\sim\chi_N^2$ then gives, at the saddle point,
\begin{equation}\label{eq:fw-1hl}
-\frac1N\log Z\simeq\min_q\Big[\frac12(q-1-\log q)+\frac1{2N}\Psi(q\,K_{\rm hid})\Big].
\end{equation}
This corresponds to the kernel renormalization of Pacelli \emph{et al.}~\cite{Pacelli2023} for one hidden layer. We also recover it from the recurrent theory of Appendix~\ref{app:equiv} for sequences of a single step, $T=1$, where $h^\mu(1)=U\xi^\mu(1)$, the backward covariance reduces to $Q_{00}=q$, and the kernel~\eqref{eq:app-sigphi} is $K^\phi_Q=Q_{00}\big(\phi_1\phi_1G+\mathcal K_{\rm res}+\phi_0\phi_0\big)=qK_{\rm hid}$, the Gaussian-process kernel~\eqref{eq:app-nngp} rescaled by one scalar. For units of zero mean, the effective action (their Eq.~(7)), with their order parameter, denoted $Q$ there and $Q_{\rm P}$ here, eliminated at its stationary point, is Eq.~\eqref{eq:fw-1hl} up to a constant, and their renormalization scalar $\bar Q_{\rm P}=1/(1+Q_{\rm P})$ is $q$, the variance of the back-propagated readout relative to its prior.
\paragraph*{What recurrence adds to kernel shape renormalization.} For a single pulse, the outputs at different delays play a role similar to the output channels in a feedforward network with $T$ outputs, whose kernel is renormalized by the $T\times T$ matrix of scalar products of the corresponding readout vectors~\cite{LiSompolinsky2021,Bassetti2025,Baglioni2025}. Recurrence, however, gives these scalar products a dynamical origin. Starting from the same readout $w_0=V$, the successive directions are generated by $w_{k+1}=A^\top w_k$ with $A$ fixed. A change in the recurrent weights that reshapes the response at one delay therefore also changes how that response propagates to later delays. The entropy $\mathcal A(Q)$ in Eq.~\eqref{eq:costA} measures the prior cost of generating the entire sequence of readouts with one realization of the recurrent weights.
For a single pulse the theory thus differs from that of a shallow network with $T$ outputs through the scale matrix of the Wishart law of the backward covariance, which here is $\Sigma_0(Q)$ and depends on $Q$ itself, and which in the feedforward network is fixed at the prior covariance $Q_0$ of the readouts.
As an example, we computed both theories at $T=4$, $g=0.9$ and $\beta=500$ in the large-$N$ limit of Appendix~\ref{app:threshold}, Eq.~\eqref{eq:app-psi-MP}. The two theories differ qualitatively in the structure they learn. With the recurrent entropy the leading eigenvalue of the matrix $C$ of Eq.~\eqref{eq:lin-restr} is $-1.11\pm1.87i$ at $\alpha=4$ and approaches the pole of the teacher, $\lambda_J=-1.11\pm1.89i$. With the fixed scale matrix, the eigenvalue stays near $-1.54\pm0.63i$, and the frequency of the teacher is not learned. Therefore, the dependence of the scale matrix on the backward covariance in the recurrent network adds an architectural bias that enables learning of the poles of the teacher.

\section{Nonlinear experiments}\label{app:nlexp}
Here we give the setting of the tests of Sec.~\ref{sec:nlacc}. The sampler is described in Appendix~\ref{app:num}.

\subsection{Setting}
Unless stated otherwise, $N=N_0=100$, $T=4$, leak $a=0.5$ ($\Delta t=0.5$), $g=0.9$ and $P=\alpha N$, so that $\alpha=P/N_0$ with $N_0=N$, except for sequential MNIST, where $N_0=98$ and $\alpha=P/N$. Erf units are $\phi(h)=\mathrm{erf}(\sqrt\pi h/2)$, with unit slope at the origin, and rectified units are $\phi(h)=\max(h,0)$. In the synthetic tasks the teacher is the damped oscillation $0.85^k\cos(\pi k/2)$ of the single pulse (Table~\ref{tab:tasks}) applied to a random direction of the inputs. The inputs are of three kinds. A single pulse at $t=1$, or isotropic Gaussian inputs at every step, have independent entries of variance $1/N_0$ as in Sec.~\ref{sec:tasks}. Inputs that vary smoothly in time are $\xi^\mu(t)=\Delta t\,x^\mu\big((t-1)\Delta t\big)/\sqrt{N_0}$ as in Appendix~\ref{app:dt}, each component of $x^\mu$ an independent stationary Gaussian process with covariance $\langle x_i(\tau)x_i(\tau')\rangle=1.15^2\,e^{-(\tau-\tau')^2/(2\cdot0.5^2)}$. Our sequential MNIST task is not the standard benchmark, which presents all ten digits pixel by pixel. Each image of a $0$ or a $1$, with pixels averaged in horizontal pairs, centered by the training mean and scaled to unit mean square norm per step, is presented in four blocks of seven rows, and the target is the label, $\pm1$, at the last step only. The likelihood~\eqref{eq:lik} and the generalization error include only that step, and the outputs in the theory are restricted to it.

The theory is the saddle point of the action~\eqref{eq:action} with the kernel~\eqref{eq:app-sigphi}, with the gains, means and residual covariance computed once on the given training and test inputs. The solver is initialized at $Q_0$, the backward covariance of the untrained network. Its generalization error is that of a posterior draw of the Gaussian-equivalent network, Eqs.~\eqref{eq:lin-pred} and~\eqref{eq:lin-eps-def} with $K^\phi_Q$ in place of $K_Q$, including the residual and mean contributions on the test inputs. Networks are sampled with Hamiltonian Monte Carlo on all weights $(J,U,V)$ (Appendix~\ref{app:num}), on the same training sets as the theory, with four chains per training set, two started from the maximum-a-posteriori network (Appendix~\ref{app:num}) and two from prior draws.

Figure~\ref{fig:secV} uses the smoothly varying inputs and one training set. The trained networks are sampled at $\beta=100$, with four chains of $48000$ iterations. The measured gains of Fig.~\ref{fig:secV}a are averaged over the recorded networks of the four chains. In Fig.~\ref{fig:secV}b the eigenvalues of the trained networks, the rings and the radius of the gray circle are all multiplied by the same gain $\bar\phi_1$, the prior gain averaged over test sequences and steps, so that the panel compares the eigenvalues of $J$, and the mean measured gain is larger by $1.5\%$. The spectra of Fig.~\ref{fig:secV}b are the last $50$ recorded networks of each chain, and Fig.~\ref{fig:secV}c shows the last network of a chain started from the maximum-a-posteriori network. The theory of Fig.~\ref{fig:secV}b extends the finite-$N$ spectra of Appendix~\ref{app:finitespec} approximately to erf units. We draw $80$ backward covariances from Eq.~\eqref{eq:app-Qpost} with the task energy of the Gaussian-equivalent network, build linear networks from them as in Appendix~\ref{app:finitespec}, and multiply their eigenvalues by the prior gain averaged over test sequences and steps. The rings are the means, in each half plane, of the eigenvalues with $|\lambda_J|>1.3$, a threshold between the edge of the bulk, at $|\lambda_J|=1$ up to finite-$N$ fluctuations, and the outliers. The largest modulus in the bulk of the theory networks is $1.09$ and the smallest modulus of an outlier $2.84$, and any threshold in this gap gives the same rings. The spectrum of $\bar\phi_1J/\sqrt N$ is that of the Gaussian-equivalent network with all gains replaced by their mean, and not that of the state-dependent linearization $a\Id+\tilde gJ\,\mathrm{diag}\,\phi'(h(t))/\sqrt N$ of the trained nonlinear network.

Figure~\ref{fig:gep} uses two training sets at each $\alpha$ and chains of $12000$ iterations, $24000$ for rectified units. At every point the generalization errors of the four chains of each training set differ by at most $20\%$ of their mean, and the split-$\hat R$ of the test error, over the halves of the four chains of each training set, is at most $1.03$ for linear and erf units and at most $1.08$ for rectified units.

\begin{figure*}[t]\centering\includegraphics[width=\textwidth]{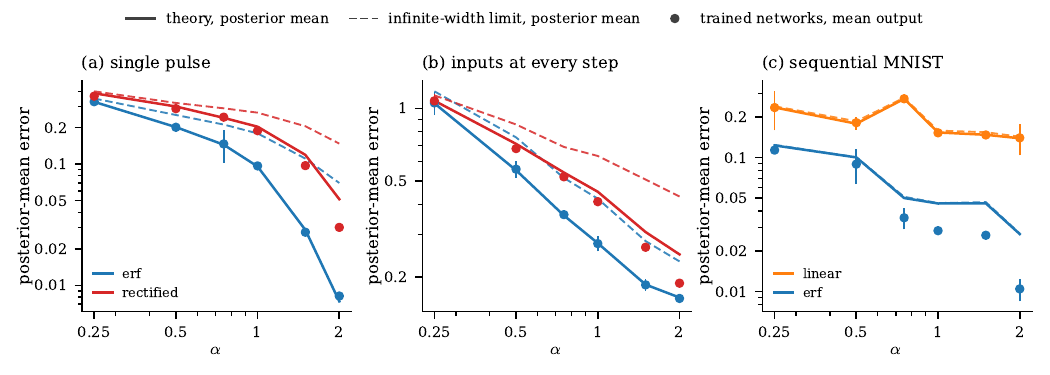}
\caption{Error of the posterior-mean prediction of the nonlinear networks of Fig.~\ref{fig:gep}, the squared deviation of the output averaged over the posterior from the noise-free target, averaged over the observed steps and new input sequences: theory (solid lines, the error of the mean $\bar y^0$ of Eq.~\eqref{eq:lin-pred} with $K^\phi_Q$ in place of $K_Q$), infinite-width limit (dashed) and trained networks (filled circles, from pairs of chains as described in the text, with the standard error over the two training sets). Panels, units and parameters as in Fig.~\ref{fig:gep}. The generalization error of Fig.~\ref{fig:gep} adds to this error the variance of the outputs over the posterior.}\label{fig:postmean}
\end{figure*}

For the trained networks of Fig.~\ref{fig:gep}, the error of the posterior-mean prediction is estimated from the mean output of each chain over its recorded networks, on the observed steps, as the product of the deviations of two chains from the target, averaged over pairs of distinct chains (Fig.~\ref{fig:postmean}). Since the chains are independent, the sampling noise of the mean output of each chain, which raises the error of the mean output of a single chain, cancels in this average, provided the chains are equilibrated.

\section{Discretization and the continuum limit}\label{app:dt}
With the leak $a=1-\Delta t$ and the coupling strength $\tilde g=\Delta t\,g$, the network of Eq.~\eqref{eq:model} is the Euler discretization with step $\Delta t$ of the continuous-time network of Eq.~\eqref{eq:ode}, with the input of each step sampled at its start, $\xi^\mu(t)=\Delta t\,x^\mu\big((t-1)\Delta t\big)/\sqrt{N_0}$. The reported eigenvalues are those of $J/\sqrt N$, whose prior bulk is the unit disc. They map to eigenvalues of the propagator by $\lambda_A=a+\tilde g\,\lambda_J$, and a teacher pole $z$ of one step maps to $(z-a)/\tilde g$, while stability is measured on the propagator $A$. The Gibbs distribution imposes no stability constraint, and a sampled network can have a propagator eigenvalue slightly outside the unit circle.

The continuum limit is taken at fixed physical time, with the loss defined as the time integral of the squared error, as in Ref.~\cite{Clark2026}. In the discrete network this integral becomes a sum over steps weighted by $\Delta t$, so that the likelihood carries $\beta\Delta t$ in place of $\beta$, with $\beta$ fixed. Since the theory is derived at a fixed number of steps as $N$ grows, the continuum limit is taken after the large-$N$ limit. At the smallest step sizes at which we sample networks the number of steps is a sizable fraction of the number of neurons, and the agreement there indicates that the theory remains accurate.

\begin{figure*}[t]\centering\includegraphics[width=0.75\textwidth]{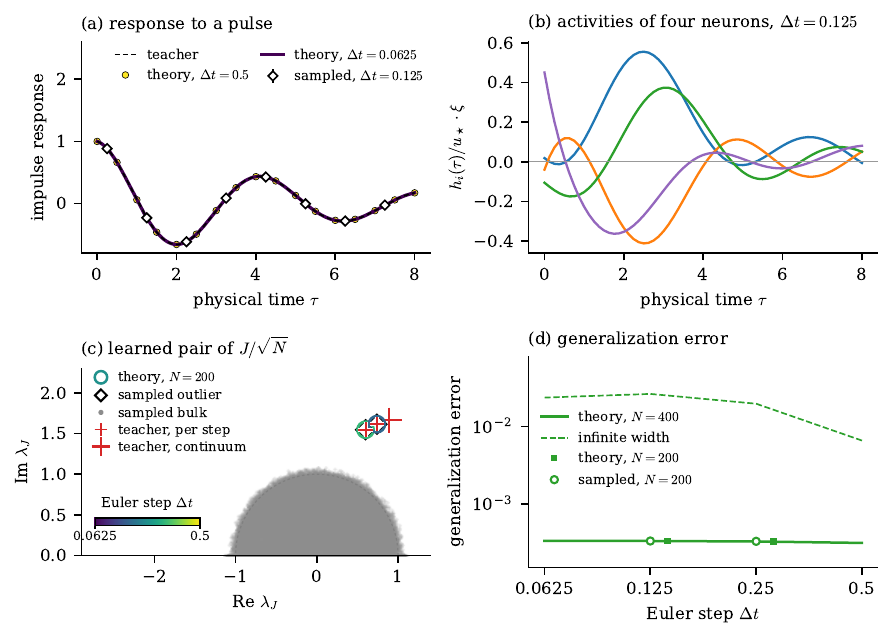}
\caption{Continuum limit of a linear network trained on a single pulse, with teacher $e^{-0.2\tau}\cos1.5\tau$ over a physical time $\tau\le8$ ($g=0.9$, $\alpha=2$, $\beta=1000$, loss integrated over time). Sampled networks have $N=200$, with four chains per step size, two started from the maximum-a-posteriori network and two from prior draws, and the theory is shown at $N=400$ and at $N=200$ on the training set of the sampled networks. Responses and activities are for the test pulse with the largest absolute projection on the teacher direction among the $200$ test pulses of each step size, divided by this projection. (a)~Predicted response at $N=400$ at two step sizes (dots at $\Delta t=0.5$, line with a band of one posterior standard deviation at $\Delta t=0.0625$, colors as in (c)), the teacher (dashed), and sampled networks at $\Delta t=0.125$ (diamonds, mean and standard deviation over networks). (b)~Activities of the four neurons with the largest late-time variance in one sampled network. (c)~Learned eigenvalue of $J/\sqrt N$ in the upper half plane: theory at $N=200$ (rings, mean outlier of networks drawn from the finite-$N$ law of the backward covariance, colored by the step size), outlier of sampled networks (diamonds, eigenvalues of modulus beyond $1.15$, mean and standard deviation over networks) and their remaining eigenvalues (gray dots, both sampled step sizes), teacher pole at each sampled step size (small red plus signs) and in continuous time, $(1+s)/g$ with $s=-0.2\pm1.5i$ (large red plus sign), and the unit circle (dashed). (d)~Generalization error against the step size, averaged over held-out test pulses: theory at $N=400$ (solid, mean over two training sets) and at $N=200$ (squares, shifted slightly to the right), infinite-width limit (dashed) and sampled networks at $\Delta t=0.125$ and $0.25$ (circles).}\label{fig:ct}
\end{figure*}

We show in Fig.~\ref{fig:ct} a linear network trained on a single pulse, with a teacher that oscillates and decays in physical time, unlike the single-pulse teacher of Table~\ref{tab:tasks}. The pulse is a kick of fixed amplitude at the first step, $\xi^\mu(1)$ with no factor $\Delta t$, and zero input afterwards. In continuous time it sets the initial field $h^\mu(0^+)=U\xi^\mu(1)$, after which the network relaxes freely. The outputs are indexed by the time $\tau=(t-1)\Delta t$ elapsed since the kick, over a window of fixed length $(T-1)\Delta t$. The random pulses are drawn anew for each step size, so that each step size gives an independent comparison of the theory with sampled networks. The predicted response is smooth and lies on the teacher, and the activities of single neurons in sampled networks are smooth as well.

\subsection{Saddle-point equations in continuous time}\label{app:ct}
In the continuum limit the lag becomes the physical time $\tau=k\Delta t$, sums over lags become integrals, and the matrices of Appendix~\ref{app:law} become operators. Since $a=1-\Delta t$,
\begin{equation}\label{eq:ct-dict}
\begin{gathered}
D\to\Delta t\Big(\frac d{d\tau}+1\Big),\qquad S\to1,\\
(D^{-1})_{kk'}=a^{k-k'}\to\mathcal G(\tau-\tau')=e^{-(\tau-\tau')}.
\end{gathered}
\end{equation}
The shift is a delay by one step and tends to the identity. The first row of $D$ sets the initial condition. The inverse $D^{-1}$, zero above the diagonal, becomes the Green function $\mathcal G$ of the leaky integration, which vanishes for negative arguments and integrates forward in the lag, and $D^{-\top}$ becomes its adjoint, which integrates backward. With $\tilde g=\Delta t\,g$, the single-neuron process of Eq.~\eqref{eq:app-SD} becomes
\begin{equation}\label{eq:ct-oneneuron}
\frac{dw_i}{d\tau}=-w_i+g\,\zeta_i(\tau),\qquad w_i(0)=V_i,
\end{equation}
driven by a Gaussian noise of covariance $Q(\tau,\tau')$. Equation~\eqref{eq:SigmaP} becomes
\begin{equation}\label{eq:ct-Sigma0}
\begin{split}
\Sigma_0(\tau,\tau')={}&e^{-\tau-\tau'}+g^2\!\int_0^\tau\!ds\int_0^{\tau'}\!ds'\\
&\times \mathcal G(\tau-s)\,\mathcal G(\tau'-s')\,Q(s,s'),
\end{split}
\end{equation}
which is the solution of
\begin{equation}\label{eq:ct-Sigma0pde}
\begin{gathered}
\Big(\frac\partial{\partial\tau}+1\Big)\Big(\frac\partial{\partial\tau'}+1\Big)\Sigma_0=g^2Q,\\
\Sigma_0(\tau,0)=e^{-\tau},\qquad\Sigma_0(0,\tau')=e^{-\tau'}.
\end{gathered}
\end{equation}
The backward covariance of the random network solves the same equation with $\Sigma_0$ replaced by $Q$. For inputs at every step the kernel becomes
\begin{equation}\label{eq:ct-SigmaQ}
\begin{split}
K_Q^{\mu\nu}(\tau,\tau')={}&\int_0^\tau\!ds\int_0^{\tau'}\!ds'\,Q(\tau-s,\tau'-s')\\
&\times\frac{x^\mu(s)\cdot x^\nu(s')}{N_0},
\end{split}
\end{equation}
and for the single pulse, a kick $x^\mu(\tau)=x^\mu_0\,\delta(\tau)$ at the initial time, it is $x^\mu_0\cdot x^\nu_0\,Q(\tau,\tau')/N_0$. Sums over steps weighted by $\Delta t$ become integrals over the physical time, and $K_Q$ becomes the integral operator $\mathcal C_Q$ with kernel $K_Q^{\mu\nu}(\tau,\tau')$, acting on functions of the sequences and of time. The task energy keeps the structure of Ref.~\cite{Clark2026}, a quadratic form of the targets in the inverse of the kernel plus the observation noise, which is white in time,
\begin{equation}\label{eq:ct-Psi}
\begin{split}
\Psi_{\rm ct}(Q)={}&\big\langle y^\star,(\mathcal C_Q+\beta^{-1})^{-1}y^\star\big\rangle\\
&+\log\det\big(\Id+\beta\,\mathcal C_Q\big),
\end{split}
\end{equation}
up to a $Q$-independent constant, with $\langle\cdot,\cdot\rangle$ the scalar product summed over the sequences and integrated over time. At every step size the saddle-point equations~\eqref{eq:app-mf} keep their form, and in the continuum they become, formally, equations with the covariance $\Sigma_0$ integrated forward from the first lag and the feedback $\Phi$ of Eq.~\eqref{eq:app-fb}, which contains $D^{-\top}$, integrated backward from the last one. The predicted response, the learned eigenvalues and the generalization error remain stable as $\Delta t$ decreases (Fig.~\ref{fig:ct}).

\section{Numerical methods}\label{app:num}
\paragraph{Posterior and training.} The networks are samples of the Gibbs distribution $\mathcal P\propto e^{-E}$, whose interpretation as the outcome of training is an equilibrium one: it is the stationary distribution of the Langevin dynamics $d\theta/ds=-\nabla_\theta E+\sqrt2\,\eta(s)$ on all weights $\theta=(J,U,V)$, where $s$ denotes the training time, to distinguish it from the time $t$ of the sequences, and $\eta(s)$ is a white Gaussian noise, independent for every weight, with $\langle\eta(s)\eta(s')\rangle=\delta(s-s')$. Up to a rescaling of time this is noisy gradient descent on the training loss at temperature $1/\beta$ with a weight decay $1/\beta$, so that networks trained in this way are, once equilibrated, samples of the posterior. The most probable network of the posterior minimizes the training loss with weight decay, a minimum that gradient descent can reach, and at low temperature, when the training data can be fitted exactly, it is the network with the smallest weights that fits them.

\paragraph{Samplers.} We sample this distribution with two Markov-chain Monte Carlo methods, which both update all weights $(J,U,V)$ and target it exactly. Hamiltonian Monte Carlo moves all weights along simulated trajectories of the energy and accepts each move with a Metropolis test. The Metropolis-adjusted Langevin algorithm takes a noisy gradient step followed by the same test. Both use gradients of the energy computed by back-propagation through time. In both the step size is adapted toward a fixed acceptance rate during a burn-in period and frozen afterwards, and the test error is recorded after burn-in.

\paragraph{Chains.} The linear networks of Fig.~\ref{fig:selfcons} are sampled with the Metropolis-adjusted Langevin algorithm, with eight chains of the full network at the same inverse temperature. There the prior is represented by $200$ random networks, and the posterior by $800$ networks, $100$ recorded in each chain. All other networks are sampled with Hamiltonian Monte Carlo. With both samplers each training set has several chains, half started from prior draws and half from a network obtained in an initialization stage, in which a prior draw is trained by gradient descent with the Adam optimizer on the energy $E$, the training loss with weight decay. The trained network approximates the most probable network of the posterior, and we call it the maximum-a-posteriori network. We check that chains from the two starts agree. The examples of Fig.~\ref{fig:taskschem} each show one chain started from the maximum-a-posteriori network. The networks shown in the spectra are the last $50$ recorded in each chain, at regular intervals, $200$ networks from four chains, and all recorded networks in Fig.~\ref{fig:ct}. Where the four chains of a training set give errors that differ by more than $20\%$ of their mean, the error plots mark the point with a cross and the bar spans the results of all chains. The chains of rectified networks in Fig.~\ref{fig:gep} run twice as long as the others, and the sampler settings of each figure are given with the code.

\paragraph{Teacher.} The teacher direction $u_\star$ is a draw with independent standard Gaussian entries, normalized to $\|u_\star\|^2=N_0$ in Figs.~\ref{fig:taskschem}c,d, \ref{fig:tasks} (except the single-pulse spectrum of panel a), \ref{fig:threshold}a,c and~\ref{fig:ct}, and used as drawn in Figs.~\ref{fig:selfcons}, \ref{fig:taskschem}a, \ref{fig:tasks}a, \ref{fig:threshold}b, \ref{fig:secV} and~\ref{fig:gep}.

\paragraph{Saddle point.} The large-$N$ theory is the backward covariance that solves the saddle-point equations~\eqref{eq:app-mf} on the given training set. We find it by maximizing Eq.~\eqref{eq:summary} over the backward covariance with a quasi-Newton method, with gradients from automatic differentiation. The backward covariance is parametrized by the numbers $v$, $s_j$ and $\eta_{ij}$ that build the back-propagated readouts one lag at a time, in which the entropy is a sum of one term per number, Eq.~\eqref{eq:app-Aseq}. Unlike the backward covariance, which becomes ill-conditioned at long sequences, these numbers stay well conditioned. For linear networks the kernel factorizes as $K_Q=XX^\top$, where the $PT\times N_0T$ matrix $X$ combines the inputs at all earlier steps with a Cholesky factor of the backward covariance. With the Woodbury identity, the inverse and the determinant in the task energy are then computed from the $N_0T\times N_0T$ matrix $X^\top X$, which is smaller than the $PT\times PT$ kernel when $\alpha>1$.

\paragraph{Spectra at finite $N$.} The backward covariances of the finite-$N$ spectra (Appendix~\ref{app:finitespec}) are drawn from their finite-$N$ posterior with a Metropolis-adjusted Langevin sampler in the coordinates $(\log v^2,\log s_j,\eta_{ij})$, collected in a vector $x$. The chain starts at the maximum of this posterior, found from the saddle point. Since the coordinates have different scales and are correlated, we use a preconditioner. We sample the variables $u$ with $x=Cu$, where $CC^\top=H^{-1}$ and $H$ is the Hessian of minus the logarithm of the posterior at its maximum. In these variables the posterior is close to a standard Gaussian, so that a single step size suits all directions. The step size is adapted toward an acceptance rate of $0.57$ during a burn-in of $500$ iterations, and $80$ backward covariances are then kept, one every $25$ iterations.

\paragraph{Generalization error.} We compute the generalization error of sampled networks as the mean squared error of their outputs on new test sequences, averaged over the networks recorded along each chain. We evaluate the theory on the same training sets and test inputs as the simulations. For the linear single pulse we average the predicted error over test pulses analytically, Eq.~\eqref{eq:lin-eps}, except in Fig.~\ref{fig:ct}, where we average it over held-out test pulses, the same as for sampled networks at $N=200$ and drawn at $N_0=400$ for the theory at $N=400$. Unless a caption states otherwise, error bars are standard errors over training sets.

\paragraph{Data availability.} The code that computes the theory, samples the networks and draws every result figure of this paper, with one script per figure that holds its settings, is available in the repository \url{https://github.com/aleingrosso/rnnbayes}.

\clearpage
\bibliography{references}
\end{document}